\documentclass[11pt,a4paper]{article}
\usepackage[margin=25mm]{geometry}
\usepackage{amsmath,amssymb,amsthm,mathtools,bm,booktabs,tabularx,longtable,array,graphicx,xcolor,microtype,enumitem,tikz,placeins,subcaption}
\usetikzlibrary{arrows.meta,positioning,fit,backgrounds}
\theoremstyle{plain}
\newtheorem{theorem}{Theorem}[section]
\newtheorem{proposition}[theorem]{Proposition}
\newtheorem{corollary}[theorem]{Corollary}

\theoremstyle{definition}
\theoremstyle{remark}
\newcommand{\R}{\mathbb R}\newcommand{\E}{\mathbb E}\newcommand{\one}{\mathbf 1}\newcommand{\diag}{\operatorname{diag}}\newcommand{\clip}{\operatorname{clip}}\newcommand{\Proj}{\operatorname{Proj}}\newcommand{\argmax}{\operatorname*{arg\,max}}
\setlist{nosep}

\usepackage[round,authoryear]{natbib}
\usepackage[colorlinks=true,citecolor=blue,linkcolor=blue,urlcolor=blue]{hyperref}
\hypersetup{pdftitle={Resilient Human--AI Systems: A Mathematical Framework for Shared Fallback, Resource Allocation, and Correlated Failures},pdfauthor={Somyajit Chakraborty}}
\usepackage{caption}
\setlist{nosep,leftmargin=*}
\title{\bfseries Resilient Human--AI Systems: A Mathematical Framework for Shared Fallback, Resource Allocation, and Correlated Failures}
\author{Somyajit Chakraborty\\\small School of Chemistry and Chemical Engineering, Shanghai Jiao Tong University}
\date{}
\microtypesetup{expansion=false}
\begin{document}\sloppy
\maketitle
\noindent\begin{minipage}{\textwidth}\small
\textbf{Abstract.} AI can raise output while leaving organizations dependent on shared services and workers with fewer chances to practise essential skills. We ask when trained workers shared across two domains make automation economically viable. We derive the deployment threshold, check it with independent linear programs and compare task use, unaided performance and recovery in separate public datasets. When outages overlap only partly, a shared reserve can make automation profitable even if separate reserves yield no positive return. A partnership is feasible when the surplus covers the outside options of all coalitions under a balanced allocation. In a process-control dataset, the AI-supported group recovered 108 seconds faster on average in one scenario, yet had 27 percentage points fewer safe outcomes. That comparison is descriptive. The joint threshold for deployment and participation gives organizations a basis for testing whether shared fallback can cover outages at a cost that leaves enough value for each partner.

\medskip
\end{minipage}\vspace{3mm}

\setcounter{tocdepth}{2}
\tableofcontents
\medskip
\section{Introduction}
AI investment raises a question that is broader than whether a model can complete a task. Organizations must decide which capabilities to buy, how to redesign work, what people should continue to practise and who should receive the gains. Economic theory has long distinguished the potential of a general-purpose technology from the complementary innovations needed to use it productively \citep{bresnahan1995,jcurve2021}. Research on automation similarly distinguishes replacing existing tasks from creating new work in which labour has a comparative advantage \citep{acemoglu2018,acemoglu2019}. These perspectives motivate our central problem: how can human--AI systems create durable shared value while preserving the capabilities and dependencies on which that value rests?

\subsection{Productivity gains do not settle the deployment decision}
There is credible evidence that generative AI can improve performance in bounded settings. \citet{noy2023} report improved speed and quality on professional writing tasks, while \citet{brynjolfsson2025} document productivity gains from an assistant in customer support. These studies establish more than technical benchmark performance because they examine people doing work. However, their findings concern specific tasks, tools, participants and organizational settings. They do not establish the return to every deployment or the economy-wide employment response.

Task variation is central rather than incidental. In a field experiment with consultants, \citet{dellacqua2026} describe a jagged technological frontier: assistance improves performance on some tasks but worsens it on others within a seemingly similar workflow. A systematic review by \citet{vaccaro2024}, covering 106 experiments and 370 effect sizes, finds that human--AI combinations on average perform worse than the better of the human or AI working alone. Performance relative to a human-only baseline is therefore not sufficient evidence of complementarity. These findings motivate explicit comparison among human-only, hybrid and autonomous modes rather than treating hybrid work as universally optimal.

The distinction is also organizational. \citet{raisch2021} argue that automation and augmentation are interdependent processes rather than neatly separable strategies. A tool introduced to assist one activity may change other tasks, incentives and skill requirements. Meanwhile, investment in complementary organizational capital can change the timing and measurement of productivity gains \citep{jcurve2021}. An immediate productivity increase is not the same as a persistent increase in net value after implementation, checking, correction and training costs. This motivates a joint investment and allocation problem rather than a ranking based only on model accuracy or short-run throughput.

\subsection{Human capability, originality and appropriate reliance}
Human fallback cannot be assumed merely because a person remains formally responsible. \citet{bainbridge1983} identified the problem that automation can leave operators with demanding monitoring and recovery tasks while reducing opportunities to practise relevant skills. \citet{parasuraman1997} distinguish appropriate use from misuse, disuse and abuse of automation. These foundational accounts concern earlier technologies, so they are mechanisms to investigate in contemporary AI systems rather than direct estimates of generative AI's effects.

Recent experiments make the distinction between assisted output and independent capability concrete. The mathematics classroom study by \citet{bastani2025} compares assisted practice with a later unaided examination and distinguishes unrestricted assistance from a guided tutor. Its results motivate separate assessment of learning and immediate performance. Our replication retains the study's setting and explicitly examines uncertainty and multiple comparisons. Neither that experiment nor our reanalysis establishes long-run workplace skill depreciation. A capability-preservation rule consequently needs repeated unaided assessments, with its threshold justified for the task rather than borrowed from a school experiment.

Originality raises a related but distinct problem. \citet{doshi2024} report benefits to individually evaluated creative work alongside reduced collective diversity in their story-writing setting. This motivates measuring both output quality and variation across outputs. It does not establish that all AI use reduces originality. Our reanalysis examines the sensitivity of the conclusions to inference and representation, and its lexical-diversity check is inconclusive. The appropriate motivation is therefore to preserve and test opportunities for independent contribution, not to assume inevitable creative decline.

Trust and perceived legitimacy introduce further distinctions. \citet{lee2004} frame the goal as appropriate reliance rather than maximum trust. \citet{dietvorst2015} show that observing algorithmic errors can lead people to avoid an algorithm even when it performs better than a human forecaster. In another line of experimental work, \citet{glickman2025} demonstrate feedback between AI outputs and human judgements that can amplify bias in the studied tasks. These findings motivate attention to disclosure, verification and perceptions. They do not identify a population-level coefficient linking AI adoption, job insecurity and economic distress. In this paper, psychological feedback is a conditional model mechanism, while the observed perception items are interpreted within their original experimental context.

\subsection{Investment expectations and domain-grounded intelligence}
The investment problem must distinguish useful technological progress from the price paid for expected future returns. \citet{pastor2009} show theoretically how bubble-like stock-price patterns can arise during technological revolutions through uncertainty and learning. Combined with the role of intangible investment emphasized by \citet{jcurve2021}, this cautions against reading either price appreciation or delayed productivity as sufficient evidence of an irrational AI bubble. Stock prices, cash investment and realized task value answer different questions. Our financial analysis therefore examines reinvestment pressure and historical returns descriptively, while valuation scenarios make growth assumptions explicit. It does not identify AI-attributable cash flows or an observed bubble component.

Domain-grounded intelligence provides a concrete investment hypothesis within this uncertainty. Medical expert systems illustrate a long-standing effort to represent specialized knowledge and reason under uncertainty \citep{shortliffe1975}. Physics-informed machine learning incorporates physical structure into learning and prediction, while also facing documented methodological limitations \citep{karniadakis2021}. In medicine, \citet{topol2019} discusses opportunities for human--AI convergence together with challenges of validation and clinical integration. These traditions motivate investment in engineering, physical, medical and scientific tasks with explicit outcomes and failure conditions.

They do not establish that specialized models always outperform general-purpose systems, or that specialist deployment guarantees safety. Domain tools can use general-purpose foundations, and the economic comparison must include verification, integration, correction and recovery costs. We therefore frame specialization as a testable allocation strategy. The question is how much of a budget should support general foundations, domain capability and verification given measured task value and risk. This is narrower, and more actionable, than treating progress toward general intelligence as either a necessary condition for economic benefit or an inherently undesirable research direction.

\subsection{Connected risks and the conditions for cooperation}
An individually productive deployment may still increase dependence on shared inputs or infrastructure. Production-network theory explains how microeconomic disturbances can contribute to aggregate fluctuations \citep{network2012}. Interdependent-network models demonstrate conditions under which failures propagate across coupled layers \citep{buldyrev2010}. Financial-network theory further shows that the relationship between connectivity and stability depends on the shock regime \citep{financial2015}. These are distinct mechanisms and modelling assumptions, not interchangeable predictions of an AI-driven collapse.

For deployment, the implication is to examine the actual dependencies and recovery options. Several providers may share upstream infrastructure. A network of similar industry inputs is also different from a network of observed supplier transactions. Our measured industry analysis preserves that distinction, and our synthetic networks isolate conditional structural effects. Neither supplies an empirically calibrated threshold for catastrophic automation. Their role is to explain why task allocation should consider shared exposure and tested fallback alongside immediate benefits.

Finally, positive total value does not guarantee a sustainable partnership. Strategic behaviour depends on incentives and network relationships \citep{bramoulle2014}. Cooperative-game theory provides allocation rules for joint value, including the Shapley value \citep{shapley1953}, but a proposed division must also satisfy relevant participation conditions. Enforcement, outside options and the possibility of short-run defection remain separate questions. This motivates combining non-cooperative partnership conditions with cooperative surplus allocation, rather than inferring fair or stable sharing from productivity growth alone.

\subsection{Research gap, objectives and contribution}
Taken together, these literatures identify several necessary distinctions: assisted performance versus retained capability, technical ability versus net economic value, individual gains versus shared exposure, and total surplus versus credible participation. Their findings do not supply a universal deployment rule. The practical gap addressed here is how to bring these distinctions into one explicit, revisable organizational decision while keeping empirical observations separate from uncalibrated mechanisms.

We address four connected questions. How should an organization divide a fixed investment budget across foundations, domain tools and verification? Which tasks should remain human-only, become hybrid or be automated subject to capability constraints? How much recovery capacity should be maintained when services are connected? Finally, how can the resulting surplus be shared so that participation and cooperation are feasible, and how might task and skill portfolios change as these decisions are made?

The central contribution is an exact threshold for when a shared, trained fallback pool creates value beyond separately optimized local reserves, and when that value can support all partners. The comparison is to a forward-looking local policy. A robust feasibility certificate and an illustrative organizational case show how to use the threshold. We first distinguish the observed task-use, unaided-performance and fault-recovery evidence, including the missing longitudinal link between them. Public accounts, industry inputs and separate experiments inform measurement and limitations, but do not jointly calibrate the theorem. Controlled numerical studies then test allocation and network sensitivity under declared assumptions. A linked task-portfolio analysis and a dedicated job-morphology discussion connect the framework to changing work without forecasting employment. The resulting pathway is to measure, allocate, test recovery, share gains and revise the decision when constraints fail. Figure~\ref{fig:architecture} summarizes the architecture. Extended models and distinct empirical analyses remain in appendices after the references.

\begin{figure*}[t]\centering
\includegraphics[width=.94\textwidth]{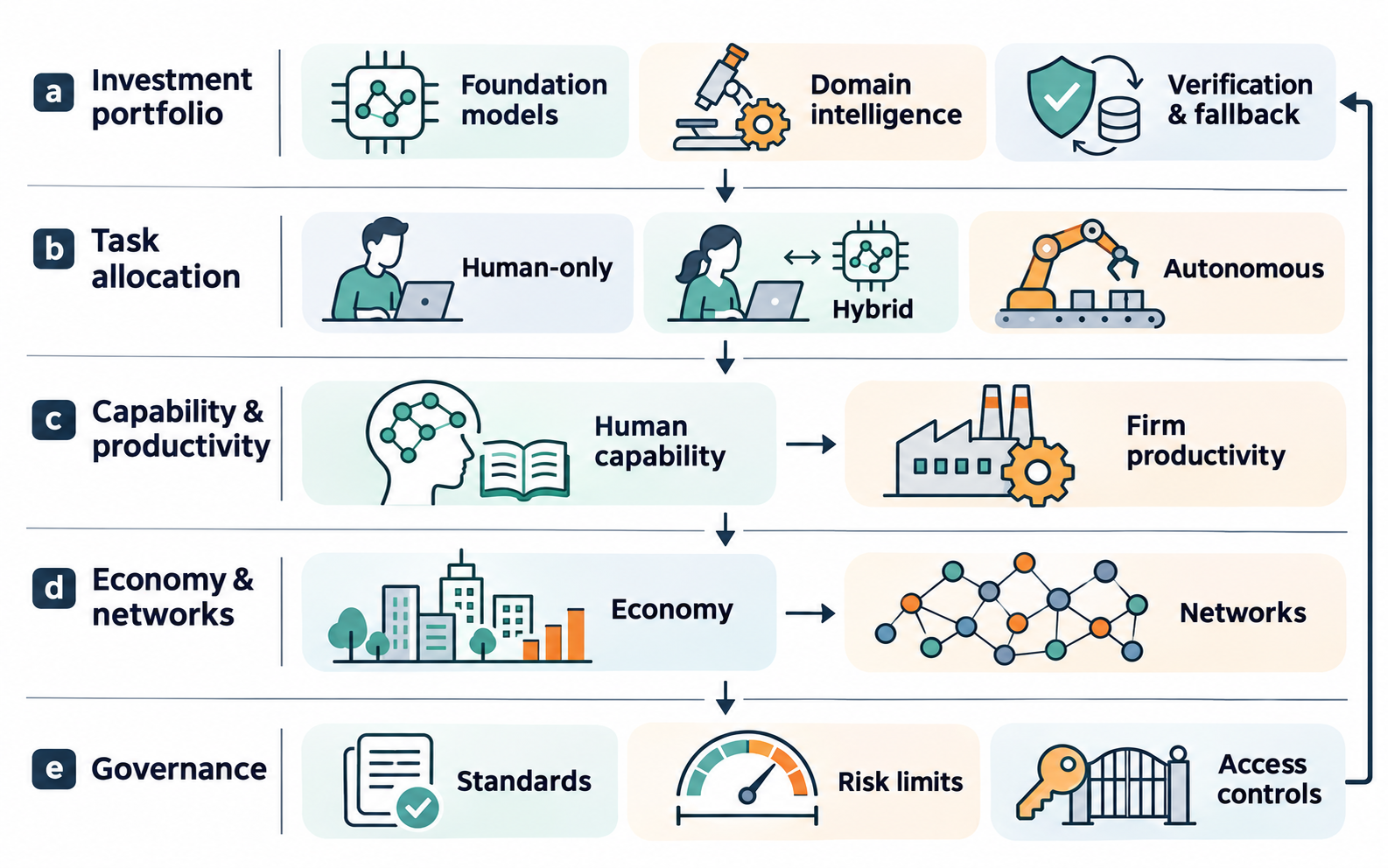}
\caption{Conceptual architecture. Investment and task allocation connect independent human capability, firm outcomes and network dependencies; governance feeds back into deployment. Icons and arrows illustrate proposed relationships, not estimated effects. The mathematical constraints in Section~\ref{sec:framework} specify the reduced model. AI-generated conceptual artwork; no quantitative evidence is encoded.}\label{fig:architecture}
\end{figure*}

\section{What the observed evidence can test}\label{sec:evidence-chain}
The decision problem has three distinct empirical components: what work is touched by AI, whether people retain independent ability, and whether they can recover function during a disruption. No public source we found measures all three on the same workers and tasks over time. The analyses below therefore serve as separate checks, not a fitted causal model of a hybrid economy. Table~\ref{tab:evidence-ladder} records the boundary of each.

\begin{table}[htbp]\centering\small
\caption{Evidence ladder for the joint-deployment claim. Effects and samples refer only to their source settings.}\label{tab:evidence-ladder}
\begin{tabularx}{\textwidth}{p{.19\textwidth}XX}\toprule
Component & Measured result & What it cannot establish\\\midrule
Task mix & In the linked Anthropic--O*NET sample, 51 of 60 high-exposure occupations have more than half of rated core-task importance at zero recorded penetration. & Zero recorded use is not future human demand or safe fallback capacity.\\
Independent skill & In the classroom replication, unrestricted GPT Base raises assisted practice by 13.70 points while its immediate unaided-exam contrast is $-5.43$ points against control. & Neither a workplace skill-decay rate nor long-run retention is identified.\\
Recovery & In a process-control simulation, digital-plus-AI participants recover faster in two of three scenarios; safe outcomes move in opposite directions across the harder scenarios. & The study does not switch off AI or measure recovery after AI-service loss.\\
Common exposure & Measured industry input profiles and synthetic network stress tests show different notions of shared dependence. & Input similarity is not observed supplier failure, and simulation thresholds are uncalibrated.\\\bottomrule
\end{tabularx}
\end{table}

\subsection{Task portfolios and unaided capability}
The linked occupation analysis in Section~\ref{sec:job-morphology} uses current public task data to describe the mix of recorded AI use and unobserved core tasks. It does not estimate the time allocated to those tasks or the skills gained by doing them. In a separate randomized classroom study, our replication of \citet{bastani2025} finds a 13.70 percentage-point assisted-practice gain for unrestricted GPT Base (nominal 95\% classroom-clustered interval 7.45--19.95) and a $-5.43$-point contrast on the immediate unaided exam ($-9.96$ to $-0.91$). The three unaided contrasts do not pass a 5\% threshold after Holm adjustment. GPT Tutor's practice gain is 36.13 points and its unaided contrast is $-0.43$ points, with an interval spanning zero. These findings motivate measuring assisted output and unaided capability separately. They do not measure delayed workplace learning, and the classroom data cannot be linked to the occupation sample.

\subsection{A measured recovery check in a specialized workflow}
To examine whether a recovery endpoint can be observed at all, we independently analyze the public process-control simulation data of \citet{amazu2024}. The released simulator log contains 139 scenario records from 47 participants in Groups 3 and 4. Group 3 used on-screen procedures; Group 4 additionally received AI decision support. Each participant faced up to three plant-fault scenarios. The outcome called \emph{recovery time} is time to recover a plant disturbance, not time to work after an AI outage. The participants were mainly students and assignment to groups is not established as random in the source documentation.

\begin{figure}[htbp]\centering
\includegraphics[width=.83\linewidth]{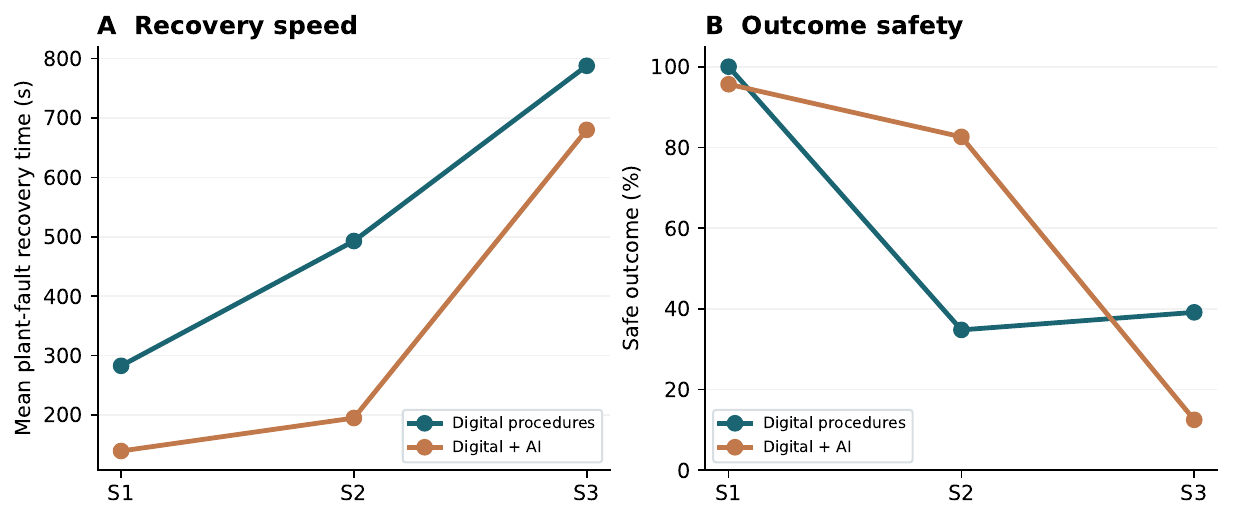}
\caption{Process-control simulation audit. Mean recovery time from a plant fault and the fraction with a safe plant outcome for digital-procedure Group 3 and digital-plus-AI Group 4, by scenario. These are descriptive group means from 47 participants; the groups may differ in prior familiarity. No AI-service outage was imposed. Data: \citet{amazu2024}; calculations and source hashes in this paper.}\label{fig:recovery-audit}
\end{figure}

Group 4's mean recovery time is lower than Group 3's by 143 seconds in scenario S1, 298 seconds in S2 and 108 seconds in S3. Participant-resampled 95\% descriptive intervals for these differences are $[-239,-30]$, $[-392,-199]$ and $[-230,15]$ seconds. Safety is not a simple function of speed: safe outcomes are 19/23 versus 8/23 in S2, but 3/24 versus 9/23 in S3 (Group 4 versus Group 3). The S3 safety difference is $-26.6$ percentage points, with a participant-resampled interval of approximately $[-48.6,-1.3]$ points. Figure~\ref{fig:recovery-audit} shows both endpoints. A complete-case sensitivity check preserves these directional contrasts, but recorded control-room familiarity is higher in Group 4 (2.25 versus 1.60 on the source scale). We do not interpret group differences as AI treatment effects. The result supports the narrower design principle that an apparent speed benefit cannot substitute for scenario-specific safety and recovery evaluation.

The missing bridge is now precise: within a single workflow, record which tasks workers practise unaided, repeat independent assessments, and impose controlled AI-service outages while measuring recovery time and safe outcomes. Only those linked measurements could estimate whether preserving practice changes the fallback capacity in Theorem~\ref{thm:pooling}. The present evidence establishes feasibility of the measurement components and exposes their differences. It does not validate that causal link.

\section{A constrained deployment framework}\label{sec:framework}
\subsection{Allocation and welfare}
For task family $\ell$, let $m_\ell,h_\ell,a_\ell$ be human-only, hybrid and autonomous task shares. They are nonnegative and sum to one. Task shares are not shares of workers dismissed. Write $z=(h^\top,a^\top)^\top$ and let $\mathcal Z$ be the product of the associated simplices. At fixed capability, capital and institutional states, define
\begin{equation}
W(z)=(b-d)^\top z-\tfrac12 z^\top(C+R)z.\label{eq:mainw}
\end{equation}
Here $b$ is incremental private surplus relative to human-only production, $C\succ0$ captures curvature, $d$ represents net externalities, and $R=\lambda E\Sigma E^\top\succeq0$ prices shared exposure. The exposure matrix $E$, shock covariance $\Sigma$ and risk weight $\lambda\geq0$ require estimates or explicitly declared assumptions. Wage transfers are not automatically social losses. Mean losses already included in task costs must not be counted again in the risk penalty.

On a nonempty compact convex feasible set, positive definiteness of $C+R$ gives a unique conditional optimum \citep{boyd2004}. This result does not solve a dynamic general equilibrium: state transitions, distributional weights and the validity of the quadratic approximation remain separate empirical questions. Hybrid superiority is not assumed; fully autonomous or human-only choices may be optimal under different coefficients.

\subsection{Independent capability}
Let $H\in[0,1]$ denote performance on a standardized unaided assessment. A candidate constant-allocation learning law is
\begin{align}
\dot H&=L(1-H)-QH,\label{eq:mainh}\\
L&=\eta(m+\kappa h),\qquad Q=\delta_H+\mu a,\nonumber
\end{align}
where $\eta>0$, $\kappa,\delta_H,\mu\geq0$. When $L+Q>0$, $H^*=L/(L+Q)$. A floor $H_{\min}\in(0,1)$ therefore requires
\begin{equation}
L\geq\frac{H_{\min}}{1-H_{\min}}Q.\label{eq:mainfloor}
\end{equation}
For fixed coefficients this is a linear allocation constraint. If the initial capability is above the floor and the boundary condition is maintained, the scalar dynamics preserve that floor. If $L=Q=0$, capability is constant and the equilibrium ratio is undefined; initial capability must be checked directly.

The classroom evidence below motivates separate assisted and unaided outcomes. It does not estimate this continuous-time law, its long-run equilibrium or its depreciation parameter. Repeated delayed assessments would be necessary to calibrate those quantities. Tutor support may improve learning efficacy, but its value is task- and design-dependent.

\subsection{Network resilience}
For a stated positive-feedback regime, let economic-distress deviations $e$ and perceived-insecurity deviations $f$ follow
\begin{equation}
\begin{bmatrix}\dot e\\\dot f\end{bmatrix}
=\begin{bmatrix}-A&B_f\\C_f&-D_f\end{bmatrix}
\begin{bmatrix}e\\f\end{bmatrix}.\label{eq:mainnet}
\end{equation}
With nonsingular M-matrices $A,D_f$ and nonnegative cross-layer blocks $B_f,C_f$, the linear system is Hurwitz stable exactly when
\begin{equation}
\rho(A^{-1}B_fD_f^{-1}C_f)<1.\label{eq:mainrho}
\end{equation}
The analytical development proves this positive-system criterion and discusses switched systems and nonlinear limitations. Negative cross-effects or changing operating points require a different stability analysis. This is not an empirically established collapse threshold.

Provider redundancy is a separate engineering issue. Several vendors may share upstream infrastructure, so provider counts alone do not establish independent failure risks. Deployment assessment should record common upstream dependencies and test fallback under outages. Neither task-use aggregates nor the classroom experiment identify these dependencies.

\subsection{Joint feasibility and decentralization}
The capability condition becomes particularly transparent after substituting $m=1-h-a$:
\begin{equation}
\eta[1+(\kappa-1)h-a]\geq r_H(\delta_H+\mu a),
\end{equation}
where $r_H=H_{\min}/(1-H_{\min})$. For each task this defines a half-space. Intersecting these half-spaces with the task simplices preserves convexity, but nonemptiness still needs checking. A sufficiently demanding floor can exclude every allocation, including human-only work when baseline depreciation exceeds feasible learning.

Suppose, additionally, the two nonnegative feedback blocks are multiplied by a common scalar $g(z)=g_0+\zeta\bar a$, with $g_0,\zeta\geq0$. Let $r_0$ denote the loop radius before multiplication. Requiring a margin $\rho\leq\bar r<1$ gives
\begin{equation}
(g_0+\zeta\bar a)^2r_0\leq\bar r.
\end{equation}
For $r_0>0$ and $\zeta>0$, this is the linear upper bound $\bar a\leq(\sqrt{\bar r/r_0}-g_0)/\zeta$. Together with the capability half-spaces, it yields a convex joint feasible region. The reduction requires this particular feedback law; arbitrary state-dependent network matrices need not produce convex constraints.

\begin{proposition}[Conditional joint allocation]
If the joint feasible region is nonempty and $C+R\succ0$, the constrained allocation has exactly one maximizer. For any feasible $z$, first-order optimality is equivalent to
\begin{equation}
\big[b-d-(C+R)z^*\big]^\top(z-z^*)\leq0.
\end{equation}
\end{proposition}
\begin{proof}
The region is closed and bounded because it is an intersection of closed half-spaces with a product of compact simplices. Continuity gives existence. The Hessian is $-(C+R)\prec0$, so strict concavity gives uniqueness and makes the variational inequality necessary and sufficient.
\end{proof}
This inequality also supplies a numerical audit: maximizing its left side over feasible allocations produces a first-order gap that must be nonpositive at the exact optimum. Our linked experiment uses a linear-programming oracle to check this gap, independently of the primary optimizer.

At a candidate social optimum, a linear charge with marginal vector $t=d+Rz^*$ aligns the private objective's gradient with the social gradient. With the same feasible set and strictly concave private surplus, the candidate then maximizes private surplus net of that charge. This implementation statement assumes the relevant externalities and optimum are known, constraints are enforceable and redistribution of revenue does not introduce omitted incentives. It is a theoretical analogue of pricing measured external costs, not a recommendation to levy a numerically specified AI tax.

The following analytical development retains the portfolio, withdrawal, cooperative-game, synchronization and nonlinear results. Their real-world parallels concern investment diversification, reversibility, participation and shared exposure. Each parallel inherits the corresponding assumptions; finite simulations alone cannot establish a general theorem or validate an empirical mechanism.

\section{A shared-fallback threshold under correlated outages}\label{sec:pooled-fallback}
The single-domain frontier in Appendix~\ref{sec:coordination} compares joint choice with a deliberately myopic rule. A stronger benchmark lets two domains anticipate returns and optimize their verification separately. We derive the conditions under which a shared fallback pool outperforms those separately optimized reserves. The role of verification capacity in AI economics is already recognized \citep{catalini2026,singh2026}; pooling and correlated failures have also been studied in other settings \citep{blierwong2026}. Our result states an exact boundary for this particular deployment architecture and does not assert priority over general risk-pooling theory.

Each domain chooses an autonomous share $a_i\in[0,A]$ with a common ceiling $A>0$. Its per-unit net task benefit is $\beta>0$. Verification investment $v$ provides $kv$ units of trained fallback at cost $cv$, with $k,c>0$. Two declared outage scenarios require recovered workloads $(a_1,\gamma a_2)$ and $(\gamma a_1,a_2)$, where $0\leq\gamma\leq1$. Thus $\gamma=0$ describes exclusive full outages and $\gamma=1$ a fully common outage. A shared pool may move trained capacity between domains without delay or loss. It requires $kv\geq\max\{a_1+\gamma a_2,\gamma a_1+a_2\}$. Under separate, non-transferable fallback, each domain requires $kv_i\geq a_i$. Both architectures choose their automation and investment with full knowledge of these assumptions. Put $p=c/k$. For a fixed set $N$ of partners and proper-coalition outside values $\bar v(C)$, define the balanced participation requirement
\begin{equation}\label{eq:balanced-threshold}
B=\max_{\alpha\geq0}\left\{\sum_{\varnothing\ne C\subsetneq N}\alpha_C\bar v(C):\sum_{C\ni i}\alpha_C=1\ (i\in N)\right\}.
\end{equation}
This is the least total transfer that satisfies every coalition floor under unrestricted transfers, as established in Theorem~\ref{thm:robust-joint}.

\begin{theorem}[Exact pooling and participation frontier]\label{thm:pooling}
The maximum net value with shared fallback and with forward-looking local fallback is respectively
\begin{equation}\label{eq:pooling-values}
V_P=A[2\beta-(1+\gamma)p]_+,\qquad
V_L=2A[\beta-p]_+,
\end{equation}
where $[x]_+=\max\{x,0\}$. Hence $V_P\geq V_L$, with a strict gain exactly when $\gamma<1$ and $\beta>(1+\gamma)p/2$. In particular, if
\begin{equation}\label{eq:pooling-window}
\frac{1+\gamma}{2}p<\beta\leq p,
\end{equation}
the pooled architecture earns positive net value. The local architecture earns zero and can choose zero deployment. At $\beta=p$, positive local shares also attain zero net value. For fixed coalition outside-option floors with balanced requirement $B$ defined in Eq.~\eqref{eq:balanced-threshold}, a fixed-transfer pooled partnership exists exactly when $V_P\geq B$; a local partnership exists exactly when $V_L\geq B$. Thus a pooling-only partnership exists precisely when $V_L<B\leq V_P$.
\end{theorem}
\begin{proof}
Since investment is costly, a pooled planner sets $v$ to the smallest feasible value. The worst-case recovered load has the identity
\begin{equation}
\max\{a_1+\gamma a_2,\gamma a_1+a_2\}
=\frac{1+\gamma}{2}(a_1+a_2)+\frac{1-\gamma}{2}|a_1-a_2|.
\end{equation}
At a fixed total share, a balanced choice $a_1=a_2$ minimizes the second term and is feasible because the domains have equal ceilings. If the coefficient $\beta-(1+\gamma)p/2$ is positive, the pooled planner sets both shares to $A$; if negative, it sets both to zero. This proves $V_P$. A local planner separately maximizes $(\beta-p)a_i$, proving $V_L$. For $\gamma<1$, the pooled per-unit cost is strictly below the local cost; comparing the piecewise values gives the stated strict-gain condition. The participation statements follow from the balanced-transfer theorem, applied to the same transferable net value in each architecture.
\end{proof}

\begin{figure}[htbp]\centering
\includegraphics[width=.80\linewidth]{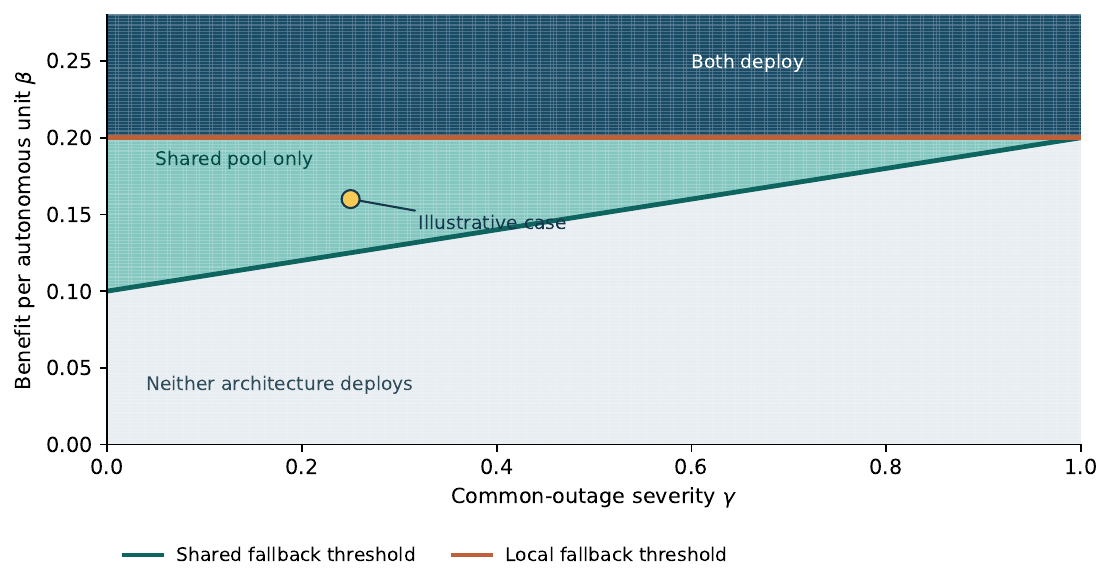}
\caption{Exact deployment regimes for $p=c/k=0.20$. The teal wedge is where a portable shared fallback pool supports positive deployment but separately optimized local reserves do not. The wedge closes at a fully common outage ($\gamma=1$). The marked case is hypothetical; the boundaries are analytical, not estimated confidence limits.}\label{fig:pooled-region}
\end{figure}

For example, let $A=0.40$, $k=2$, $c=0.40$, $\gamma=0.25$ and $\beta=0.16$. Then $p=0.20$ and the pooling threshold is $0.125$. Local design chooses $a_1=a_2=0$ and yields $V_L=0$. Pooled design chooses $a_1=a_2=0.40$, reserves $0.50$ units of fallback through $v=0.25$, and yields $V_P=0.028$. A balanced requirement $B=0.02$ admits a pooled fixed-transfer partnership but no local one. Raising $\gamma$ to one raises required pooled fallback to $0.80$ and eliminates this gain. These normalized values are illustrative. The independent linear programs in \texttt{code/pooled\_fallback.py} check the formula over a parameter grid, including the fully shared-failure boundary.

The theorem does not identify outage probabilities, worker skill dynamics or the real cost of making capacity portable. If establishing the pool requires a fixed cost $F$, its net value conditional on establishment is $V_P-F$. With an option to abstain at zero value, the best value available from the pooled architecture or abstention is $[V_P-F]_+$. A common upstream service can make $\gamma$ close to one; a pool that exists only on an organization chart would not satisfy the transferability assumption. Prospective outage drills and independent capability tests are therefore necessary before interpreting the threshold as a deployment recommendation.

\section{From results to deployment decisions}\label{sec:pathway}
The framework is intended to guide a sequence of decisions, not to prescribe a universal automation target. An organization first defines the task and the outcome that counts as useful work. It then measures total delivery costs, including checking and correction, and tests performance both with and without AI. These measurements inform a constrained deployment choice. Finally, the organization tests service recovery and agrees how workers, the firm and the provider share the resulting value. Table~\ref{tab:pathways} connects these steps to the evidence and specifies when a decision should be reconsidered.
\begin{table}[htbp]\centering\small
\caption{Action pathways and review triggers. These are proposed operational uses of the framework, not validated policy effects.}\label{tab:pathways}
\begin{tabularx}{\textwidth}{p{.19\textwidth}XX}\toprule Decision & Action supported by the framework & Outcome and revision trigger\\\midrule
Investment & Compare foundation, domain and verification spending using verified task value net of costs. & Reallocate when audited returns or costs change. Company data motivate scrutiny but do not identify the optimal split.\\
Delegation & Choose human-only, hybrid and autonomous shares subject to capability and risk constraints. & Reduce delegation if unaided performance falls below the agreed floor. Classroom evidence motivates this assessment.\\
Human fallback & Reserve trained recovery capacity and test it during simulated service loss. & Revise capacity when recovery fails or common dependencies change. Synthetic networks explain why provider counts alone are insufficient.\\
Partnership & Make outside options, sharing rules and enforceable obligations explicit. & Renegotiate if a party's participation condition fails. Game-theoretic feasibility is not evidence of contractual compliance.\\\bottomrule
\end{tabularx}
\end{table}

\subsection{Worked case: a hypothetical engineering-services team}\label{sec:worked}
Consider a team using AI for bounded document and design-checking tasks. Every coefficient below is assumed for illustration. No company in the financial panel supplies these parameters, and the example does not authorize autonomous safety-critical engineering decisions. The purpose is to show how the equations produce a complete decision and a reason to revise it.

The team has a fixed annual deployment budget of 100,000 currency units. Let $G,D,V$ be its fractions for foundation access, domain tools and verification. Task shares are $m=1-h-a$, $h$ and $a$. Let $q$ be trained fallback capacity, measured as a fraction of total task volume recoverable during an outage. Thus $q$ differs from the earlier effectiveness fraction $f$: when $a>0$, $f=q/a$. Standby capacity is not an additional normal-operation task share. We assume it can be redeployed during an outage, with the associated opportunity costs included below.

Write $x=(G,D,V,h,a,q)^\top$ and measure annual incremental net value in units of 100,000 currency units. A specific instance of the quadratic allocation and investment framework is
\begin{align}
\max_x\quad U(x)&=r^\top x-\tfrac12x^\top Cx-\tfrac12(a-q)^2,\label{eq:worked-objective}\\
r&=(0.6,1.0,0.4,1.2,1.8,-0.1)^\top,\nonumber\\
C&=\operatorname{diag}(2,2,1,2,2,1)-0.3(e_2e_4^\top+e_4e_2^\top).\nonumber
\end{align}
Here $e_i$ is the $i$th coordinate vector. The cross-term represents complementarity between domain tools and hybrid work. The negative linear coefficient on $q$ and its quadratic cost price standby capacity. The final term prices residual service exposure. It is an assumed risk-adjusted penalty, not an estimated outage probability. All returns are incremental to an agreed human-only baseline and net of the fixed deployment budget and other real costs. Transfers among partners are allocated afterwards and are not deducted twice.

In addition to $0\leq x_i\leq1$, impose
\begin{align}
G+D+V&=1,& h+a&\leq1,\\
q&\leq2V,&q&\leq a,&q&\leq1-\tfrac12h-a,\label{eq:worked-capacity}\\
1-\tfrac12h-a&\geq\frac{H_{\min}}{1-H_{\min}}(0.1+0.4a).\label{eq:worked-floor}
\end{align}
The fallback limits represent verification-supported capacity, autonomous work available to recover, and available human capacity. They are illustrative engineering assumptions requiring operational measurement. The capability constraint follows directly from Eq.~\eqref{eq:mainfloor} with $\eta=1$, $\kappa=0.5$, $\delta_H=0.1$ and $\mu=0.4$ in a common normalized time unit. The base floor is $H_{\min}=0.60$, and initial capability is assumed to meet it. A fixed budget permits joint choice of its composition and deployment, but does not optimize the size of the budget itself.

The feasible set is convex. The objective's negative Hessian is $C+uu^\top$, where $u=(0,0,0,0,1,-1)^\top$, and its smallest eigenvalue is 1. The optimizer is therefore unique. An independent active-constraint linear-system calculation reproduces the solution within $1.2\times10^{-7}$ per coordinate. A linear-programming oracle gives a first-order gap below $10^{-6}$ for the base case and all 31 sensitivity cases. These checks verify the declared optimization, not its assumed economic coefficients.

\begin{table}[htbp]\centering\small
\caption{Joint decisions in the illustrative case. Currency figures are rounded. Both scenarios use the same assumed budget and return coefficients.}\label{tab:worked}
\begin{tabular}{lrr}\toprule Decision or outcome & Floor 0.60 & Floor 0.75\\\midrule
Foundation investment &22,959&22,999\\
Domain-tool investment &51,124&51,003\\
Verification investment &25,918&25,998\\
Human-only tasks (\%) &9.45&26.95\\
Hybrid tasks (\%) &54.43&53.36\\
Autonomous tasks (\%) &36.11&19.69\\
Fallback capacity (\% of all tasks) &13.06&4.85\\
Residual autonomous outage exposure (\%) &23.06&14.85\\
Independent capability at equilibrium &0.60&0.75\\
Annual incremental net value &131,686&114,106\\\bottomrule
\end{tabular}
\end{table}

\begin{figure}[htbp]\centering
\includegraphics[width=.98\linewidth]{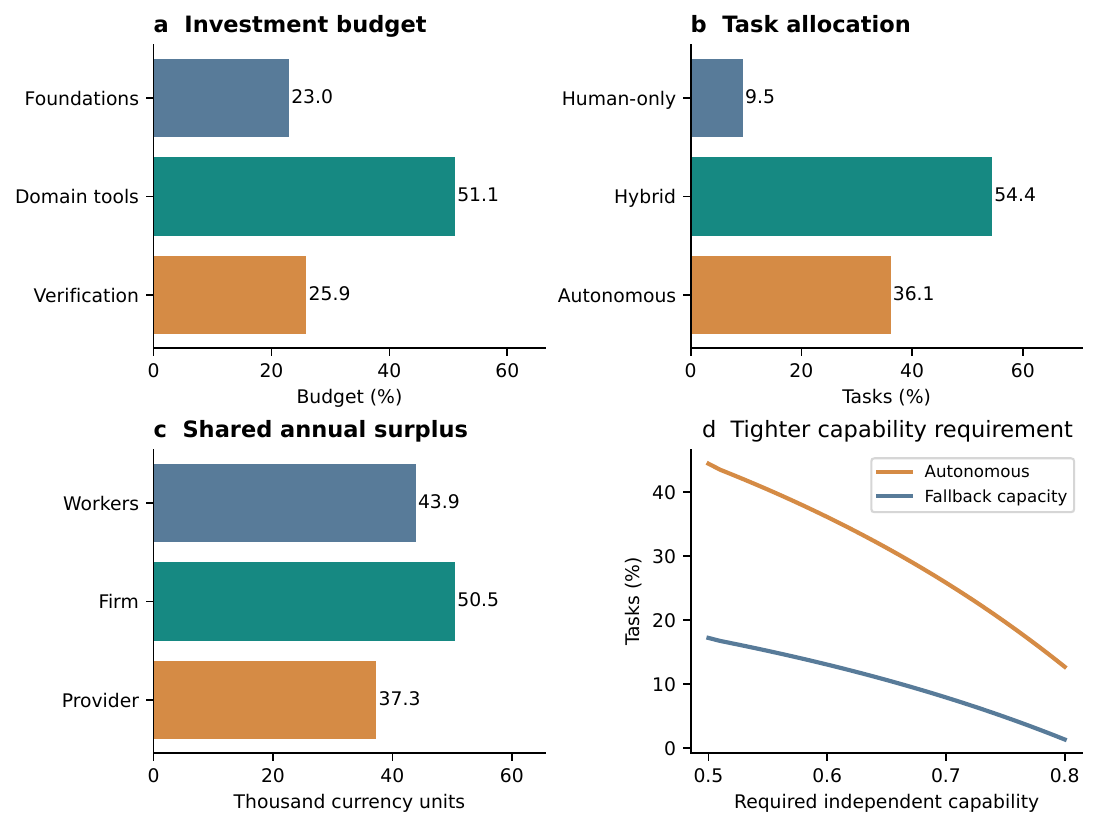}
\caption{An integrated illustrative deployment decision. (a) Budget composition, (b) normal-operation task shares and (c) the cooperative allocation of net value at a capability floor of 0.60. (d) Re-optimization as the required capability floor increases. Fallback capacity is a fraction of all tasks, not a fourth task mode. All inputs are hypothetical and the curves are deterministic scenario calculations, not confidence intervals or empirical forecasts.}\label{fig:worked}
\end{figure}

The base solution assigns about half the investment to domain tools while retaining foundation access and verification. Hybrid work accounts for the largest task share. Fallback recovers 13.06\% of total tasks, or 36.16\% of autonomous volume, under the assumed outage scenario. Residual exposure remains positive because capacity costs money. This is a conditional trade-off, not a claim of complete safety.

Raising the required capability floor to 0.75 reduces autonomous work from 36.11\% to 19.69\% and raises human-only work to 26.95\%. The annual incremental net value falls by about 17,580 currency units. Absolute standby capacity also falls because there is less autonomous work to recover. Residual exposure nevertheless declines. In this model, stronger capability protection is primarily achieved through task allocation, rather than a large change in the investment mix. The curve in Figure~\ref{fig:worked} shows that this conclusion is specific to the stated coefficients.

\subsection{Sharing value and sustaining the agreement}
Let $S=131{,}685.86$ denote base-case annual incremental net value before transfers. For workers $W$, the firm $F$ and the provider $A$, assign hypothetical singleton values $(0.10,0.15,0.05)S$. For a coalition $K$, define
\begin{equation}
v(K)=S\left[\sum_{i\in K}b_i+0.10\binom{|K|}{2}+0.40\,\mathbf1\{K=\{W,F,A\}\}\right],\qquad b=(0.10,0.15,0.05).
\end{equation}
These values describe attainable net surplus under the same accounting convention. Positive pair and three-party complementarities make this game supermodular. Its Shapley allocation is $(1/3,23/60,17/60)S$, giving workers 43,895, the firm 50,480 and the provider 37,311 currency units. The allocations sum to the available surplus and exceed every singleton and two-party coalition value. The script enumerates all six participant orderings and all coalition constraints. These allocations divide an assumed transferable, risk-adjusted value, not guaranteed cash receipts, total wages or revenues. Contractual payments would have to depend on realized distributable surplus and financing capacity. A different outside option or bargaining rule would produce a different agreement.

Coalitional feasibility does not by itself guarantee compliance over time. As a separate illustration of Proposition~\ref{prop:game}, take normalized stage payoffs $T=5$, $R=3$, $P=1$, $S_{\rm stage}=0$. The required discount factor is $(T-R)/(T-P)=0.5$. An assumed factor of 0.8 meets that condition under perfect monitoring and indefinite repetition. These normalized utilities are not the monetary coalition payoffs above. Actual contracts require observable obligations and credible enforcement, and the example does not estimate those properties.

\subsection{How an organization would use the case}
The operational pathway is to estimate task-specific values and costs, agree a capability floor, measure feasible recovery capacity, solve the joint allocation, and negotiate sharing only after positive net value is established. Unaided assessments and outage drills then test the constraints. If observed performance falls below the floor, or recovery capacity fails a drill, the team revises the parameters and reduces delegation until a feasible allocation is restored. If no feasible allocation or acceptable sharing arrangement exists, the model does not recommend proceeding. Thresholds, reassessment intervals and evidence sufficient to expand deployment must be specified for the task before implementation. The worked case supplies the calculation and decision logic, while the empirical sections identify which measurements are currently supported and which remain to be collected.

\section{Robust deployment and participation certificates}\label{sec:robust-joint}
A single assumed parameter vector cannot establish that an organization's choice will remain feasible when task returns, skill loss or outage recovery differ from expectations. We therefore join robust deployment and coalition participation in a finite-scenario model. The result uses established linear-programming and cooperative-game duality. Its contribution here is a common, auditable decision certificate, rather than a claim that those general duality principles are new \citep{boyd2004,shapley1953}.

Let $z\in\R^d$ collect investment, task and fallback choices. Stack every physical, budget, capability and outage inequality across scenarios into $Az\leq b$, with equality constraints $Ez=e$. Call the feasible set $P_R$. For scenario $s\in\{1,\ldots,m\}$ let net transferable surplus be $S_s(z)=c_s^\top z-K_s$, where $K_s$ includes real costs under one accounting convention. The affine form is a local approximation or a conservative lower bound to a nonlinear benefit function. Define $t^*=\max_{z\in P_R}\min_sS_s(z)$.

For the finite player set $N$ of workers, firm and provider, let $v_s(C)$ be the value available to every nonempty proper coalition $C\subsetneq N$. A fixed transfer vector $y$ is chosen before the scenario is known. Write $\bar v(C)=\max_s v_s(C)$. We require $\sum_{i\in C}y_i\geq\bar v(C)$ for every proper coalition and $\sum_i y_i=t$, where $t$ is the worst-case distributable surplus. This is a conservative fixed-transfer rule. It does not allow state-contingent renegotiation.

\begin{theorem}[Joint robust feasibility certificate]\label{thm:robust-joint}
Assume $P_R$ is bounded, the scenario set is finite and nonempty, and the finite player set has at least two members. (i) $P_R$ is nonempty if and only if no multipliers $\lambda\geq0$ and unrestricted $\nu$ satisfy $\lambda^\top A+\nu^\top E=0$ and $\lambda^\top b+\nu^\top e<0$. (ii) At any fixed $t$, a transfer meeting all proper-coalition floors and summing to $t$ exists if and only if
\begin{equation}\label{eq:balanced-deployment}
\sum_{C\subsetneq N,\ C\ne\varnothing}\alpha_C\bar v(C)\leq t
\end{equation}
for every nonnegative balanced collection $\alpha$ with $\sum_{C\ni i}\alpha_C=1$ for all $i\in N$. (iii) A joint robust deployment and fixed transfer exist if and only if the deployment test in (i) passes and $t^*$ is at least the maximum left side of Eq.~\eqref{eq:balanced-deployment}. To demand positive net joint gain, additionally require $t^*>0$.
\end{theorem}
\begin{proof}
For (i), if $z$ is feasible then $0=\lambda^\top Az+\nu^\top Ez\leq\lambda^\top b+\nu^\top e$, contradicting a strict negative certificate. The reverse implication is Farkas' alternative for mixed affine inequalities and equalities. For necessity in (ii), multiply each coalition floor by $\alpha_C$ and sum. Balance gives $\sum_C\alpha_Cy(C)=\sum_i y_i=t$. For sufficiency, minimize $\sum_i y_i$ over unrestricted transfers subject to the coalition floors. Its linear-programming dual maximizes $\sum_C\alpha_C\bar v(C)$ over balanced $\alpha\geq0$. The primal is feasible and bounded below, so strong duality applies. If its minimum is below $t$, increase a transfer to reach total $t$ while preserving every lower bound. For (iii), boundedness and continuity give an optimizer for $t^*$ whenever $P_R$ is nonempty. Necessity follows from (ii) with $t\leq t^*$; sufficiency follows by selecting that optimizer and its feasible transfer. The optional gain condition is immediate.
\end{proof}

This certificate distinguishes physical infeasibility from failed partnership. The balanced inequalities are a standard core condition, and the optimization can be solved as a linear program for finite affine scenarios. The result is conditional on credible uncertainty sets, transferable surplus and unconstrained transfers. With legal, contractual or distributional restrictions on transfers, those bounds must be added to the transfer program and the simple balanced condition alone no longer suffices. Existing work on human fallback as skill investment \citep{singh2026} and cooperative conic programs \citep{martinez2026} makes broad priority claims inappropriate.

\subsection{A stress test with failure cases}
The reproducible script \texttt{code/robust\_feasibility.py} illustrates the theorem using $z=(h,a,q)$, hybrid, autonomous and fallback shares, with human-only share $m=1-h-a$. Two hypothetical skill scenarios use autonomous depreciation coefficients 0.4 and 0.7. Both impose $H_{\min}=0.6$, $q\leq a$, $q\leq1-0.5h-a$ and residual outage exposure $a-q\leq0.10$. Net value, after a fixed real cost of 0.10 normalized units, is $0.25h+0.60a-0.05q-0.10$.

The robust optimum is $(h,a,q)=(0.7742,0.2258,0.1258)$ and $t^*=0.2227$. The gross affine task benefit is 0.3290 units, fallback cost is 0.0063 and the fixed real cost is 0.1000, giving the stated net value after rounding. The adverse skill requirement and outage ceiling bind. Independently specified singleton outside values of 0.02 and pair values of 0.05 permit equal transfers of 0.0742, satisfying every proper-coalition floor. Increasing the three singleton outside values to 0.25 each makes a fixed partnership impossible, because their combined demand of 0.75 exceeds $t^*$. Separately, adding $q\geq a+0.10$ contradicts the physical bound $q\leq a$, so no deployment can pass the operational test. The script checks both failures with linear programs and archives their residuals. These are hypothetical stress tests, not estimates of engineering-sector returns.

\section{Numerical consequences across allocation and networks}\label{sec:numerical-synthesis}
The worked organization in Section~\ref{sec:worked} evaluates one joint choice. We next examine whether the broader allocation and network mechanisms yield consistent conclusions across declared synthetic settings. These computations test the mathematics and expose sensitivity. They do not estimate economy-wide treatment effects.

\subsection{Joint allocation and a resilience margin}
In a four-sector numerical example, the private choice has mean autonomous task share 0.55421, minimum equilibrium capability 0.31138 and network loop radius 1.54886. Under the stated social objective the corresponding values are 0.32428, 0.42275 and 0.99975. Requiring capability at least 0.45 and radius at most 0.90 gives mean autonomy 0.27617, capability 0.45000 and radius 0.90000. Normalized surplus falls from 1.25057 to 1.24175 relative to the unconstrained social choice, a difference of 0.00882 (Table~\ref{tab:allocation}). The allocation is independently checked with a projected-gradient solution and a linear-programming first-order oracle. These targets and coefficients are assumptions, so the small surplus difference is not a measured price of resilience.

\subsection{Concentrated links change the stability margin}
\begin{figure}[htbp]\centering
\includegraphics[width=.95\linewidth]{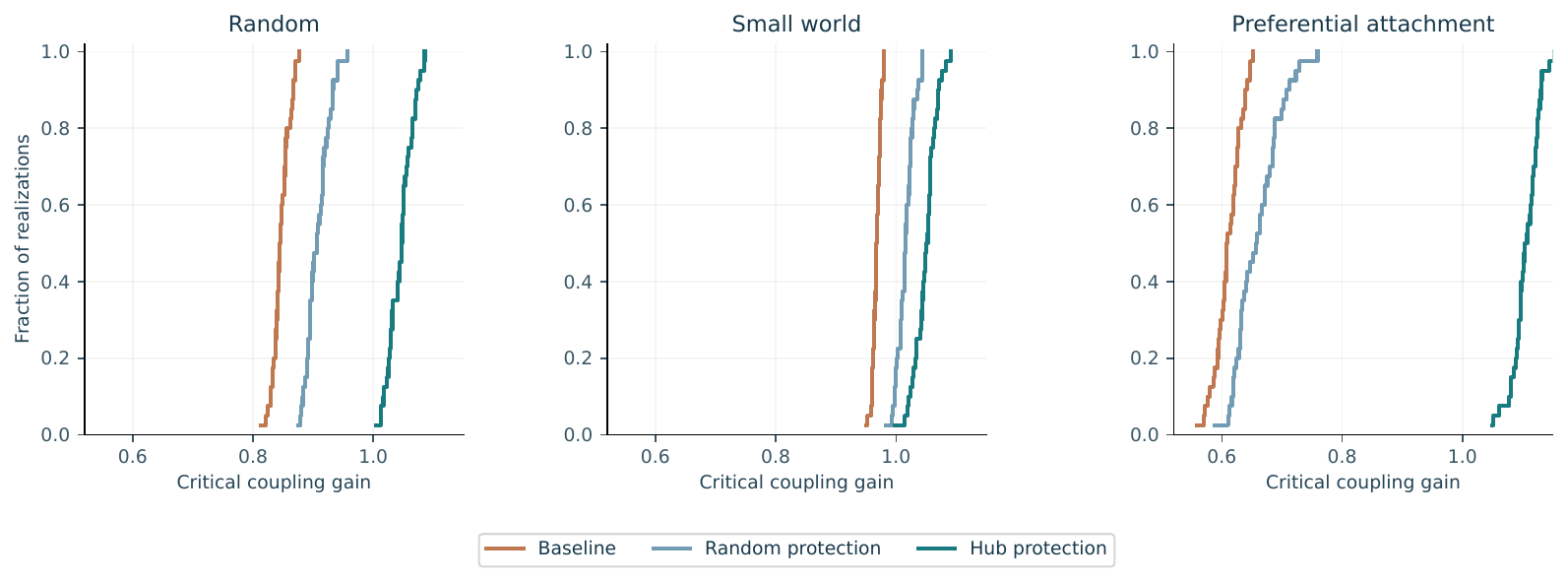}
\caption{Synthetic network threshold comparison. Empirical cumulative distributions of the critical coupling gain across 40 graphs per topology, each with 120 nodes and 351 edges. Baseline, random-node protection and highest-degree-node protection use the same graph realizations and protect 12 nodes. Curves represent controlled model variation, not observed industry or service-network risks.}\label{fig:main-network-threshold}
\end{figure}

We also compare 40 seeded graphs of each of three mechanisms, holding 120 nodes and 351 edges fixed. Median critical coupling gains are 0.84515 for random graphs, 0.96727 for rewired rings and 0.60860 for preferential-attachment graphs. Protecting the 12 highest-degree nodes raises the corresponding medians to 1.04747, 1.05108 and 1.10526. The stronger response in the preferential-attachment ensemble follows from its concentrated links under this particular symmetric linear transmission model. Figure~\ref{fig:main-network-threshold} and the integrated network appendix give the threshold distributions, trajectories and algebra. Equal node counts do not mean equal protection cost, and these ensembles are not fitted to observed AI-service dependencies.

A 20,000-draw perturbation of the four-sector feedback entries places the fifth, median and ninety-fifth percentiles of critical gain at 1.15384, 1.22498 and 1.30478. At assumed gain 1.2, 29.16\% of draws cross the linear instability boundary. This is sensitivity under the declared perturbation distribution, not a real-world failure probability. Together, the numerical studies suggest three auditable organizational actions: measure shared upstream exposure, maintain a margin around estimated feedback thresholds and compare protection by cost as well as by node count. The pooling theorem adds a fourth action: train and test fallback before treating it as available capacity.

\section{Job morphology: tasks, skills and future work}\label{sec:job-morphology}
A job is neither a single task nor a fixed label. We use \emph{job morphology} to mean the evolving configuration of its tasks, the skills practised through those tasks, human--AI handoffs, physical and social obligations, fallback duties and claims on the resulting value. This is a proposed analytical lens. It does not imply that occupations transform in one uniform sequence. Task-based economic models already establish that technology can replace, complement and create tasks \citep{acemoglu2018,acemoglu2019}; recent work also stresses pro-worker task creation and endogenous learning \citep{acemogluautorjohnson2026,afrouzi2026}. The skill-portfolio framing is already present in recent work \citep{wangjiao2026,skilling2026}. Our narrower question is whether the resulting role retains sufficient practice and portable recovery capacity when AI services fail.

\subsection{A public-data description of task portfolios}
We link the Anthropic Economic Index task-penetration and occupation-exposure files hosted on Hugging Face to O*NET 31.0 task statements and importance ratings \citep{anthropiclabor2026,onet31}. Normalized text matches 18,680 of 18,838 O*NET task statements. We keep only tasks with a matched penetration and a nonsuppressed importance rating, then retain 597 occupations that also have an Anthropic exposure value. Within an occupation, the \emph{task-use footprint} is the importance-weighted mean of published task penetration. The \emph{unobserved core share} is the importance share of core tasks whose published penetration is zero. Importance is an occupational rating, not task hours, and zero penetration means no use recorded in this published file, not that AI cannot perform the task. The published occupation exposure is a different composite measure, so we do not equate it with our footprint.

\begin{figure}[htbp]\centering
\includegraphics[width=.98\linewidth]{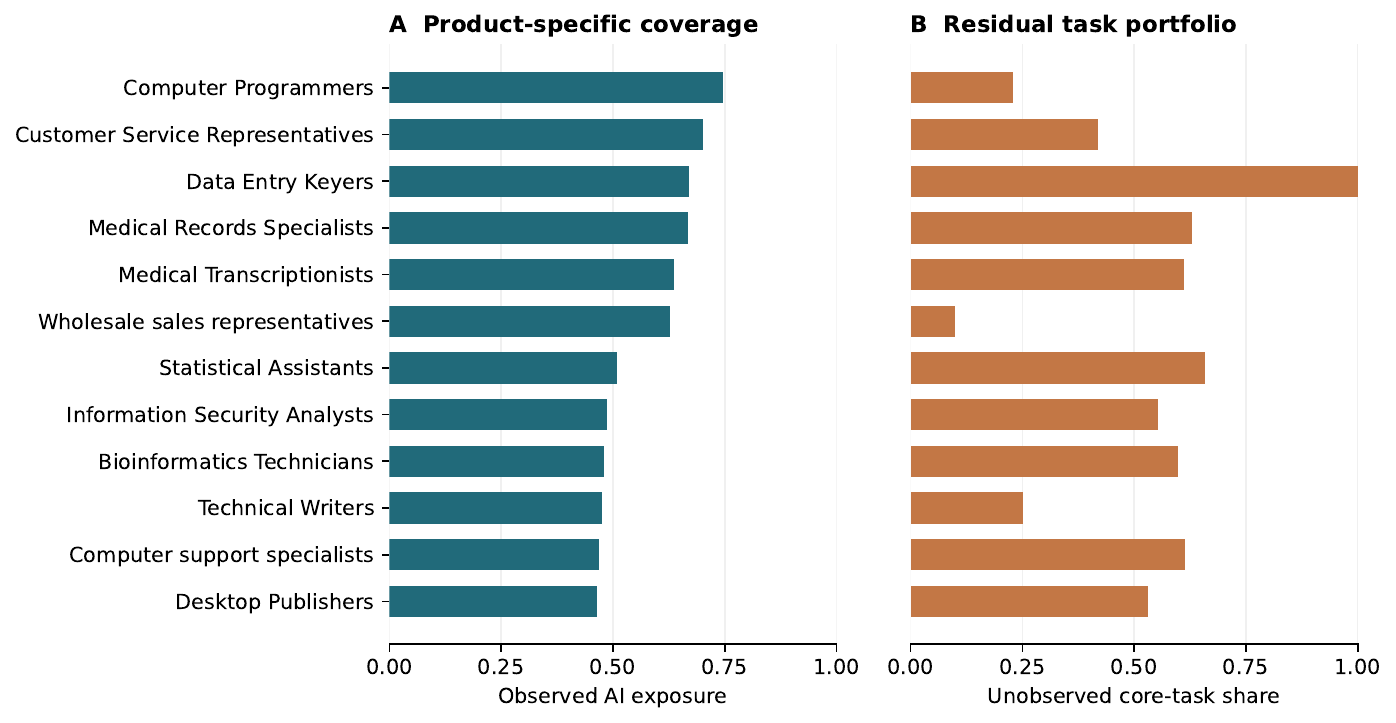}
\caption{Descriptive task morphology for the 12 highest-exposure occupations in the linked sample. Panel A is Anthropic's published observed-exposure score. Panel B is our importance-weighted share of O*NET core tasks with zero published task penetration. The two measures have different definitions and should not be subtracted. They are not forecasts of job loss or a measure of retained human competence.}\label{fig:job-morphology}
\end{figure}

Among the 60 retained occupations with published observed exposure above 0.25, the median unobserved core share is 0.612, and 51 of 60 exceed 0.5. With equal task weights instead of importance ratings, the median is 0.617 and the same 51 occupations exceed 0.5. Figure~\ref{fig:job-morphology} shows the 12 occupations with highest published exposure in this linked sample. Computer programmers have exposure 0.745 and an unobserved core share of 0.229; customer-service representatives have exposure 0.701 and a share of 0.420. These contrasts describe different task portfolios even among highly exposed roles. They do not show that the residual tasks are safe, valuable, immune to AI or sufficient to preserve employment. The provider-specific sampling, task mapping, importance ratings and exclusion of suppressed ratings limit population inference. The O*NET data are adapted under CC BY 4.0 with attribution to the U.S. Department of Labor/Employment and Training Administration; the agency has not approved or tested our modifications. The crosswalk, source hashes, filters and occupation-level outputs are reproducible from \texttt{code/job\_morphology.py}.

The O*NET 31.0 database links tasks to detailed work activities and separately links essential and transferable skills to broader activities \citep{onet31}. We use the activity hierarchy to derive a many-to-many occupation--skill crosswalk, archived as an exploratory audit. This derived crosswalk is not the separately validated O*NET Skills--Task Library \citep{onetskill2026}. A linked task's AI use does not measure whether a worker's skill has improved or decayed; broad activity links may overstate specific task--skill relationships. Measuring skill renewal still requires repeated unaided performance and records of actual task practice.

\subsection{Conditional pathways for jobs and skill development}
The framework suggests conditional role changes rather than a ranking of occupations destined to disappear. In documentation-heavy roles, routine drafting may move to AI while human work shifts toward exception handling, verification, customer interpretation and accountability. In engineering and medicine, specialized systems may assist bounded calculations and evidence retrieval, while physical intervention, diagnosis or design sign-off require domain-specific validation. In care and service roles, social coordination and embodied activity can coexist with automated paperwork. Across these settings, a portable fallback pool creates value only if workers remain trained, cross-domain switching is feasible and outages are not fully common, as Theorem~\ref{thm:pooling} states.

A less desirable pathway is an apprenticeship gap: if the tasks through which novices learn are delegated, future experts and fallback operators may become scarce. This is a plausible mechanism supported by learning research and directly related skill theory, not an estimate from the task-use file \citep{bastani2025,singh2026,afrouzi2026,skilling2026}. Conversely, an early-career experiment finds AI-enabled task expansion in its studied setting \citep{taskexpansion2026}; neither direction should be universalized. A practical design therefore pairs assisted output metrics with scheduled unaided work, supervised rotations, delayed skill assessments and outage drills. New roles may include domain-tool evaluation, audit of model outputs, cross-trained recovery, workflow integration and safety governance. Whether these roles offset displaced tasks depends on demand, wages, firm organization, bargaining and policy; this paper does not forecast their number.

Firm skill demand may also shift through organization design, independently of measured task use \citep{skilldeprioritization2026}. The distinction between expert systems and general-purpose systems is similarly empirical. The relevant comparison is matched task value after integration, verification, errors and human learning costs. Public task-use data alone cannot establish that engineering or medical specialists outperform general models. Job morphology also has a psychological dimension: perceived agency, security and trust can alter adoption and cooperation, but those effects must be measured rather than inferred from exposure. For each occupation or workplace, the proposed research unit is a longitudinal \emph{task--skill--dependency graph}: tasks and their time weights, skills practised unaided, AI assistance modes, shared upstream services, recovery capacity and compensation. Its changes, rather than a single exposure score, would test whether human--AI growth is productive and durable.

\section{Economic interpretation, deployment choices and limits}
The combined evidence supports a conditional account of human--AI mutualism. Returns with assistance, independent capability, creative quality, common-input exposure and perceived legitimacy are separate outcomes. In the classroom reanalysis, practice gains coexist with a negative unrestricted-AI estimate on the immediate unaided assessment, with uncertainty increasing after multiplicity adjustment. In the creativity reanalysis, five-idea usefulness remains supported under crossed clustering and adjustment, while lexical-diversity sensitivity is inconclusive. These results support explicit evaluation design; they do not show inevitable loss of human thinking.

\subsection{Specialized intelligence as a testable investment strategy}
The investment model makes a concrete proposition: allocate capital to general capability, domain knowledge and verification according to marginal verified value, cost and shared risk. Engineering, physical and medical applications may make those quantities easier to measure through constraints, task completion and independently validated outcomes. The BEA evidence shows that their input structures differ, while the financial panel shows that investment pressure is not uniform across firms. Neither comparison establishes that a specialist company or model has a higher causal return than a general-purpose alternative.

A decisive test therefore compares general, specialized and mixed systems on the same bounded task, at matched budgets, with held-out conditions, human verification time and severe-error costs included. Outcomes should include useful throughput, abstention, calibration and successful recovery after assistance is removed. A favourable result in one domain justifies a local allocation, not a universal replacement of general research. Claims of superintelligence, inevitability of a bubble or foolproof safety are outside what these observations identify.

\subsection{Automation, withdrawal and durable gains}
The capability floor and withdrawal rule provide conditions under which reduced delegation is rational despite short-run throughput costs. These conditions should be estimated for tasks rather than assigned to whole industries using an exposure score. The observed industry profiles can prioritize common-input audits; the classroom study motivates unaided assessments; neither measures the optimal automation share in hospitals or engineering firms. Clinical, physical and scientific deployment additionally requires endpoint-specific validation.

The cooperative-game results require positive joint surplus and a feasible division that exceeds each party's outside option. Repeated cooperation also requires that future benefits outweigh deviations and that promised transfers or fallback rights are credible. Perception evidence from the creativity study gives a narrow empirical reason to measure disclosure and compensation preferences, but it does not estimate bargaining weights, enforceability or worker fear. Combining these measured preferences with prospective contract outcomes is necessary before claiming that a particular partnership is durable.

\subsection{What remains unidentified}
Observed price appreciation and cash reinvestment do not establish an AI bubble. The valuation scenarios show how to translate a specified payout multiple into growth requirements, but do not compare observed capitalization with independently estimated AI cash flows. Likewise, the BEA projection represents shared input composition, not firm-level provider dependencies, and the synthetic spectral thresholds are not empirical collapse thresholds. No causal psychological feedback coefficient, long-run skill-depreciation rate or welfare-optimal autonomous share is estimated.

The contribution is therefore a mathematically explicit decision framework with several reproducible empirical anchors, a descriptive account of task portfolios and refutation checks. The process-control reanalysis also shows why faster recovery from a plant fault cannot be equated with a safe outcome or with recovery after an AI-service outage. A stronger integrated causal claim would require linked task practice, delayed unaided capability, outage performance, investment costs, provider exposures and perceptions over time. Reporting inconclusive robustness checks and unresolved source discrepancies is essential to making the proposed strategy falsifiable.

\section{Conclusion}
A shared human reserve can make AI deployment viable when separate reserves cost more than automation returns. The gain depends on how much outages overlap and whether trained staff can switch domains. Even when pooling pays, the partnership requires enough surplus to meet coalition participation constraints. The worked case shows how an organization can compare this choice with lower automation, a different investment mix and a feasible division of gains.

The public analyses give organizations distinct outcomes to track: task practice, independent performance and recovery safety. They leave open whether protected practice improves the same workers' safety and performance during later AI outages. A field test that links these measurements would show whether the fallback capacity assumed by the model is available when needed.

\section*{Data and reproducibility}
The source package contains raw public inputs, SHA-256 manifests, executable scripts and derived results. The market analysis records SEC tags, accession numbers and fiscal periods and archives the price-vendor responses. The industry analysis retains the signed BEA table and documents its nonnegative visualization projection. The creativity analysis uses the original processed data and code, without regenerating embeddings or sending story text to an external service. Classroom and provider-data checks are retained. All analyses are secondary; no new participants were recruited. Business-survey results are published-table evidence, not confidential-microdata replication. Conceptual artwork is AI-generated; quantitative plots are computed from the documented data or declared synthetic models.

\FloatBarrier
\phantomsection

\FloatBarrier
\appendix
\section*{Appendices: mathematical development and evidence audits}
All extended mathematical material is retained below. Proofs establish conditional results under their assumptions; numerical examples verify particular cases and illustrate mechanisms, rather than proving universal statements. Parallels to real economies are implications requiring measured parameters. Appendices use full-width equations and tables for legibility within this same manuscript.
\section{A coordination threshold for deployment}\label{sec:coordination}
The main question is whether choosing verification investment before task allocation can forfeit value that a joint decision would create. The following reduced case makes that loss, its boundary and its participation requirement explicit. It is a conditional decision result, not an estimated law of AI adoption.

Let $a\in[0,A]$ be the autonomous share allowed by an independently chosen capability floor, $q$ the trained fallback share and $v$ verification investment. Suppose $0\leq q\leq a$, $q\leq kv$, and the residual outage exposure must obey $a-q\leq r$, where $k>0$, $0\leq r<A$, and enough budget is available for $v\leq(A-r)/k$. In scenario $s$, each autonomous unit adds $b_s>0$ of net benefit before verification, and verification costs $cv$, $c>0$. Write $\beta=\min_s b_s$. A fixed three-party transfer must satisfy coalition outside values $\bar v(C)$ in every scenario. Let $B$ be the balanced outside-option requirement in Eq.~\eqref{eq:balanced-threshold}.
This is the least total transferable value that can meet all coalition floors, by the balanced-collection duality proved in Theorem~\ref{thm:robust-joint}. For this reduced model we take benefits and costs in the same annual units, with no unmodelled fixed cost.

\begin{theorem}[Exact coordination and participation threshold]\label{thm:coordination}
Under the assumptions above, the joint robust optimum is
\begin{equation}\label{eq:coordination-frontier}
T_J=\beta r+\max\{0,(\beta-c/k)(A-r)\}.
\end{equation}
If $\beta>c/k$, a maximizer is $(a,q,v)=(A,A-r,(A-r)/k)$; if $\beta<c/k$, one is $(r,0,0)$. At equality every $a\in[r,A]$, with $q=a-r$ and $v=(a-r)/k$, is optimal. A policy that irreversibly chooses the cheapest verification investment before considering task value selects $v=0$ and can attain only $T_S=\beta r$. Thus the exact value of coordinating the choices is $\max\{0,(\beta-c/k)(A-r)\}$. A robust fixed-transfer partnership exists at the joint optimum exactly when $T_J\geq B$. In particular, when $B>\beta r$ it exists exactly when
\begin{equation}\label{eq:joint-success}
\beta>c/k\quad\text{and}\quad (\beta-c/k)(A-r)\geq B-\beta r.
\end{equation}
\end{theorem}
\begin{proof}
At fixed $a$, positive verification cost makes the least feasible fallback and investment optimal: $q=(a-r)_+$ and $v=(a-r)_+/k$. Robust surplus is therefore $\beta a-(c/k)(a-r)_+$. It rises with $a$ on $[0,r]$ and has slope $\beta-c/k$ on $[r,A]$. This proves the maximizers and Eq.~\eqref{eq:coordination-frontier}. With $v=0$, $q=0$ and the outage constraint restricts $a\leq r$, proving $T_S$. The fixed-transfer statement follows from the balanced dual condition; substituting the frontier yields Eq.~\eqref{eq:joint-success} when $B>\beta r$.
\end{proof}

The theorem supplies a usable decision sequence. Measure a lower bound $\beta$ on task value, the verified conversion rate $k$, the real cost $c$, the capability ceiling $A$, the tolerated exposure $r$, and parties' outside options. Expand autonomous deployment beyond $r$ only if its worst-case marginal value exceeds $c/k$. Then check whether the extra value covers the participation gap $B-\beta r$. If either test fails, retain the smaller deployment or change the design, budget or proposed sharing arrangement. This comparison is deliberately to a specified sequential rule; an informed sequential planner that anticipates future benefits can choose the same investment as the joint optimizer.

For an illustrative calculation take $A=0.60$, $r=0.10$, $k=2$, $c=0.40$, and scenario benefits $b_s\in\{0.35,0.45\}$. Then $\beta=0.35$, $c/k=0.20$, $T_S=0.035$, $T_J=0.110$, and the coordination gain is $0.075$ normalized annual units. At the joint optimum $a=0.60$, $q=0.50$, $v=0.25$. If the balanced outside-option requirement is $B=0.08$, joint design supports participation and the sequential rule does not. If $B=0.12$, even the joint design fails. If $\beta$ falls to 0.18, the best joint decision withdraws to $a=r$ and the coordination gain vanishes. These are assumptions, not estimates. An independent linear program and a parameter-grid check in \texttt{code/coordination\_gap.py} reproduce the piecewise frontier and transfer thresholds.

The mathematical step here is an exact boundary for a specific coupled deployment problem. Piecewise linear optimization, robust worst-case objectives and balanced games are established tools. We do not claim that complementarity or their duality was first discovered here. The contribution is the auditable success, withdrawal and participation frontier in common operational quantities, together with its comparison to a clearly defined simpler policy. The extended quadratic, dynamic and network models in the appendices test how far this reduced frontier can be generalized; they do not inherit this theorem without their own assumptions.

\section{Mathematical formulation of hybrid economic mutualism}\label{sec:model}
\subsection{Agents, scales and accounting conventions}
Let $s\in\{1,\ldots,S\}$ index industries, $k\in\mathcal K_s$ index task classes, $i$ firms, $j$ workers or households, and $p$ AI service or infrastructure providers. The time unit is a year in a future empirical implementation and a dimensionless period in the numerical checks. A baseline market consists of humans, firms and institutions. Artificial agents are represented by their capabilities and infrastructure; owners and providers make strategic investment decisions. This avoids conflating current software with the autonomous populations considered by \citet{lo2026}. Monetary flows are real currency per period; stocks are real currency or normalized capability units. For the reduced mathematical problems, all monetary quantities are divided by a common reference surplus and all task shares are dimensionless.

For each task $\ell=(s,k)$, let $m_\ell,h_\ell,a_\ell$ denote the fractions executed by humans without AI, human--AI teams, and autonomous systems, respectively. The weights $q_\ell\geq0$ define the volume or baseline expenditure of tasks, with $\sum_{k\in\mathcal K_s}q_{sk}=1$ within sector when used as shares. Define
\begin{equation}
 m_\ell+h_\ell+a_\ell=1,\qquad m_\ell,h_\ell,a_\ell\geq0,\qquad z=(h^\top,a^\top)^\top\in\mathcal Z,\label{eq:simplex}
\end{equation}
where $\mathcal Z$ is the product of triangular simplices $\{(h,a):h,a\geq0,h+a\leq1\}$. Shares refer to task volume, not the fraction of workers dismissed. Hybrid work includes active human verification and meaningful human judgement. A task nominally requiring a human signature but executed without substantive review should be classified by its actual decision structure. The coding rules must be fixed before comparing datasets.

Let $\theta\in\Delta_3$ allocate AI investment among general capability $G$, domain-grounded capability $D$, and verification/fallback $V$. Embodied systems may have general or specialized components; their hardware expenditure is classified consistently within the first two categories or separately in an expanded accounting system. A mixed portfolio is admissible. Each mode $r\in\{m,h,a\}$ has a quality-adjusted task yield $v_{\ell r}(H,K^G,K^D,\tau)$ and direct cost $c_{\ell r}$. The state $H$ represents independent human capability, $K^G,K^D$ productive AI capital, and $\tau$ appropriately calibrated reliance. The conditional net contribution of mode $r$ is $n_{\ell r}=q_\ell(v_{\ell r}-c_{\ell r})$ in common reference units. Define $b_{\ell h}=n_{\ell h}-n_{\ell m}$ and $b_{\ell a}=n_{\ell a}-n_{\ell m}$, inclusive of quality, human time, AI usage and real integration costs. No intrinsic hybrid superiority is imposed. For example, if $v_h<v_a$ and human review is expensive, $b_h$ may be negative. All returns and constraints must be estimated or explicitly assumed.

\subsection{Production, employment and distribution}
To connect task values to sector output, a possible physical quantity model is a CES aggregation across required task services,
\begin{align}
 T_{sk}&=q_{sk}\left(m_{sk}u_{skm}+h_{sk}u_{skh}+a_{sk}u_{ska}\right),\\
 Y_s&=A_s K_{s}^{\alpha_s}\left[\sum_k \omega_{sk}(T_{sk}/q_{sk})^{\rho_s}\right]^{(1-\alpha_s)/\rho_s},\quad \rho_s\leq1,\quad \rho_s\ne0,
\end{align}
with $q_{sk}>0$ for each task included in the CES sum, positive service quantities, $\sum_k\omega_{sk}=1$, conventional capital $K_s$, and exponents chosen for dimensional normalization. The limit $\rho_s\to0$ is Cobb--Douglas; a strongly complementary process approaches a bottleneck structure. In a sequential task network, interface costs and task-chain dependencies must additionally be estimated \citep{demirer2026}. The quadratic objective below is a local reduced-form representation of surplus, not an exact derivation from this CES expression.

Let $\ell_{skr}$ be human hours per unit of task volume in mode $r$. With task volumes $Q_{sk}$ per year, sector labour demand in hours is
\begin{equation}
 L_s=\sum_k Q_{sk}(m_{sk}\ell_{skm}+h_{sk}\ell_{skh}+a_{sk}\ell_{ska})+L_s^{\rm new}.
\end{equation}
Here $L_s^{\rm new}$ includes newly created tasks such as system auditing, maintenance or new services. With fixed mode requirements, the total differential is
\begin{align}
 dL_s={}&\sum_k Q_{sk}[(\ell_{skh}-\ell_{skm})dh_{sk}+(\ell_{ska}-\ell_{skm})da_{sk}]\nonumber\\
 &+\sum_k \bar\ell_{sk}\,dQ_{sk}+dL_s^{\rm new},\qquad \bar\ell_{sk}=m_{sk}\ell_{skm}+h_{sk}\ell_{skh}+a_{sk}\ell_{ska}.
\end{align}
Thus even if $\ell_{ska}<\ell_{skm}$, displacement can be offset by scale and reinstatement. If technical requirements change, the omitted $Q_{sk}(m_{sk}d\ell_{skm}+h_{sk}d\ell_{skh}+a_{sk}d\ell_{ska})$ term must be included. Conversion of hours to employment requires hours per worker and labour-force information.

For a consolidated closed-economy illustration, let net household labour income be $Y_L$, distributed capital income $Y_C$, and a budget-balanced transfer $T$ from capital to labour recipients. Consumption is $C=c_L(Y_L+T)+c_C(Y_C-T)$, where the marginal propensities $c_L,c_C\in[0,1]$ need not be equal. A reallocation $dY_L=-dY_C<0$ with total income and transfers fixed changes consumption by $(c_L-c_C)dY_L$. If $c_L>c_C$ it reduces consumption under these restrictions. This partial equilibrium result is not a prediction of recession: prices, capital expenditure, fiscal policy, borrowing, exports and output are endogenous in a general equilibrium. Wages and profits must not be added to output as separate real benefits when they are transfers within the same accounting boundary. Use real value added for aggregate output and distributional weights or utility functions for incidence. The proposed stock-flow extension must enforce $Y=C+I+G+NX$ with consistent sectoral and institutional accounts.

\subsection{Reduced social and private allocation}
At fixed conditioning states $X=(H,K,\theta,\tau,\mathcal M)$, approximate net private task surplus by
\begin{equation}
 P(z\mid X)=b(X)^\top z-\tfrac12z^\top C(X)z,\qquad C=C^\top\succ0.\label{eq:private}
\end{equation}
The positive-definite curvature represents diminishing marginal benefits, congestion or increasing integration costs over the feasible region. It is a modelling assumption, not a universal property of adoption. The social evaluator includes net distributional, transition and cognitive externalities $d^\top z$, and a quadratic shared-risk penalty. Let $E\in\R^{2n\times p}$ be the map from task allocations to exposure to $p$ providers or failure factors, $\Sigma\succeq0$ their loss covariance, and $\lambda\geq0$ a risk price. Set
\begin{align}
 R&=\lambda E\Sigma E^\top\succeq0,\\
 W(z\mid X)&=P(z\mid X)-d(X)^\top z-\tfrac12z^\top R(X)z.\label{eq:welfare}
\end{align}
Indeed $\operatorname{Var}(z^\top E\epsilon)=z^\top E\Sigma E^\top z$ for zero-mean factor shock $\epsilon$. The risk price converts variance to the surplus scale. Expected losses already included in $c$ should not be counted again as a mean loss. $d$ is the \emph{net} marginal externality, not the wage bill: it may be negative if spillovers benefit others. Welfare weights, $d$, and $\lambda$ require sensitivity analysis and participatory justification. A variance penalty is not a complete tail-risk model; a stress-loss or CVaR constraint is preferable for rare high-severity outcomes.

The conditional optimization problems are
\begin{equation}
 z^p=\argmax_{z\in\mathcal Z} P(z),\qquad z^w=\argmax_{z\in\mathcal Z_w} W(z),\label{eq:alloc}
\end{equation}
where $\mathcal Z_w$ may further include enforceable convex capability, reliability, participation or budget constraints. For comparison of incentive effects alone use the same feasible set. A sector-level private optimization assumes a representative coordinated decision-maker, not collusion among competitors; decentralized implementation is addressed later. The reference human-only surplus is a constant and can be restored to both objectives. In a dynamic welfare problem $d$ should reflect continuation-value effects or constraints, not double-count losses separately included in future utility.

A full horizon model uses $X_{t+1}=\mathcal F(X_t,z_t,I_t,u_t,\epsilon_t)$, with policies $u_t$ and resource budget $I_t$:
\begin{equation}
 \max_{\{z_t,I_t,u_t\}}\E\sum_{t=0}^{T}\beta^t\left[W(z_t\mid X_t)+V_0(X_t)-C_u(u_t)-C_I(I_t)\right]+\beta^{T+1}V_T(X_{T+1}).\label{eq:dynamic}
\end{equation}
$V_0$ includes only welfare not already counted in $W$, $C_I$ is the real resource cost of investment, and the terminal term avoids assigning zero value to remaining capital or skill. $\beta\in(0,1)$ discounts future welfare. The dynamic constraints specify candidate transition laws. The analysis solves fixed-state and other explicit reductions of this system. Receding-horizon implementation must check constraints at each horizon and demonstrate closed-loop stability separately.

\subsection{Human capability, originality and selective automation withdrawal}\label{sec:human}
For a representative task family, define $H\in[0,1]$ as independent capability on standardized unaided assessments. Under constant shares, let
\begin{equation}
 \dot H=\eta(m+\kappa h)(1-H)-(\delta_H+\mu a)H,\quad \eta>0,\quad \kappa\geq0,\quad \delta_H,\mu\geq0.\label{eq:H}
\end{equation}
The first term represents practice and learning with diminishing returns. $\kappa$ is learning efficacy of structured assistance relative to unaided practice. It can exceed unity; $\mu$ is the hypothesized loss of independent practice due to autonomous execution, and may be zero. The baseline form does not allow autonomous systems to create new training opportunities explicitly; that extension can be added through a positive learning input. Evidence from \citet{bastani2025} motivates separate measures of assisted and unassisted performance but does not estimate $\mu$ here.

Originality is not equivalent to independent capability. Given independently generated ideas with normalized embedding vectors $u_i$ and quality ratings $Q_i$, define $\mathcal D=\tfrac{2}{N(N-1)}\sum_{i<j}(1-u_i^\top u_j)$ and report $\bar Q$ alongside it. A clustered idea distribution can additionally be characterized by $-\sum_j p_j\log p_j$. Embedding choice, prompt, number of ideas and cluster procedure must be held constant; use blinded human novelty/usefulness scores to avoid equating semantic dispersion with innovation. A prospective knowledge stock obeys $\dot J=\gamma H^\alpha\mathcal D^\xi Q^\zeta\mathcal A^\nu-\delta_JJ$ with positive normalization and AI research capability $\mathcal A$. This is a falsifiable production specification, not an established law. The exponents can be zero or estimated under alternatives, and a diverse low-quality pool need not create valuable discoveries.

Selective automation withdrawal is a reversible feasible move from $a$ to $h$ or $m$ whenever the welfare change including switching cost is positive or a safety/skill constraint is violated. In the static problem the marginal derivative for autonomous-to-hybrid substitution is $\partial_hW-\partial_aW$ for the relevant task. With switching cost $s_{ah}\geq0$ and a finite move $\varepsilon$, accept a welfare-improving switch if
\begin{equation}
 W(z+\varepsilon(e_h-e_a))-W(z)>s_{ah}(\varepsilon),\quad z+\varepsilon(e_h-e_a)\in\mathcal Z_w.
\end{equation}
The reverse rule also applies. Hysteresis (distinct activation and deactivation thresholds) can prevent oscillatory switching when estimates are noisy. For safety-critical tasks, authorized fallback and professional judgement are constraints, not simply financial costs. Human capacity is effective only when personnel, procedures and equipment remain available and tested.

\subsection{AI capital, fundamental value and expectation feedback}\label{sec:capital}
Define investment flow $I_t\geq0$, share $\theta_t=(\theta_G,\theta_D,\theta_V)\in\Delta_3$, and capital stocks by
\begin{equation}
 K^j_{t+1}=(1-\delta_j)K^j_t+\theta_{jt}I_t,\qquad j\in\{G,D,V\},\quad 0\leq\delta_j\leq1.\label{eq:capital}
\end{equation}
All stocks are in real investment units. The $V$ stock includes durable evaluation and fallback infrastructure; operating verification is a separate flow cost. Productive capability depends on $K^G,K^D$ and organizational capital, while verification and fallback affect error detection and disruption loss. For instance $u_a=\bar u_a f_G(K^G)f_D(K^D)$ permits complementary inputs; an additive model allows substitution. These functions must be compared, not selected to guarantee the specialization hypothesis. Constraints include compute, electricity, integration, staffing and financing. Portfolio comparisons require matched all-in budgets and equal evaluation conditions. A dollar spent on a foundation model adapted to a clinical workflow cannot be allocated twice.

Let $F_{i,t}$ be free cash flow to the firm, computed as operating cash flow before financing less real investment with consistent accounting. Enterprise value is
\begin{equation}
 V^*_{i,t}=\E_t\sum_{j=1}^{\infty}M_{t,t+j}F_{i,t+j},\qquad V^{obs}_{i,t}=V^*_{i,t}+B_{i,t},\label{eq:fundamental}
\end{equation}
where $M$ is a stochastic discount factor; $B$ is the residual relative to a specified valuation model, not an observed irrational bubble. Equity price requires debt and cash adjustments. Estimate a dated expectation gap $G_{i,t,T}=\widehat F_{i,t,T}^{\,ex\,ante}-\sum_{j=1}^{T}F_{i,t+j}$ using matched horizon and units, forecast vintages, and sensitivity to terminal value and discount rates. Identifying \emph{AI-attributable} free cash flow requires segment data or a causal counterfactual, not total revenue. Persistent positive gaps can be consistent with excessive expectations, while delayed complementary investment can also explain them.

A simple discrete feedback closure uses expected annual net return $r_t$, realized return $\hat r_t$, a bounded reinvestment response and financing capacity:
\begin{align}
 r_{t+1}&=(1-\omega)r_t+\omega\hat r_t+\zeta(r_t-r_{t-1}),\\
 I_t&=\min\{\overline I_t,\max(0,I_0+\gamma_r r_t+\gamma_v(V_t^{obs}-V_t^*)/K_0)\},\\
 \overline I_t&=\max(0,C^{\rm liquid}_t+D_t^{\rm new}),\qquad
 \hat r_t=\frac{\Delta F^{AI}_t}{\max(K^G_t+K^D_t+K^V_t,\varepsilon)}.
\end{align}
$I_0$ and $\gamma_r,\gamma_v$ have monetary flow units, $K_0>0$ is a monetary normalization, $0<\omega\leq1$ and $\zeta\geq0$ encode expectation updates and trend extrapolation. $D_t^{\rm new}$ is net available financing subject to actual credit constraints; debt service and refinancing enter $\overline I_t$ and future cash flow. This closure is illustrative and can be replaced by rational expectations, adjustment-cost optimization or a structural model. Its stability depends on the specified return and funding functions; it is not the logistic map used later. Valuation changes do not directly create output. The empirical issue is the feedback between expectations, real investment and realized performance.

\subsection{Multilayer economic and physical networks}\label{sec:network}
Use a heterogeneous directed multilayer graph $\mathcal M=(\{V_\ell\},\{W^{\ell m}\})$ with production, labour mobility, finance, social influence, knowledge, AI-provider and physical infrastructure layers. $W^{\ell m}_{ij}$ maps a change at node $j$ of layer $m$ into an exposure of node $i$ in layer $\ell$. The blocks need not be square, symmetric or dimensionally commensurate. Rescale states to interpretable normalized deviations and estimate the cross-layer conversion coefficients. A supra-matrix of elasticities is not obtained by simply concatenating dollar, probability and survey-score adjacency matrices.

For a conventional input--output table $Z_{ij}$ of purchases from supplier $i$ by industry $j$ and gross output $y_j$, define $B_{ij}=Z_{ij}/y_j$. With fixed coefficients and final demand $f$, $y=By+f$, so $y=(I-B)^{-1}f$ for $\rho(B)<1$. The geometric series exposes direct and indirect demand linkages. For supply shocks, use a capacity-constrained model, not the inverse indiscriminately. For example, for a fixed-demand no-substitution stress test with production limits $\bar y_j$, an iteration of feasible production fractions $u_j\in[0,1]$ can be written $u_j^{(r+1)}=\min\{\bar u_j,\min_{i:B_{ij}>0}(u_i^{(r)}+s_{ij})\}$ with $s_{ij}\geq0$ a buffer and an empty minimum treated as 1. This is a simplified bottleneck rule, not a complete equilibrium with inventories and rationing. Network effects must be benchmarked against measured inventory, substitutions and recovery lags.

For the shared-AI layer let $D_{ip}\in[0,1]$ be the fraction of firm $i$'s critical task service dependent on provider $p$, with row sum at most 1 when exposures partition mutually exclusive service. Overlapping upstream dependencies require explicit mapping rather than forced normalization. For a provider outage vector $o_t$ and fallback effectiveness $f_i\in[0,1]$, direct normalized loss is $\ell_i=(1-f_i)\sum_p D_{ip}o_p$ for additive disjoint exposures. Non-additive outages may use a capped loss or minimum-service model. The covariance of the linear loss is $\diag(1-f)D\Sigma_o D^\top\diag(1-f)$. Provider concentration, correlated upstream risks and the ability to substitute determine the importance of diversification. A network with $D$ diagonal is not independent if $\Sigma_o$ is not diagonal.

\begin{figure}[htbp]\centering
\includegraphics[width=\linewidth]{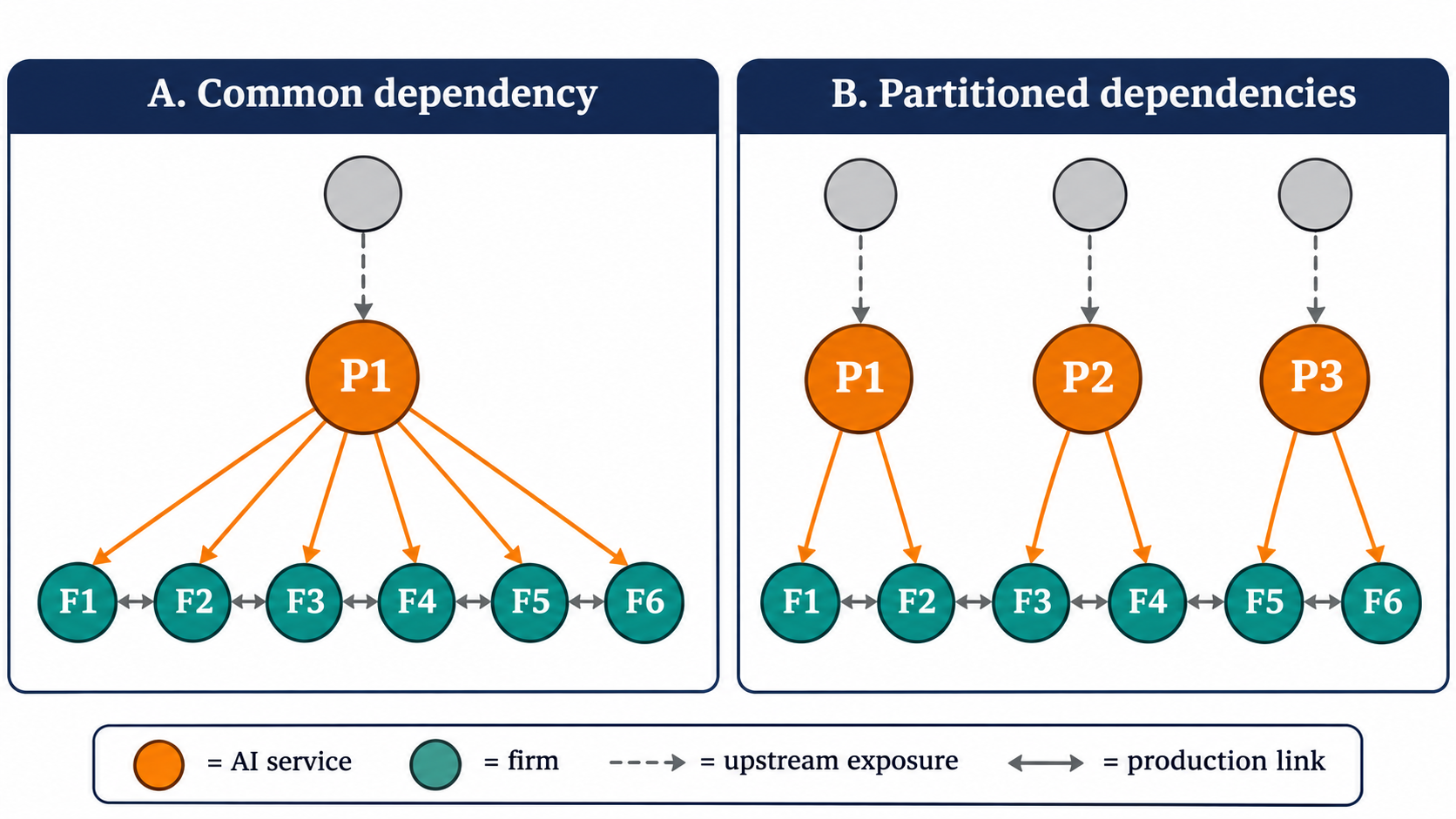}
\caption{Schematic AI-service and production dependencies. The left panel shows a common provider; the right partitions direct exposure among three providers. Gray upstream nodes and dashed links show that direct provider diversification does not guarantee independent upstream risk. AI-generated diagram, reviewed for legibility; network edges are illustrative, not observed.}\label{fig:network}
\end{figure}

\subsection{Economic distress and perceived insecurity}
Let $e\in\R^n$ denote deviations of economic distress from a reference trajectory (positive means worse outcomes) and $f\in\R^m$ denote perceived technological insecurity deviations. These are not clinical diagnoses. Around a stationary state, consider
\begin{equation}
 \begin{bmatrix}\dot e\\\dot f\end{bmatrix}=
 \underbrace{\begin{bmatrix}-A&B_f\\C_f&-D_f\end{bmatrix}}_{J}
 \begin{bmatrix}e\\f\end{bmatrix}+\begin{bmatrix}u_e\\u_f\end{bmatrix},\label{eq:networklin}
\end{equation}
with nonsingular M-matrices $A,D_f$ describing within-layer recovery/net propagation and nonnegative matrices $B_f,C_f$ describing mutually reinforcing effects. For example, $C_f$ maps job loss or economic uncertainty into insecurity; $B_f$ maps insecurity into consumption, adoption or participation losses. $A$ and $D_f$ may include within-layer social and economic connections. The sign restrictions define a particular positive-feedback regime. Insecurity may also stimulate precautionary training or adaptation, yielding negative cross terms; then the positive-system criterion below no longer applies, and the full Jacobian must be analyzed. Recovery and policy have units inverse time. At a fixed $z$ and $\theta$, coupling parameters may depend on job displacement, skill, provider concentration and institutions. We propose estimating these dependencies rather than assigning them as mechanically increasing functions of automation. Calibrated trust is a separate variable; a system can be trusted yet unsafe, or distrusted despite strong performance.

\section{Analytical results and proofs}\label{sec:theory}
The propositions below are mathematical statements about the model, not verified claims about observed economies. The underlying convex optimization and positive-system arguments are classical \citep{boyd2004,farina2000}; the specific economic interpretations and joint constraints are proposed here. All results state their domain of validity. The full multiscale system in Eq.~\eqref{eq:dynamic} is not claimed to be globally stable or jointly concave.

\subsection{Existence, uniqueness and allocation dynamics}
\begin{theorem}[Conditional economic allocation]\label{thm:allocation}
Let $\mathcal X\subseteq\mathcal Z$ be a nonempty closed convex feasible set, $C=C^\top\succ0$, $R=R^\top\succeq0$, and $b,d$ fixed. Then $W$ in Eq.~\eqref{eq:welfare} has a unique maximizer $z^w$ in $\mathcal X$. It satisfies
\begin{equation}\label{eq:vi} [b-d-(C+R)z^w]^\top(z-z^w)\leq0\quad\forall z\in\mathcal X.\end{equation}
For any $z\in\mathcal X$, $W(z^w)-W(z)\geq\frac12\lambda_{\min}(C+R)\|z-z^w\|^2$.
\end{theorem}
\begin{proof}
\emph{Step 1: compactness and curvature.} Write $M=C+R$, $g=b-d$. The set is compact because it is closed and contained in a bounded product of simplices. Continuity yields existence by Weierstrass. For any nonzero $v$, $v^\top Mv\geq v^\top Cv>0$. The Hessian is $-M\prec0$, so $W$ is strictly concave and the maximizer is unique. \par\emph{Step 2: first-order necessity.} For any feasible $z$, the segment $z^w+t(z-z^w)$ belongs to $\mathcal X$ for $0\leq t\leq1$. Its right derivative at $t=0$ cannot be positive. Since the derivative equals $(g-Mz^w)^\top(z-z^w)$, this yields Eq.~\eqref{eq:vi}. \par\emph{Step 3: sufficiency and quantitative gap.} Conversely, for any feasible $z$ the exact quadratic expansion is
\begin{equation}W(z)=W(z^w)+(g-Mz^w)^\top(z-z^w)-\tfrac12(z-z^w)^\top M(z-z^w).\end{equation}
The linear term is nonpositive by Eq.~\eqref{eq:vi}, giving sufficiency and the stated bound.
\end{proof}

When only the task-simplex constraints can bind, for each task with $h,a>0$ and $h+a<1$, both marginal social derivatives vanish. Additional capability, network or cross-task constraints introduce their own multipliers, so this simplex-only statement does not apply at a boundary of the full feasible set. When $h+a=1$ and both shares are positive, the derivatives coincide at the nonnegative simplex multiplier. At a zero share, its marginal derivative cannot exceed the multiplier. For the unconstrained interior solution, $z^w=M^{-1}g$ and $z^p=C^{-1}b$, but applying a coordinatewise clip to these vectors generally violates the simplex or changes the optimality conditions. Solve the convex quadratic program or use the projection algorithm below.

\begin{theorem}[Globally convergent conditional adaptation]\label{thm:convergence}
For $0<\alpha<2/\lambda_{\max}(M)$, the projected-gradient update
\begin{equation}\label{eq:projected}z_{t+1}=\Proj_{\mathcal X}\big[z_t+\alpha(g-Mz_t)\big]\end{equation}
converges geometrically to $z^w$ from every feasible initial allocation. Specifically $\|z_{t+1}-z^w\|\leq q\|z_t-z^w\|$ for $q=\max_i|1-\alpha\lambda_i(M)|<1$.
\end{theorem}
\begin{proof}
\emph{Step 1: fixed-point characterization.} A point $p=\Proj_{\mathcal X}u$ is characterized by $(u-p)^\top(z-p)\leq0$ for every $z\in\mathcal X$. Taking $u=z^w+\alpha\nabla W(z^w)$ recovers Eq.~\eqref{eq:vi}, hence $z^w$ is a fixed point.\par\emph{Step 2: nonexpansive projection.} For $p=\Proj_{\mathcal X}u$ and $q_0=\Proj_{\mathcal X}v$, apply the characterization with $z=q_0$ and $z=p$, respectively, then add. This yields $\|p-q_0\|^2\leq(u-v)^\top(p-q_0)\leq\|u-v\|\|p-q_0\|$. Thus projection is nonexpansive. Taking differences, applying this property and diagonalizing the symmetric matrix $M$ yields
\begin{align} \|z_{t+1}-z^w\|&\leq\|(I-\alpha M)(z_t-z^w)\|\\&\leq\max_i|1-\alpha\lambda_i(M)|\,\|z_t-z^w\|.\end{align}
\par\emph{Step 3: spectral contraction.} Since $M$ is symmetric positive definite, its eigenbasis is orthonormal. The operator norm of $I-\alpha M$ is the largest absolute eigenvalue. Every eigenvalue is positive and the step-size condition makes each factor strictly less than one. Induction gives the geometric bound. This is a fixed-state theorem. Time-varying objectives and feasible sets require tracking-error or robust-control bounds.
\end{proof}
For continuous-time projected flow $\dot z=\Proj_{T_{\mathcal X}(z)}\nabla W(z)$, $T_{\mathcal X}$ is the tangent cone. The projection decomposition gives $\frac{dW}{dt}=\|\dot z\|^2\geq0$ almost everywhere. For $V=\|z-z^w\|^2/2$, the normal-cone inequality yields $\dot V\leq (z-z^w)^\top\nabla W(z)\leq-\lambda_{\min}(M)\|z-z^w\|^2$. Thus the projected flow is globally exponentially convergent for fixed conditioning variables, with the usual absolutely continuous solution interpretation. This gives a mathematical connection to the gradient formulation of \citet{chakraborty2026} but adds simplex constraints.

\begin{figure}[htbp]\centering\includegraphics[width=.96\textwidth]{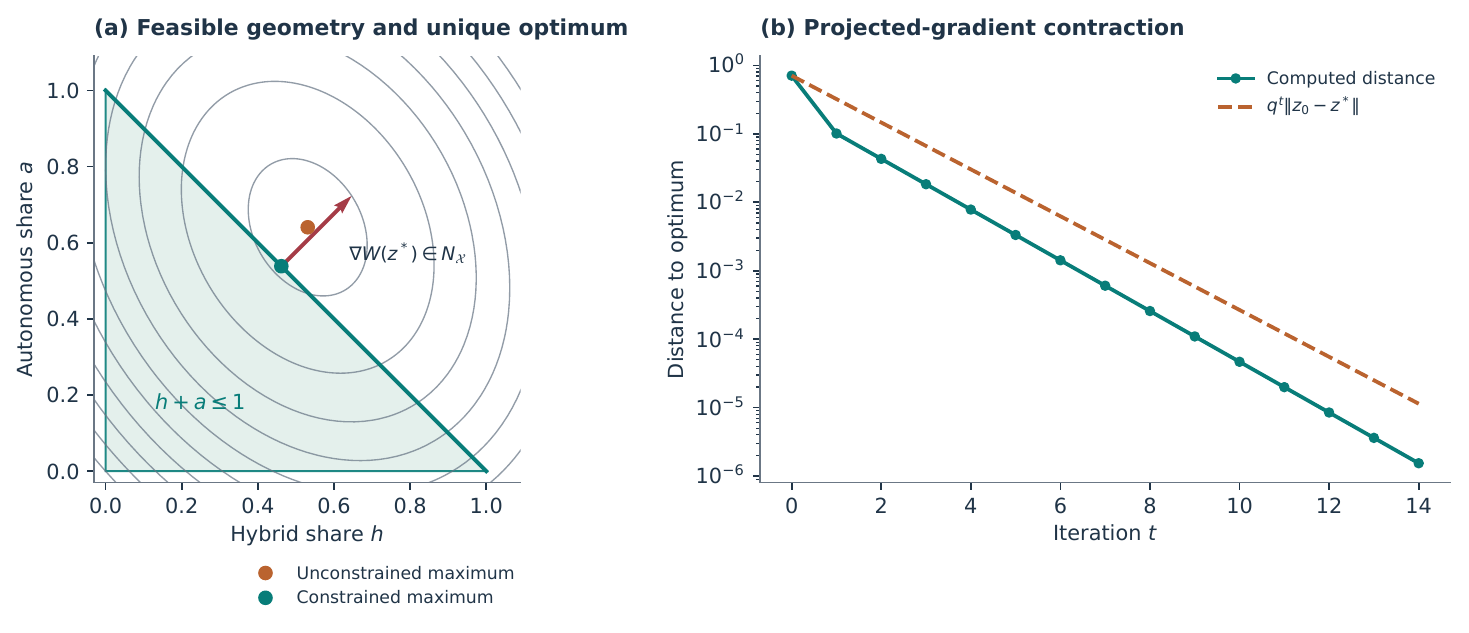}\caption{Geometric interpretation of Theorems~\ref{thm:allocation} and \ref{thm:convergence}. (a) Welfare contours meet a simplex face at a constrained maximizer with outward normal gradient. (b) Projected-gradient iterates satisfy the theoretical geometric contraction envelope. Synthetic two-variable example.}\label{fig:proof-geometry}\end{figure}
\FloatBarrier

\subsection{Private--social wedge and incentive implementation}
\begin{proposition}[One-dimensional wedge]\label{prop:wedge}
For $a\in[0,1]$, let $P(a)=ba-ca^2/2$ and $W(a)=(b-d)a-(c+r)a^2/2$, where $c>0$, $r\geq0$. Then $a^p=\clip_{[0,1]}(b/c)$ and $a^w=\clip_{[0,1]}((b-d)/(c+r))$. If $b,d\geq0$, then $a^w\leq a^p$. If both solutions are interior,
\begin{equation} a^p-a^w=\frac{br+cd}{c(c+r)},\quad W(a^w)-W(a^p)=\tfrac12(c+r)(a^p-a^w)^2.\label{eq:wedge}\end{equation}
\end{proposition}
\begin{proof}
\emph{Step 1: stationary points and endpoints.} The derivatives are $P^\prime(a)=b-ca$ and $W^\prime(a)=b-d-(c+r)a$. Their second derivatives are strictly negative, so the clipped stationary points are the unique maxima on $[0,1]$.\par\emph{Step 2: direction of the wedge.} Under $b,d\geq0$, $(b-d)/(c+r)\leq b/c$ and clipping preserves order. For interior solutions,\begin{equation*}\frac{b}{c}-\frac{b-d}{c+r}=\frac{b(c+r)-c(b-d)}{c(c+r)}=\frac{br+cd}{c(c+r)}.\end{equation*}\emph{Step 3: welfare gap.} The identity $W(a)=W(a^w)-(c+r)(a-a^w)^2/2$ follows by expanding the square and using $(c+r)a^w=b-d$. Substituting $a=a^p$ proves the result.\end{proof}
An interior optimum requires $0<b-d<c+r$, rather than being a universal prediction. If $b-d\geq c+r$, complete automation is optimal in this scalar reduction; if $b-d\leq0$, none is optimal. A beneficial externality $d<0$ can reverse the wedge. In the multidimensional problem, cross terms and the simplex can cause individual shares to rise even if total welfare improves. Componentwise over-automation is not guaranteed. The welfare gap is nonnegative on a common feasible set because $z^w$ maximizes $W$.

\begin{proposition}[Marginal externality implementation]\label{prop:tax}
Let the feasible set be common and convex. Define a linear charge vector $t=d+Rz^w$. A representative firm maximizing $P(z)-t^\top z$ selects $z^w$. A nonlinear total charge $T(z)=d^\top z+z^\top Rz/2$ makes its objective identical to $W$.
\end{proposition}
\begin{proof}
\emph{Step 1: align marginal incentives.} At $z^w$, $\nabla(P-t^\top z)=b-Cz^w-d-Rz^w=\nabla W(z^w)$. \par\emph{Step 2: preserve constrained optimality.} Both objectives share the same feasible set, so the variational inequality in Theorem~\ref{thm:allocation} is identical at $z^w$. The Hessian of the charged private objective is $-C\prec0$, making its maximizer unique.\par\emph{Step 3: nonlinear charge.} Subtracting $T(z)$ from $P(z)$ recovers $W(z)$ identically. For the scalar example, $t^*=d+ra^w$ gives $t^*=0.547826$ for the parameters in Experiment 1. The private charged first-order condition then yields $(b-t^*)/c=a^w$.\end{proof}
This is an implementation result with full information, enforceability and no transaction costs, not a recommendation for a universal automation tax. Negative charges are subsidies. In a multi-firm model with $P(z)=\sum_i P_i(z_i)$ and Cartesian feasibility, a price-taking firm facing its block of $t$ has the corresponding optimality condition. If private cross-firm strategic interactions or common constraints are present, implementation requires additional instruments and equilibrium analysis. A marginal charge on aggregate risk cannot be assigned mechanically to workers or AI providers without modelling incidence. Revenue recycling should be budget balanced and evaluated for unintended effects.

\begin{figure}[htbp]\centering\includegraphics[width=.96\textwidth]{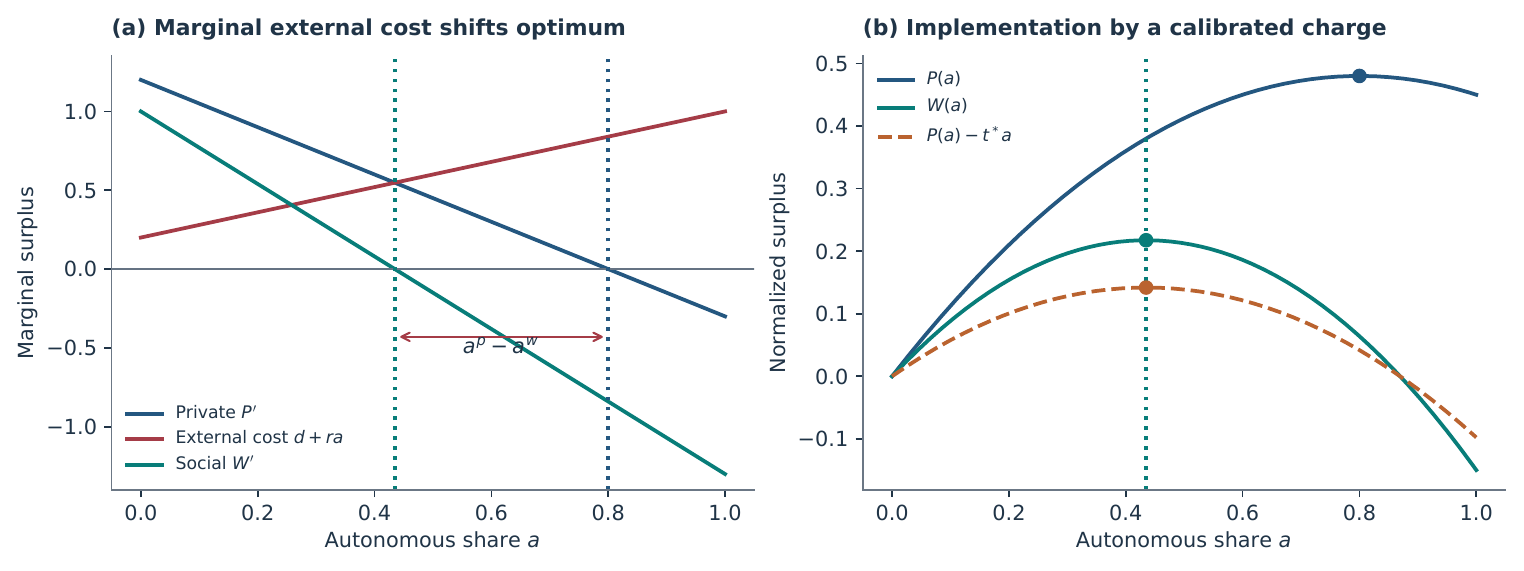}\caption{Propositions~\ref{prop:wedge} and \ref{prop:tax}. (a) Private and social marginal returns identify different stationary task shares. (b) A calibrated linear charge aligns the private maximizer with the social optimum, without making the objective curves identical. Synthetic illustration.}\label{fig:proof-wedge}\end{figure}
\FloatBarrier

\subsection{Human-capability viability and withdrawal threshold}
\begin{theorem}[Skill preservation under fixed shares]\label{thm:skill}
Under Eq.~\eqref{eq:H} set $L=\eta(m+\kappa h)$, $Q=\delta_H+\mu a$ and assume $L+Q>0$. The interval $[0,1]$ is invariant and the unique equilibrium is $H^*=L/(L+Q)$, with $H(t)=H^*+(H(0)-H^*)e^{-(L+Q)t}$. For a target $H_{\min}\in(0,1)$, $H^*\geq H_{\min}$ if and only if
\begin{equation}\label{eq:skillviability}(1-H_{\min})\eta(m+\kappa h)\geq H_{\min}(\delta_H+\mu a).\end{equation}
If this inequality holds at all times and $H(0)\geq H_{\min}$, the interval $[H_{\min},1]$ is forward invariant for piecewise-continuous shares.
\end{theorem}
\begin{proof}
\emph{Step 1: invariance.} At $H=0$ the vector field is $L\geq0$, at $H=1$ it is $-Q\leq0$.\par\emph{Step 2: solve the fixed-share ODE.} Multiplication of $\dot H+(L+Q)H=L$ by $e^{(L+Q)t}$ gives $d(e^{(L+Q)t}H)/dt=Le^{(L+Q)t}$. Integrating from zero to $t$ gives $H(t)=H(0)e^{-(L+Q)t}+L[1-e^{-(L+Q)t}]/(L+Q)$. The stationary value and convergence follow.\par\emph{Step 3: capability threshold.} Multiply $H^*\geq H_{\min}$ by the positive denominator: $L-H_{\min}(L+Q)\geq0$, or $(1-H_{\min})L\geq H_{\min}Q$. At the lower boundary the vector field is therefore nonnegative. For time-varying coefficients, put $y=H-H_{\min}$ and write $\dot y=-(L+Q)y+[(1-H_{\min})L-H_{\min}Q]$. The variation-of-constants formula has nonnegative initial and forcing terms, proving lower invariance directly. Apply the same argument to $1-H$ for the upper bound.\end{proof}
Substituting $m=1-h-a$ gives a linear constraint on the simplex:
\begin{equation}
 a\leq\frac{(1-H_{\min})\eta[1-(1-\kappa)h]-H_{\min}\delta_H}{(1-H_{\min})\eta+H_{\min}\mu},\label{eq:skilllimit}
\end{equation}
with $0\leq a\leq1-h$. If the right side is negative, the target is infeasible at that $h$; clipping to zero alone is not sufficient. The half-space is convex, so the allocation theorem remains applicable when the intersection is nonempty. If $\mu=0$ and independent practice persists through another source, full delegation may be viable in an extended model. Conversely, poorly designed assistance may have small $\kappa$. These are testable learning mechanisms rather than a mathematical proof that humans universally become less intelligent with AI.

\begin{figure}[htbp]\centering\includegraphics[width=.96\textwidth]{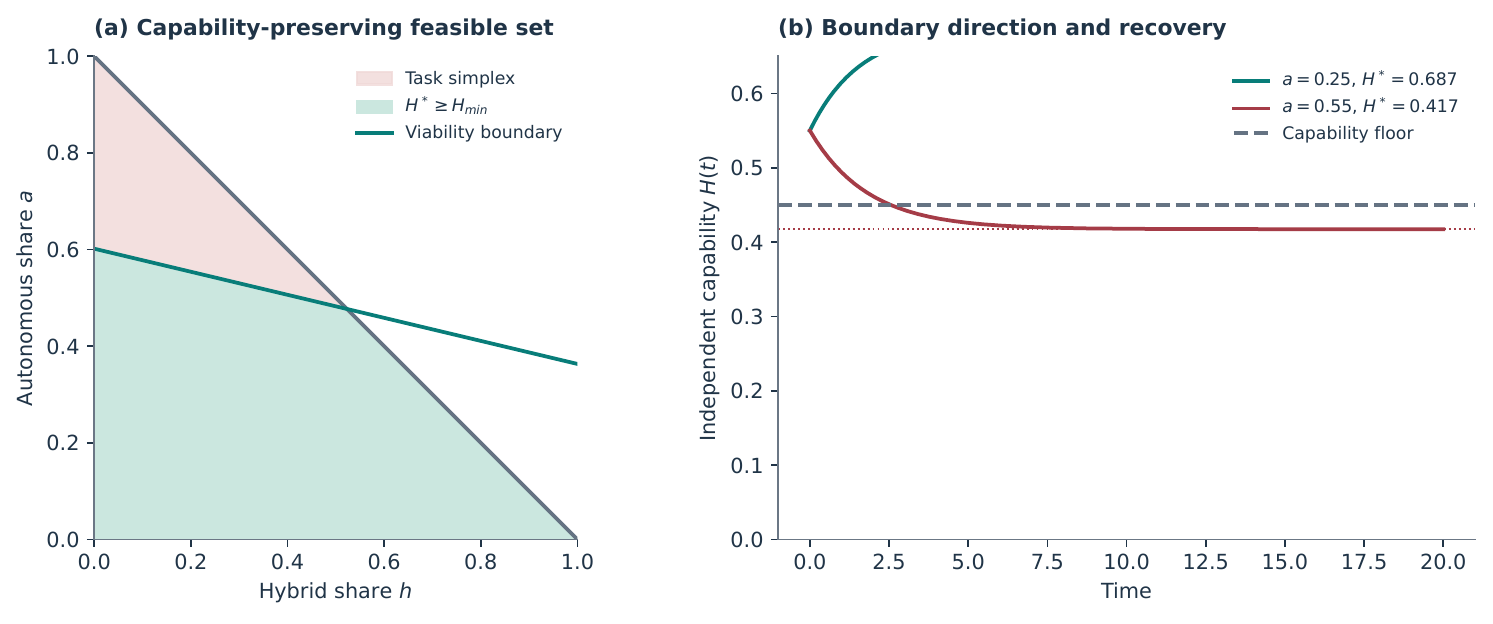}\caption{Theorem~\ref{thm:skill}. (a) The capability threshold cuts a half-space from the task simplex. (b) Exact solutions approach different conditional skill equilibria; the floor is preserved only by the feasible share choice. Synthetic parameters.}\label{fig:proof-skill}\end{figure}
\FloatBarrier

\subsection{Network stability and endogenous amplification}
For the positive linear system Eq.~\eqref{eq:networklin}, an M-matrix means a real matrix $A=sI-N$ with $N\geq0$ and $s>\rho(N)$; thus $A^{-1}\geq0$. Its negative is Hurwitz (all eigenvalues have negative real parts) and Metzler (nonnegative off-diagonal elements). Define the loop operator $L_f=A^{-1}B_fD_f^{-1}C_f$.
\begin{theorem}[Two-layer positive feedback criterion]\label{thm:gain}
Under the sign and recovery assumptions of Eq.~\eqref{eq:networklin}, $J$ is Hurwitz if and only if $\rho(L_f)<1$. When the inequality holds, for constant forcing the unique equilibrium is
\begin{align}
 e^*&=(I-L_f)^{-1}A^{-1}(u_e+B_fD_f^{-1}u_f),\\
 f^*&=D_f^{-1}(u_f+C_fe^*).
\end{align}
\end{theorem}
\begin{proof}
\emph{Step 1: eliminate the second layer.} First solve the lower stationary equation for $f$ and insert it into the upper one. This gives the equilibrium formula and its invertibility when $\rho(L_f)<1$. \par\emph{Step 2: positive-vector characterization.} For stability, $J$ is Metzler; a standard equivalent condition for a Metzler matrix to be Hurwitz is the existence of a vector $v\gg0$ with $Jv\ll0$. For completeness, Hurwitz implies $v=\int_0^\infty e^{Jt}\one\,dt\gg0$ and $Jv=-\one$, using positivity of the semigroup. Conversely, scaling coordinates by $\diag(v)$ yields a Metzler matrix with strictly negative row sums. Gershgorin's theorem places its spectrum in the open left half-plane.

\emph{Step 3: sufficient condition.} If $\rho(L_f)<1$, choose $u_e=\one,u_f=\one$ and construct $(e^*,f^*)$ by the equilibrium formula. The inverse $(I-L_f)^{-1}=\sum_{k\geq0}L_f^k$ is nonnegative, and $A^{-1}\one\gg0,D_f^{-1}\one\gg0$ because the inverse M-matrices have positive diagonal. Hence $v=(e^*,f^*)\gg0$ and $Jv=-\one$. \par\emph{Step 4: necessary condition.} Conversely, if $J$ is Hurwitz choose $v=(x,y)\gg0$ with $Jv=-\one$. Elimination gives $x=L_fx+A^{-1}(\one+B_fD_f^{-1}\one)>L_fx$ componentwise. Scaling by $\diag(x)$ makes the maximum row sum of the nonnegative similar matrix strictly less than one. Thus $\rho(L_f)<1$.\end{proof}
The criterion is an application of positive-system small-gain theory; the novelty proposed is the interpretation and empirical estimation of the economic and insecurity blocks. If $B_f=gB_0$ and $C_f=gC_0$ for $g\geq0$, then $\rho(L_f)=g^2\rho(A^{-1}B_0D_f^{-1}C_0)$. Provided the baseline radius is positive, the threshold is $g_c=1/\sqrt{\rho(A^{-1}B_0D_f^{-1}C_0)}$. At equality, $I-L_f$ is singular by Perron--Frobenius and $J$ has a zero eigenvalue. Above threshold the system is not Hurwitz. With irreducible positive coupling and strictly increasing gain, its spectral abscissa becomes positive. This is a statement about a local reduction, not global collapse. The inverse formula shows how repeated rounds of economic and psychological feedback amplify a persistent forcing. For nonnegative inputs and an irreducible loop, amplification diverges along the Perron mode as the radius approaches one, holding other factors fixed. Transient nonnormal amplification may be important even below this threshold.

\begin{figure}[htbp]\centering\includegraphics[width=.96\textwidth]{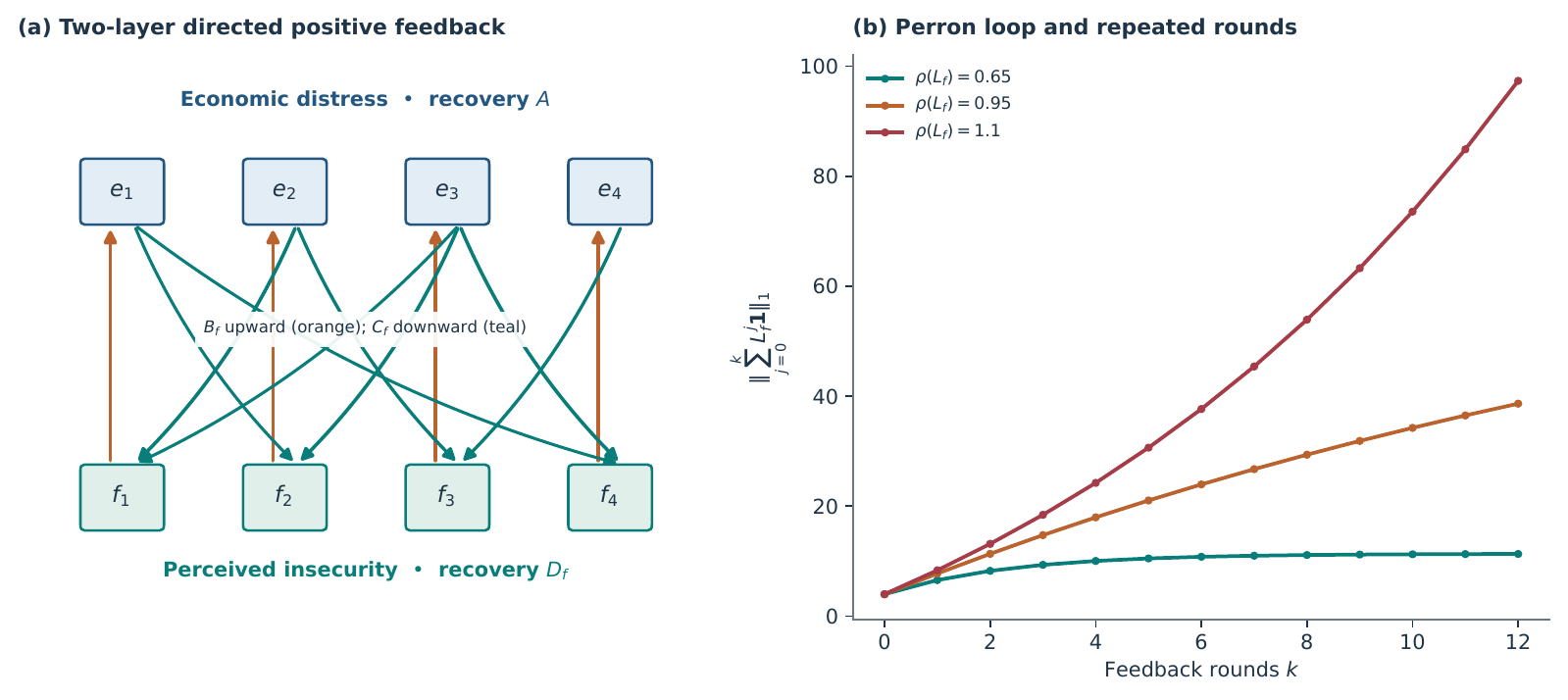}\caption{Theorem~\ref{thm:gain}. (a) Directed edges of the actual four-sector feedback example; arrow colours distinguish the two cross-layer blocks. Recovery is represented by diagonal matrices. (b) Successive applications of the loop operator exhibit bounded accumulation, slow recovery or divergent accumulation according to its Perron radius. These are algebraic feedback rounds, not continuous-time trajectories.}\label{fig:proof-feedback}\end{figure}
\FloatBarrier

\subsection{A nonlinear bifurcation without chaos}
\begin{figure}[htbp]\centering\includegraphics[width=.96\textwidth]{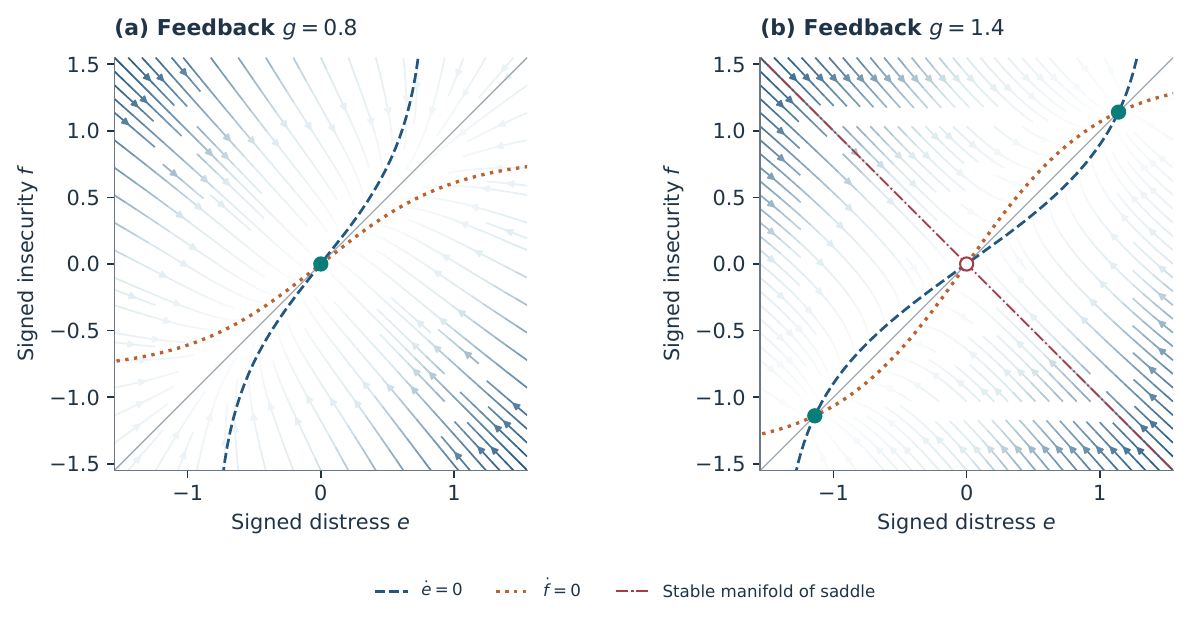}\caption{Phase-plane geometry of Proposition~\ref{prop:pitchfork}. Nullcline intersections locate equilibria; arrows show the flow direction. The origin changes from a stable equilibrium to a saddle, and two stable nonzero equilibria emerge. The dashed-dotted antidiagonal is the saddle stable manifold for the illustrated system.}\label{fig:proof-phase}\end{figure}

Consider the signed, dimensionless two-state reduction
\begin{equation}\dot e=-e+g\tanh f,\qquad\dot f=-f+g\tanh e,\quad g\geq0.\label{eq:tanh}\end{equation}
The saturated feedback represents a bounded response in each direction. This system is chosen for analytical transparency, not because surveys identify a hyperbolic tangent.
\begin{proposition}[Symmetry-breaking pitchfork in a bounded feedback system]\label{prop:pitchfork}
For $0\leq g\leq1$, Eq.~\eqref{eq:tanh} has only the equilibrium $(0,0)$. For $0\leq g<1$ it is locally exponentially stable. For $g>1$ it has exactly three equilibria: the origin, which is a saddle, and $(x_g,x_g)$ and $(-x_g,-x_g)$, both locally exponentially stable, with $x_g>0$ satisfying $x_g=g\tanh x_g$. As $g\downarrow1$, $x_g^2\sim3(g-1)/g$. The diagonal and antidiagonal are invariant.
\end{proposition}
\begin{proof}
\emph{Step 1: symmetry and reduction.} At equilibrium, $e-f=g(\tanh f-\tanh e)$. Multiplying by $e-f$ gives $(e-f)^2\leq0$ because $\tanh$ is increasing. Thus $e=f=x$. Substituting gives $x=g\tanh x$. The diagonal is invariant by equality of the two derivatives, and the antidiagonal by oddness of $\tanh$.

\emph{Step 2: count roots.} Let $q_g(x)=g\tanh x-x$. If $g\leq1$, $|g\tanh x|<|x|$ for $x\ne0$, so no nonzero root exists. If $g>1$, $q_g(0)=0$, $q_g'(0)=g-1>0$, and $q_g''(x)=-2g\operatorname{sech}^2x\tanh x<0$ for $x>0$. Since $q_g(g)<0$, there is a unique positive root. Oddness gives its negative counterpart.

\emph{Step 3: classify eigenmodes.} At $(x,x)$ the Jacobian is $\begin{psmallmatrix}-1&g\operatorname{sech}^2x\\g\operatorname{sech}^2x&-1\end{psmallmatrix}$, with eigenvectors $(1,1)^\top$ and $(1,-1)^\top$ and eigenvalues $-1\pm g\operatorname{sech}^2x$. At the origin these equal $-1\pm g$. For $x=x_g>0$, strict concavity implies $g\operatorname{sech}^2x_g<g\tanh x_g/x_g=1$, so both eigenvalues are negative. The negative branch has the same Jacobian spectrum.

\emph{Step 4: critical scaling.} The positive root tends to zero as $g\downarrow1$ by continuity, boundedness $x_g<g$, and uniqueness of the root at $g=1$. Taylor expansion gives $0=(g-1)x_g-gx_g^3/3+O(x_g^5)$. Divide by $x_g$ and rearrange to obtain the stated scaling. This establishes the supercritical pitchfork structure.
\end{proof}
The phase-plane geometry is illustrated in Fig.~\ref{fig:proof-phase}. The origin is nonhyperbolic at $g=1$; its eigenvalues alone do not determine its nonlinear stability. A signed negative branch represents a lower-than-reference deviation, not negative psychological suffering. Real nonnegative stress measures require a baseline offset or a different saturation model. This bifurcation is not evidence of chaos or a cascade.

\FloatBarrier

\subsection{Common-provider exposure, safety and redundancy}
\begin{proposition}[Matched marginal failure, different systemic tail risk]\label{prop:outage}
Let $N$ identical firms each fail with marginal probability $p\in(0,1)$ in one period. If failures are independent, the count $L$ has mean $Np$ and variance $Np(1-p)$. If all rely on a single provider with no fallback and fail together, $L=N U$ with $U\sim\operatorname{Bernoulli}(p)$, mean $Np$ and variance $N^2p(1-p)$. For $1\leq k\leq N$, the common-provider tail is $\Pr(L\geq k)=p$, while the independent tail is $\sum_{j=k}^N\binom Njp^j(1-p)^{N-j}$.\end{proposition}
\begin{proof} \emph{Step 1: independent topology.} Write $L=\sum_{i=1}^NU_i$ with $U_i\sim\mathrm{Bernoulli}(p)$ independent. Then $\E L=\sum_i p=Np$ and $\operatorname{Var}L=\sum_i p(1-p)=Np(1-p)$. The distribution is binomial.\par\emph{Step 2: common topology.} Write $U_i=U$ for every $i$. Then $L=NU$, so $\E L=Np$ and $\operatorname{Var}L=N^2p(1-p)$. The only values are zero and $N$. For $1\leq k\leq N$, the event $L\geq k$ is exactly $U=1$. This yields the two tail formulas and variance ratio.\end{proof}
The variance ratio is $N$, but the common-provider tail is not higher at every threshold: for $k=1$, independent failures are more likely to produce at least one failure. This distinction prevents treating diversification as a universal dominance claim. Loss severity, fallback, repair and upstream correlation matter. If a human fallback maintains fraction $f$ of service during an outage, $L$ in a monetary model becomes $(1-f)L$. Maintaining fallback has a cost; under mean-risk evaluation $f$ is justified when the discounted reduction in expected loss and risk exceeds the discounted opportunity cost. The same logic applies to independent model validation: zero failures in $n$ independent identically distributed representative Bernoulli trials gives the one-sided $(1-\alpha)$ upper confidence bound $1-\alpha^{1/n}$ on failure probability. For $n=1000$ and $\alpha=0.05$ this is about $0.00299$, not zero. Correlated or shifted trials invalidate that bound. An assurance case must specify operating domain, test independence, monitoring, fallback, incident reporting and authority to stop deployment.

\begin{figure}[htbp]\centering\includegraphics[width=.96\textwidth]{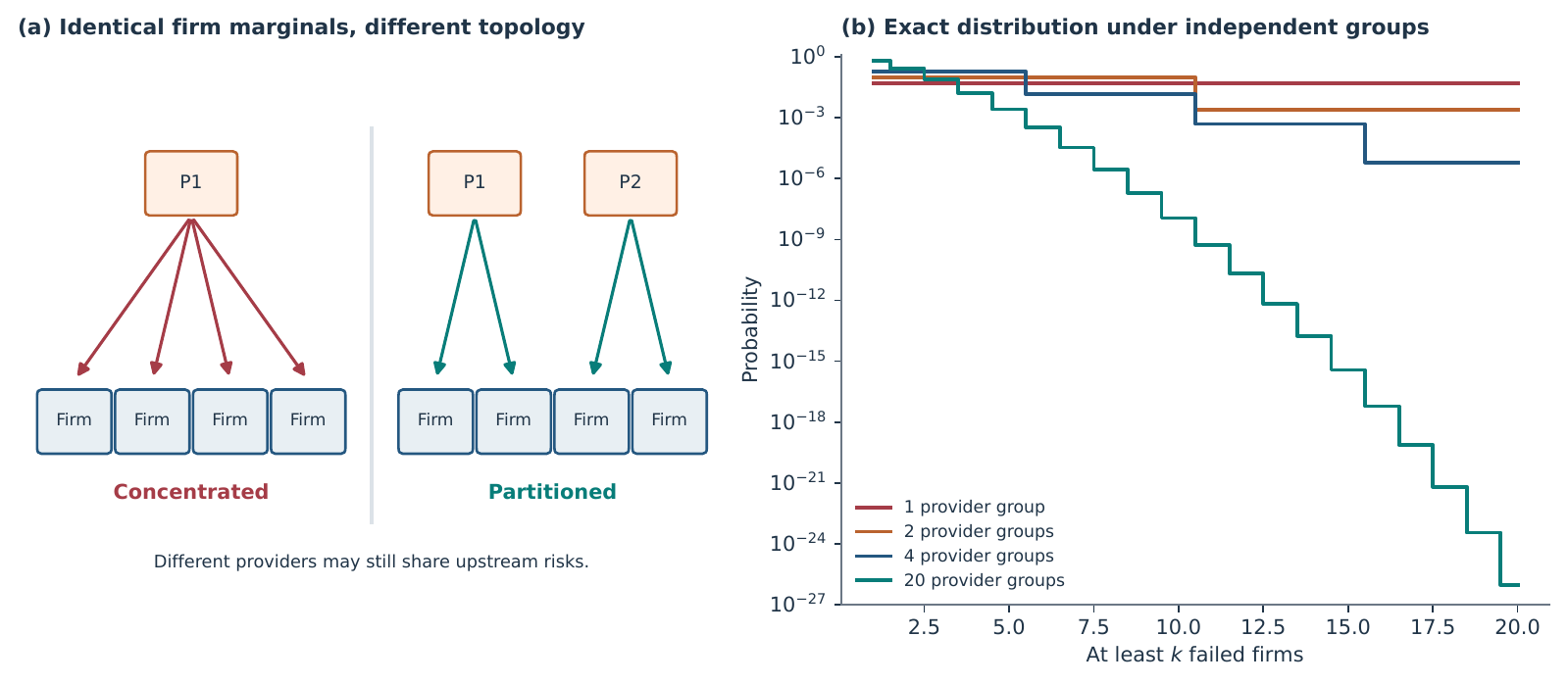}\caption{Proposition~\ref{prop:outage} and Corollary~\ref{cor:groups}. Provider topology determines the covariance of firm failures. Exact loss tails with $N=20,p=0.05$ show why variance and exceedance risk must both be reported. Nodes in panel (a) illustrate architectures, not the full 20-firm population.}\label{fig:proof-providers}\end{figure}
\FloatBarrier

\subsection{Risk-adjusted allocation of AI research capital}
Compare the fraction $x\in[0,1]$ devoted to domain-grounded systems versus general foundations, holding verification and total budget fixed. Let expected net returns per investment unit be $r_D,r_G$, return variances $v_D,v_G$, and covariance $c_{DG}$. Under a mean-variance preference with risk price $\gamma>0$,
\begin{equation}U(x)=r_G+(r_D-r_G)x-\tfrac\gamma2\left[v_G(1-x)^2+v_Dx^2+2c_{DG}x(1-x)\right].\label{eq:portfolio}\end{equation}
\begin{proposition}[Domain-specialization condition]\label{prop:portfolio}
If $v_D+v_G-2c_{DG}>0$, then
\begin{equation}x^*=\clip_{[0,1]}\frac{r_D-r_G+\gamma(v_G-c_{DG})}{\gamma(v_D+v_G-2c_{DG})}.\label{eq:portopt}\end{equation}
A fully general-purpose portfolio is optimal when $r_D-r_G\leq-\gamma(v_G-c_{DG})$, and a fully domain portfolio is optimal when $r_D-r_G\geq\gamma(v_D-c_{DG})$. Otherwise the optimum is interior.
\end{proposition}
\begin{proof}
\emph{Step 1: curvature of portfolio risk.} Expand the variance as $v_G+2(c_{DG}-v_G)x+(v_D+v_G-2c_{DG})x^2$. Its quadratic coefficient is the variance of the return difference, nonnegative for a valid covariance matrix.\par\emph{Step 2: marginal utility.} Differentiate Eq.~\eqref{eq:portfolio} to obtain $U'(x)=r_D-r_G+\gamma(v_G-c_{DG})-\gamma(v_D+v_G-2c_{DG})x$. The derivative is strictly decreasing.\par\emph{Step 3: endpoint regimes.} If $U^\prime(0)\leq0$, zero is optimal. If $U^\prime(1)\geq0$, one is optimal. Otherwise there is exactly one zero of the derivative in $(0,1)$. Solving it yields Eq.~\eqref{eq:portopt}.\end{proof}
This is a simple mean-variance capital allocation result, not a proof that expert systems outperform general models. A matched-budget empirical comparison must estimate returns net of integration, compute, deployment, assurance and opportunity costs, as well as correlations. If the variance of the return difference is zero, the objective is affine and an endpoint or all portfolios may be optimal. The three-category extension optimizes $r^\top\theta-\gamma\theta^\top\Sigma_K\theta/2-C_{\rm int}(\theta)$ over $\Delta_3$ and safety constraints; if $C_{\rm int}$ is convex and curvature is positive on feasible directions, it is strictly concave. Synergies and increasing returns can destroy this concavity. A comparative study should include both foundation-enabled domain tools and independent specialized systems. The goal is investment in verifiable capabilities and learning from their failures, not a blanket ceiling on intelligence research.

\begin{figure}[htbp]\centering\includegraphics[width=.96\textwidth]{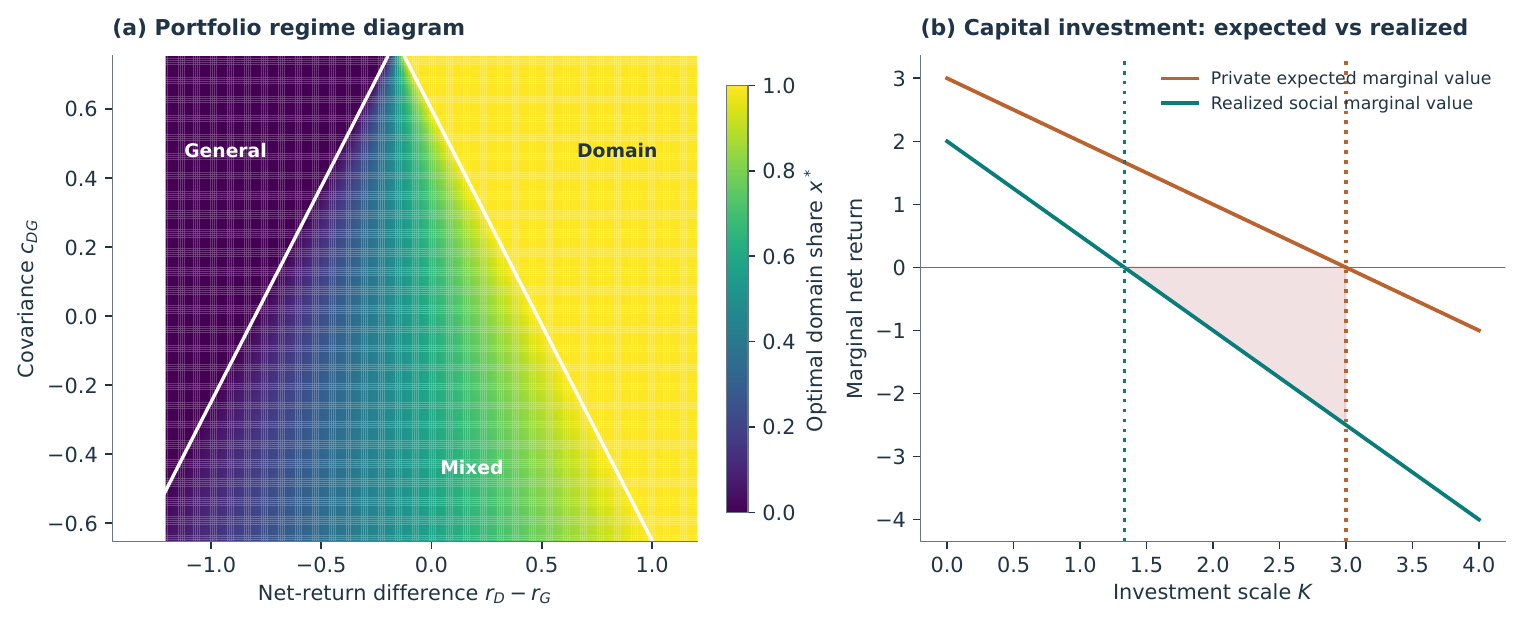}\caption{Investment geometry. (a) Proposition~\ref{prop:portfolio}: optimal domain share across return and covariance conditions, with white lines indicating transition boundaries. (b) Proposition~\ref{prop:investment}: the expectation premium and unpriced risk create a conditional investment wedge. Synthetic assumptions.}\label{fig:proof-invest}\end{figure}
\FloatBarrier

\subsection{Strategic and cooperative mutualism}
Suppose an enforceable partnership between worker representatives and a firm/provider organization is described by a symmetric repeated stage game. Each party chooses cooperate ($C$), by honoring verified training, participation or benefit-sharing commitments, or defect ($D$) for short-run private gain. Stage payoffs satisfy $T>R>P>S$, where mutual cooperation yields $R$, mutual defection $P$, and unilateral defection yields $T$ to the defector and $S$ to the cooperator. These are normalized utility payoffs, not estimated wages. With perfect public monitoring and a common discount factor $\beta$, a grim-trigger strategy cooperates until defection and defects thereafter.
\begin{proposition}[Durability of cooperation]\label{prop:game}
Mutual grim trigger is a subgame-perfect equilibrium of the infinitely repeated game if $\beta\geq(T-R)/(T-P)$, assuming the stated stage game and monitoring.\end{proposition}
\begin{proof} \emph{Step 1: continuation values.} The cooperative value is $V_C=\sum_{t=0}^\infty\beta^tR=R/(1-\beta)$. A unilateral defection obtains $T$ now and $P$ in every subsequent period, so $V_D=T+\beta P/(1-\beta)$.\par\emph{Step 2: compare.} Multiplication by $1-\beta>0$ shows $V_C\geq V_D$ iff $R\geq(1-\beta)T+\beta P$, or $\beta\geq(T-R)/(T-P)$.\par\emph{Step 3: punishment credibility.} After defection, mutual defection is a stage Nash equilibrium because $P>S$. The one-shot deviation principle in this discounted repeated game gives subgame perfection. If the threshold fails, a one-period defection at the initial cooperation history is strictly profitable, so the particular strategy profile is not an equilibrium.\end{proof}
The model represents bilateral partnership incentives, not agreements among competing firms to restrict output or coordinate employment decisions. Noisy monitoring, renegotiation, unequal bargaining power and finite contracts alter the threshold. Alternative mechanisms include escrow, auditable benefit-sharing rules, grievance processes and enforceable retraining guarantees.

For a transferable-utility coalition of workers $W$, firm $F$ and AI provider $A$, let $v(S)$ be their jointly attainable surplus net of real costs relative to a common accounting convention. An imputation $x$ satisfies $\sum_i x_i=v(N)$ and $x_i\geq v(\{i\})$. The core additionally requires $\sum_{i\in S}x_i\geq v(S)$ for every coalition. The Shapley allocation \citep{shapley1953} is
\begin{equation}\phi_i=\sum_{S\subseteq N\setminus\{i\}}\frac{|S|!(|N|-|S|-1)!}{|N|!}[v(S\cup\{i\})-v(S)].\end{equation}
\begin{proposition}[Contribution-based sharing in a convex cooperative game]\label{prop:core}
Assume a finite transferable-utility game with $v(\emptyset)=0$. The Shapley vector is efficient. If $v$ is supermodular, the Shapley vector lies in the core.
\end{proposition}
\begin{proof}
\emph{Step 1: efficiency.} For each permutation $\pi$, let $P_i^\pi$ be the predecessors of player $i$ and $m_i^\pi=v(P_i^\pi\cup\{i\})-v(P_i^\pi)$. Summing over players telescopes to $v(N)$. Averaging uniformly over permutations gives the displayed Shapley formula and preserves efficiency.

\emph{Step 2: coalitional rationality.} Fix a coalition $S$. For any $i\in S$, $P_i^\pi\cap S\subseteq P_i^\pi$, so supermodularity implies
\begin{equation}
 m_i^\pi\geq v((P_i^\pi\cap S)\cup\{i\})-v(P_i^\pi\cap S).
\end{equation}
Summing over $i\in S$ telescopes in the induced order on $S$, giving $\sum_{i\in S}m_i^\pi\geq v(S)$. Averaging preserves this inequality for every $S$, including singleton coalitions. Hence the vector is in the core.
\end{proof}
Supermodularity is sufficient, not necessary. Positive total surplus alone does not guarantee a feasible or fair allocation; outside options and transfer feasibility are essential. Nontransferable outcomes such as autonomy, dignity and health should be separately protected.

\begin{figure}[htbp]\centering\includegraphics[width=.96\textwidth]{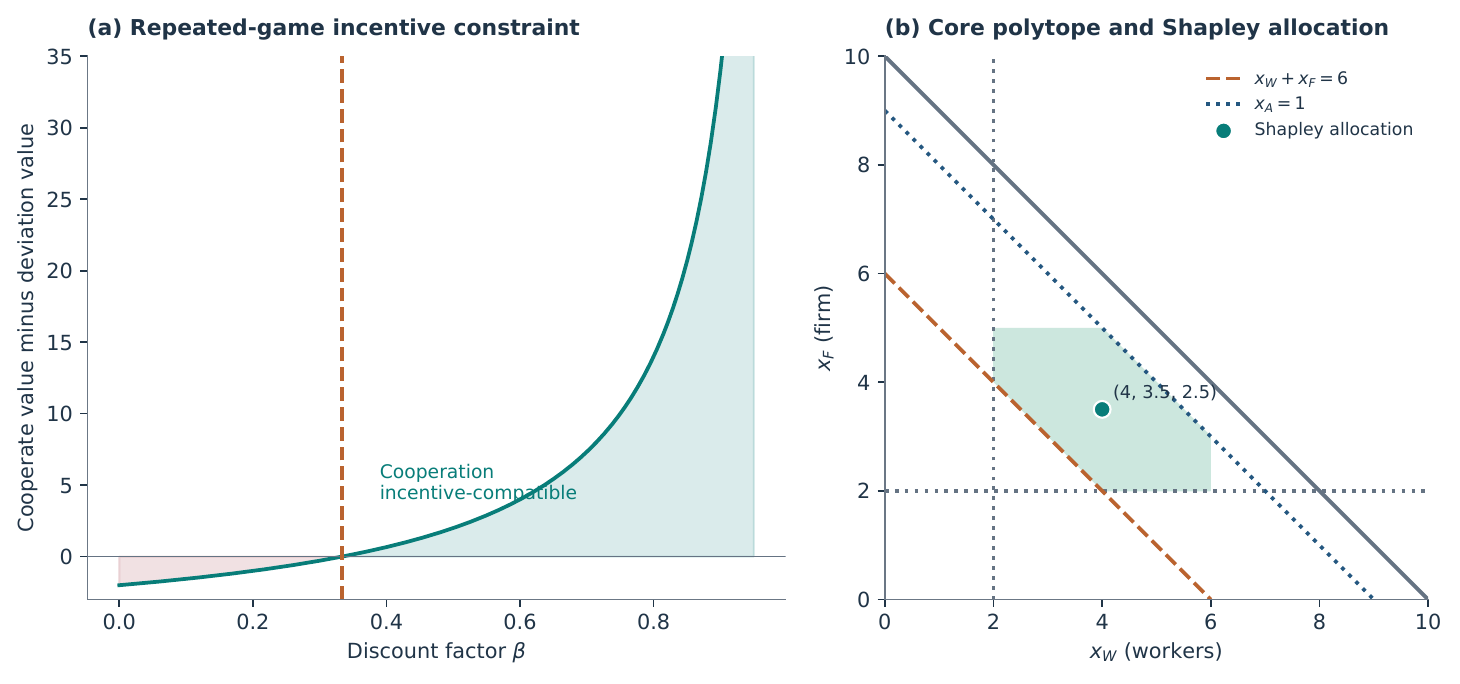}\caption{Propositions~\ref{prop:game} and \ref{prop:core}. (a) The incentive gap for repeated cooperation changes sign at $\beta=1/3$. (b) A slice of the three-party core at fixed total surplus 10, with $x_A=10-x_W-x_F$. The Shapley point lies in the feasible region for this synthetic convex game.}\label{fig:proof-games}\end{figure}
\FloatBarrier

\subsection{Nonlinear reinvestment benchmark and deterministic chaos}\label{sec:chaos}
Consider a normalized activity variable $x_t\in[0,1]$ and a deliberately stylized delayed response $x_{t+1}=r x_t(1-x_t)$, $r\in[0,4]$. Here $r$ represents reinforcement and $1-x_t$ saturation. The map is a benchmark for nonlinear investment feedback, not derived from Eq.~\eqref{eq:capital} and not a fitted model of valuations. Invariance follows from $0\leq x(1-x)\leq1/4$. Its fixed points are $0$ and $1-1/r$ (the latter admissible for $r\geq1$). Since $F'(x)=r(1-2x)$, the nonzero fixed point has derivative $2-r$, and is locally asymptotically stable for $1<r<3$. At $r=3$ a flip bifurcation occurs in the canonical logistic map \citep{may1976}. For a generic orbit with derivative nonzero, the finite-time Lyapunov exponent is
\begin{equation}\lambda_T=\frac1T\sum_{t=t_0}^{t_0+T-1}\log|r(1-2x_t)|.\end{equation}
This is derived from the product of derivatives in the tangent map. The asymptotic exponent for typical initial conditions under the invariant measure at $r=4$ is $\log2$: writing $x_t=\sin^2(\pi u_t)$, the update is conjugate up to the two-to-one transformation to doubling of $u$ modulo one, with average derivative-growth rate $\log2$ away from exceptional orbits. More directly, the invariant density $[\pi\sqrt{x(1-x)}]^{-1}$ gives $\int\log|4(1-2x)|\,d\mu(x)=\log2$. This is not a proof of chaos in financial markets. A calibrated model must be tested for sensitivity to timestep, initial condition, noise, detrending, parameter drift and stochastic alternatives. A continuous autonomous two-dimensional smooth system such as Eq.~\eqref{eq:tanh} should not be advertised as exhibiting a strange attractor; the map is a separate discrete-time benchmark. For a network map $x_{t+1}=F(x_t)$, propagate tangent vectors with $DF(x_t)$ and QR renormalization to estimate the Lyapunov spectrum. Coupling topology may synchronize or desynchronize dynamics. Empirical inference requires adequate time series and rejection of plausible stochastic nulls, not simply a positive finite-time estimate.

\FloatBarrier
\subsection{Selective withdrawal and the geometry of a finite intervention}\label{sec:withdrawproof}
A static preference for hybrid work is insufficient to justify reallocation. The admissible step must preserve physical feasibility, the independent-capability constraint and any applicable network bound. The following result is an exact local intervention test rather than a universal rule against automation.
\begin{proposition}[Finite feasible withdrawal]\label{prop:withdraw}
Let $M=C+R\succ0$, $g=b-d$, and let $p=e_{h_i}-e_{a_i}$, where $e_j$ is the standard coordinate vector. Suppose $z\in\mathcal X$ and $z+\varepsilon p\in\mathcal X$ for $0\leq\varepsilon\leq\bar\varepsilon$. If a switch incurs cost $s\varepsilon+k\varepsilon^2/2$ with $s,k\geq0$, the unique optimal withdrawal magnitude is
\begin{equation}
 \varepsilon^*=\clip_{[0,\bar\varepsilon]}\frac{p^\top(g-Mz)-s}{p^\top Mp+k}.
\end{equation}
For $\bar\varepsilon>0$, a strictly beneficial positive withdrawal exists if and only if $p^\top(g-Mz)>s$.
\end{proposition}
\begin{proof}
\emph{Step 1: admissible direction.} Changing $z$ by $\varepsilon p$ raises hybrid share by $\varepsilon$ and lowers autonomous share by the same amount, so the human-only share stays fixed. The bounds on $\varepsilon$ guarantee feasibility; in particular $\bar\varepsilon\leq a_i$.

\emph{Step 2: exact surplus change.} Symmetry of $M$ gives
\begin{align}
 W(z+\varepsilon p)-W(z)&=\varepsilon p^\top(g-Mz)-\frac{\varepsilon^2}{2}p^\top Mp,\\
 \Delta(\varepsilon)&=\varepsilon[p^\top(g-Mz)-s]-\frac{\varepsilon^2}{2}[p^\top Mp+k].
\end{align}
\emph{Step 3: optimal step.} Since $p\ne0$ and $M\succ0$, the coefficient $p^\top Mp+k$ is strictly positive. Differentiating $\Delta$ yields a strictly decreasing affine derivative and clipping its root gives the unique maximum. If the derivative at zero is positive, every sufficiently small positive feasible step increases surplus. If it is nonpositive, $\Delta(\varepsilon)<0$ for every $\varepsilon>0$. This proves the equivalence.
\end{proof}
\noindent\textbf{Interpretation.} A human-only replacement uses $p=-e_{a_i}$ instead. The opposite direction can justify renewed automation after performance or assurance improves. This formalization separates the decision to withdraw from a moral preference for a particular technology. A failed safety constraint may require intervention even when the short-run surplus change is negative; the hard constraint takes precedence. For uncertain marginal estimates, a margin on $p^\top(g-Mz)-s$ prevents unnecessary switching.
\begin{figure}[htbp]\centering\includegraphics[width=.94\textwidth]{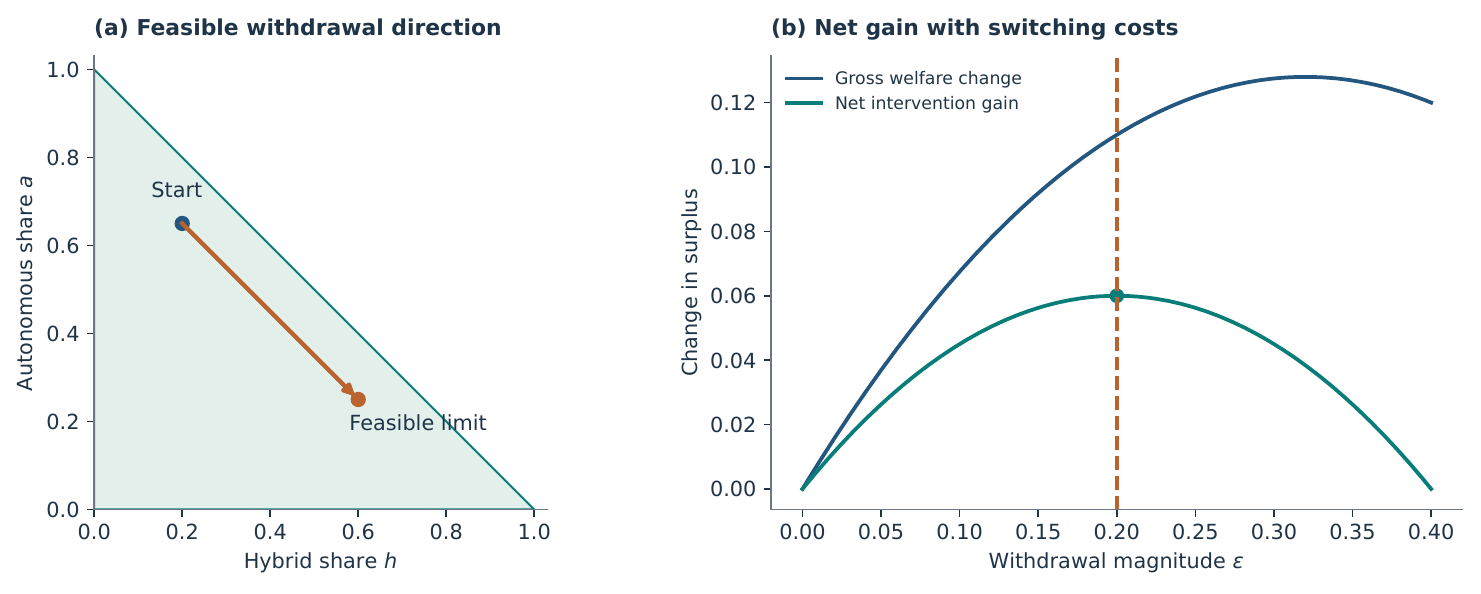}\caption{Finite selective withdrawal (Proposition~\ref{prop:withdraw}). (a) The feasible direction increases hybrid share and decreases autonomous share at constant total delegation. (b) The exact net benefit is a strictly concave quadratic along the line; the switching cost moves the stationary point towards zero. Synthetic values, not empirical estimates.}\label{fig:proof-withdraw}\end{figure}

\subsection{Robust network recovery under changes in adoption and infrastructure}\label{sec:robustproof}
Theorem~\ref{thm:gain} certifies a fixed network. A sequence of individually stable matrices is not sufficient to establish stability under arbitrary switching. A common comparison system supplies a conservative certificate that directly connects uncertain feedback coefficients with a safety margin.
\begin{theorem}[Uniform robust recovery by a common positive vector]\label{thm:robust}
Let $J(t)$ be locally bounded, measurable and Metzler for all $t$, and suppose there exists a constant Metzler Hurwitz matrix $\bar J$ with $J(t)\leq\bar J$ entrywise almost everywhere. Then there are $v\gg0$ and $\xi>0$ such that every solution of $\dot x=J(t)x$ satisfies
\begin{equation}\label{eq:robustnorm}
 \|x(t)\|_{v,\infty}\leq e^{-\xi(t-t_0)}\|x(t_0)\|_{v,\infty},\quad
 \|x\|_{v,\infty}=\max_i\frac{|x_i|}{v_i}.
\end{equation}
For an additive forcing $u(t)$, the right-hand side is augmented by $\int_{t_0}^t e^{-\xi(t-\tau)}\|u(\tau)\|_{v,\infty}\,d\tau$.
\end{theorem}
\begin{proof}
\emph{Step 1: common certificate.} Define $v=-\bar J^{-1}\one=\int_0^\infty e^{\bar Jt}\one\,dt\gg0$ and $\xi=\min_i1/v_i>0$. Positivity of the semigroup and Hurwitz stability justify the integral. Thus $J(t)v\leq\bar Jv=-\one\leq-\xi v$.

\emph{Step 2: diagonal similarity.} Set $V=\diag(v)$ and $y=V^{-1}x$. The transformed matrix $S(t)=V^{-1}J(t)V$ is Metzler, with row sums $\sum_jS_{ij}(t)=(J(t)v)_i/v_i\leq-\xi$. At any index attaining $\|y\|_\infty$, the upper Dini derivative of $|y_i|$ is bounded by
\begin{equation}
 S_{ii}|y_i|+\sum_{j\ne i}S_{ij}|y_j|+|(V^{-1}u)_i|
 \leq-\xi\|y\|_\infty+\|V^{-1}u\|_\infty.
\end{equation}
This also bounds the upper derivative of the maximum. The argument holds almost everywhere for the absolutely continuous solution.

\emph{Step 3: integrate.} Multiplying the scalar differential inequality by $e^{\xi t}$ and integrating yields Eq.~\eqref{eq:robustnorm} and the forced bound. No differentiability of the switching path is needed.
\end{proof}
\noindent\textbf{Interpretation.} For the two-layer model, construct an adverse comparison matrix from upper bounds on positive coupling and lower bounds on recovery, retaining the Metzler structure. If its block loop has spectral radius below one, Theorem~\ref{thm:gain} establishes the required Hurwitz property. The comparison may be conservative because extreme coefficients need not occur simultaneously. It can be used to formulate a robust adoption constraint under interval uncertainty, but estimation of credible uncertainty sets is still required.
\begin{figure}[htbp]\centering\includegraphics[width=.94\textwidth]{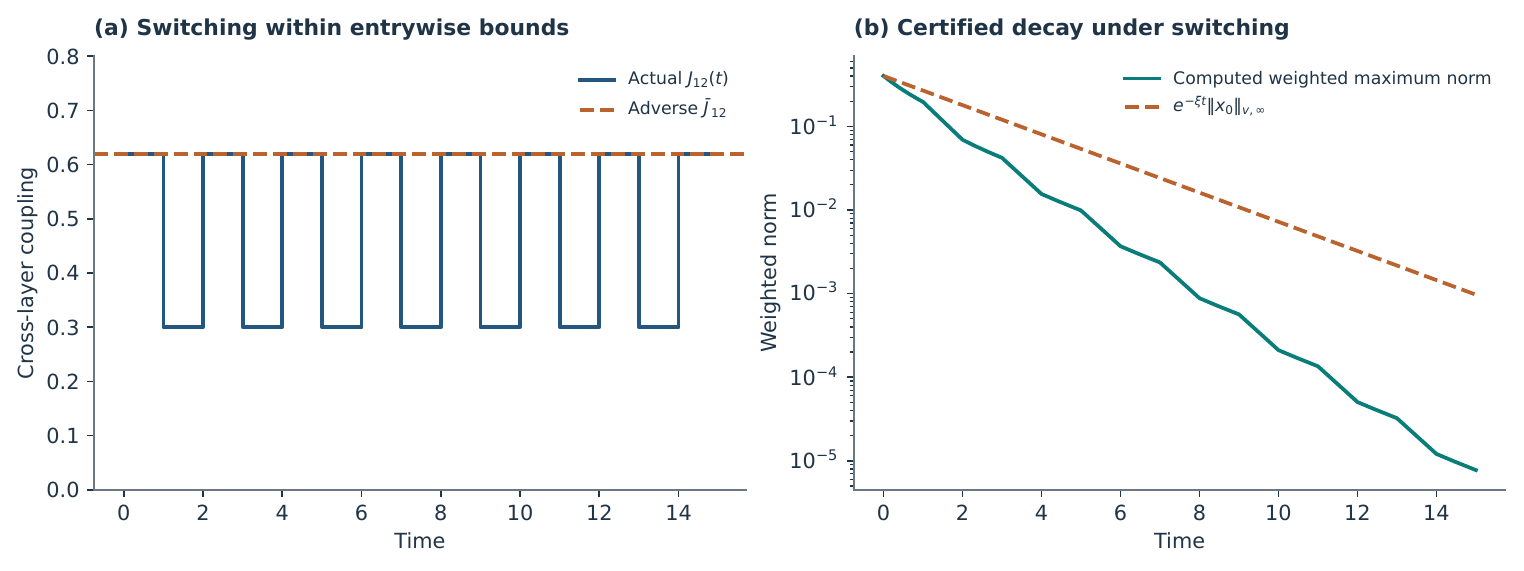}\caption{Common-vector recovery certificate (Theorem~\ref{thm:robust}). (a) Piecewise-constant coupling matrices lie below a single adverse comparison matrix. (b) The weighted maximum norm of the numerical trajectory remains below the certified exponential envelope. Parameters and switching are synthetic.}\label{fig:proof-robust}\end{figure}

\subsection{A joint constrained allocation theorem}\label{sec:jointproof}
\begin{figure}[htbp]\centering\includegraphics[width=.94\textwidth]{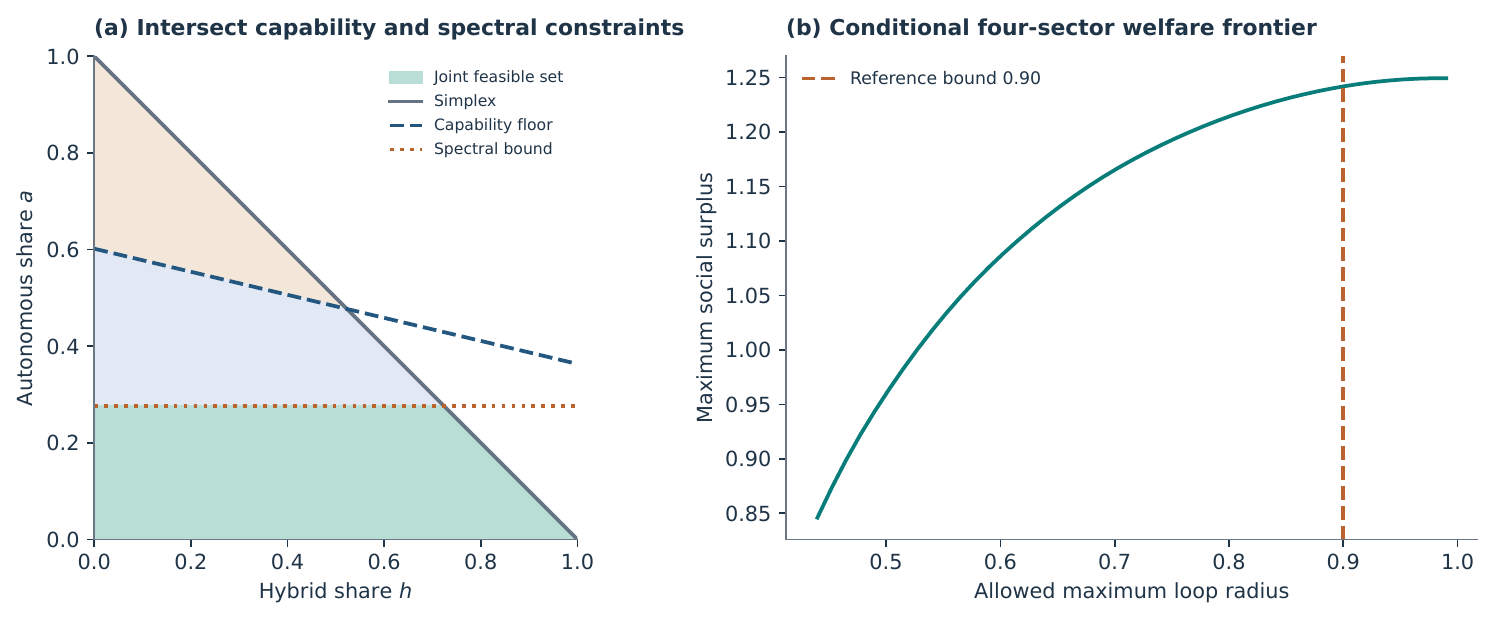}\caption{Conditional joint feasibility (Theorem~\ref{thm:joint}). (a) Intersection of a task simplex, a capability half-space and a spectral half-space. (b) The corresponding synthetic four-sector welfare--resilience trade-off obtained by resolving the constrained quadratic program at several allowed loop radii. The feasible frontier is conditional on the assumed feedback law.}\label{fig:joint-geometry}\end{figure}

The preceding results can be assembled without claiming a theorem for the entire nonlinear economy. Assume sector-specific skill parameters are fixed and nonnegative, and let the two-layer feedback multiplier be $g_f(z)=g_0+\zeta\bar a$ with $g_0,\zeta\geq0$, $\bar a=\sum_s\omega_s a_s$, $\omega_s\geq0$, $\sum_s\omega_s=1$. Put $B_f=g_fB_0$, $C_f=g_fC_0$ and $r_0=\rho(A^{-1}B_0D_f^{-1}C_0)>0$.
\begin{theorem}[Joint capability and spectral feasibility]\label{thm:joint}
For $0<\bar r<1$, the set $\mathcal X$ of allocations satisfying the task simplices, sector-specific viability constraints of Theorem~\ref{thm:skill} and $\rho(L_f(z))\leq\bar r$ is a closed convex polytope. If it is nonempty, there is a unique conditional welfare maximizer and projected gradient converges as in Theorem~\ref{thm:convergence}. At every fixed feasible allocation the associated linear feedback matrix is Hurwitz. If recovery matrices are fixed and the same scalar multiplier bounds all realized couplings, the linear subsystem is uniformly exponentially stable under arbitrary measurable switching within $\mathcal X$.
\end{theorem}
\begin{proof}
\emph{Step 1: linearize the viability condition, not the dynamics.} For each $s$, substituting $m_s=1-h_s-a_s$ into Eq.~\eqref{eq:skillviability} yields
\begin{multline}
 (1-H_{\min,s})\eta_s(1-\kappa_s)h_s+[(1-H_{\min,s})\eta_s+H_{\min,s}\mu_s]a_s\\
 \leq (1-H_{\min,s})\eta_s-H_{\min,s}\delta_{H,s}.
\end{multline}
This is an affine half-space even when $\kappa_s>1$.

\emph{Step 2: spectral reduction.} Scalar multiplication gives $\rho(L_f)=r_0(g_0+\zeta\bar a)^2$. Since the multiplier is nonnegative, the constraint is exactly $g_0+\zeta\bar a\leq\sqrt{\bar r/r_0}$, another affine half-space. If $\zeta=0$ it is either always satisfied or infeasible. Intersecting with the bounded product of simplices gives the polytope.

\emph{Step 3: optimize and certify.} Apply Theorems~\ref{thm:allocation} and \ref{thm:convergence} on the nonempty set. At each feasible point $\rho(L_f)\leq\bar r<1$, so Theorem~\ref{thm:gain} applies. Under switching, choose the adverse matrix with multiplier $\sqrt{\bar r/r_0}$ and unchanged recovery matrices. It dominates all $J(z)$ entrywise and is Hurwitz; apply Theorem~\ref{thm:robust}. This last assertion covers the linear subsystem, not the endogenous evolution of the complete economy.
\end{proof}
Figure~\ref{fig:joint-geometry} shows how both constraints intersect in a one-task reduction. Experiment 9 extends this geometry to four sectors. The simplification $g_f(z)=g_0+\zeta\bar a$ is a modelling hypothesis, not an empirical finding. A nonmonotone or matrix-valued feedback law can produce a nonconvex feasible set and invalidate the optimization conclusion.

\subsection{Investment expectations and fundamental surplus}\label{sec:investmentproof}
Equation~\eqref{eq:fundamental} does not identify speculative mispricing without a valuation model. Instead, consider the following reduced decision problem: $K\geq0$ denotes investment scale, $v>0$ its realized linear marginal value, $q>0$ private diminishing returns, $\chi\geq0$ a private expectation premium, and $r_K\geq0$ unpriced social risk or congestion. The private expected surplus is $P_K(K)=(v+\chi)K-qK^2/2$; realized social surplus is $W_K(K)=vK-(q+r_K)K^2/2$.
\begin{proposition}[Conditional capital overinvestment and realized loss]\label{prop:investment}
Under these assumptions, $K^p=(v+\chi)/q$, $K^w=v/(q+r_K)$, and
\begin{align}
 K^p-K^w&=\frac{q\chi+r_K(v+\chi)}{q(q+r_K)}\geq0,\\
 W_K(K^w)-W_K(K^p)&=\frac{q+r_K}{2}(K^p-K^w)^2.
\end{align}
Equality holds if and only if $\chi=r_K=0$.
\end{proposition}
\begin{proof}
The objectives have second derivatives $-q$ and $-(q+r_K)$, both strictly negative. Their first derivatives vanish at the displayed positive scales. Subtracting the two fractions gives the nonnegative wedge, whose numerator is zero precisely under the stated conditions since $v,q>0$. Completing the square gives $W_K(K)=v^2/[2(q+r_K)]-(q+r_K)(K-K^w)^2/2$, proving the loss identity.
\end{proof}
\noindent\textbf{Meaning and limitations.} This is an overinvestment result conditional on the assumed premium and external cost, not a proof of an actual financial bubble. The premium is relative to realized net value; in a stochastic economy optimistic outcomes can be rational ex ante. A negative premium or positive investment spillover can reverse the direction. The mechanisms discussed by \citet{race2026,ecb2026,imf2026} motivate investigating these terms. Figure~\ref{fig:proof-invest}b shows the marginal-return geometry. For the illustrative values $v=2,q=1,\chi=1,r_K=0.5$, $K^p=3$, $K^w=4/3$, and the realized welfare loss is $25/12$. A future calibration must estimate returns, capacity utilization, financing and spillovers rather than imposing positive coefficients.

\subsection{Provider modularity beyond the two extreme cases}\label{sec:groupedproof}
\begin{corollary}[Independent provider groups]\label{cor:groups}
Let $N$ firms be partitioned into $G$ disjoint provider groups of sizes $n_1,\ldots,n_G$ with $\sum_g n_g=N$. Each provider fails independently with common probability $p$, disabling all members of its group. Then
\begin{equation}
 \E L=Np,\qquad \operatorname{Var}(L)=p(1-p)\sum_g n_g^2,\qquad
 \E[s^L]=\prod_g(1-p+ps^{n_g}).
\end{equation}
For fixed $G$ dividing $N$, equal sizes minimize variance, which then equals $N^2p(1-p)/G$. The probability $\Pr(L\geq k)$ for equal sizes is $\Pr[\mathrm{Bin}(G,p)\geq\lceil kG/N\rceil]$. Lower variance need not imply a smaller tail at every $k$.
\end{corollary}
\begin{proof}
Write $L=\sum_g n_gU_g$ for independent Bernoulli variables. Add expectations and variances, and multiply their probability-generating functions. Cauchy--Schwarz gives $(\sum_g n_g)^2\leq G\sum_g n_g^2$ with equality exactly for equal sizes. For equal groups $L=(N/G)\sum_gU_g$, yielding the binomial tail. For a counterexample to uniform tail dominance take $N=20,p=0.05,k=10$. With one group the probability is $0.05$; with two groups it is $1-(1-p)^2=0.0975$, despite halving the variance. This establishes the final assertion.
\end{proof}
The dependence assumption is essential. With correlated provider failures the variance contains $2\sum_{g<h}n_gn_h\operatorname{Cov}(U_g,U_h)$; positive upstream correlation may erase much of the apparent diversification benefit. The result supports exposure-weighted mapping rather than counting nominal vendors, consistent with the 2026 consortium evidence \citep{boeconsortium2026}. Figure~\ref{fig:proof-providers} visualizes the exact grouped distributions.

\subsection{Chaos and network synchronization}\label{sec:syncproof}
To move beyond an isolated logistic benchmark, consider $N$ identical local discrete maps $F(x)=rx(1-x)$ and a nonnegative symmetric row-stochastic matrix $W_N$ describing a connected undirected network. In this subsection $W_N$ is a coupling matrix, not the welfare objective $W(z)$. For $0\leq\epsilon\leq1$ define
\begin{equation}\label{eq:coupledmap}
 x_{t+1}=K_\epsilon F(x_t),\qquad K_\epsilon=(1-\epsilon)I+\epsilon W_N,
\end{equation}
where $F$ is applied componentwise. A sector's next activity is a convex combination of its own and its neighbours' nonlinear updates. This is a stylized network feedback test, not an identified investment law. Let $1=\nu_1>\nu_2\geq\cdots\geq\nu_N\geq-1$ be the eigenvalues of $W_N$.
\begin{theorem}[Transverse Lyapunov exponents of a coupled-map network]\label{thm:sync}
The cube $[0,1]^N$ and synchronized manifold $x=s\one$ are invariant when $0\leq r\leq4$. Suppose the scalar synchronized orbit has a finite Lyapunov exponent $\lambda_0=\lim_{T\to\infty}T^{-1}\sum_{t=0}^{T-1}\log|F'(s_t)|$. The linear transverse mode $j\geq2$ has exponent
\begin{equation}\label{eq:sync}
 \lambda_j=\lambda_0+\log|1-\epsilon+\epsilon\nu_j|.
\end{equation}
A zero mode multiplier gives exponent $-\infty$. If all transverse exponents are negative, infinitesimal deviations transverse to that orbit decay exponentially in the asymptotic linear sense; if any is positive, the corresponding tangent perturbation grows asymptotically. These are orbitwise linear statements, not uniform nonlinear basin guarantees.
\end{theorem}
\begin{proof}
\emph{Step 1: invariant set and synchronized dynamics.} The logistic map maps $[0,1]$ into $[0,1]$; $K_\epsilon$ is a nonnegative row-stochastic matrix. Thus each coordinate after the update is a convex combination of values in $[0,1]$. Since $K_\epsilon\one=\one$, $x_t=s_t\one$ implies $x_{t+1}=F(s_t)\one$.

\emph{Step 2: linearize along the orbit.} The derivative of the vector update is\[K_\epsilon\diag(F'(x_{1t}),\ldots,F'(x_{Nt})).\] On the synchronized manifold it equals $F'(s_t)K_\epsilon$. By symmetry, $W_N=U\diag(\nu_j)U^\top$ for an orthogonal $U$ with first column $\one/\sqrt N$. In coordinates $\delta_t=U^\top\Delta x_t$, the tangent equation becomes
\begin{equation}
 \delta_{j,t+1}=F'(s_t)(1-\epsilon+\epsilon\nu_j)\delta_{j,t}.
\end{equation}
The first mode is longitudinal and the others are transverse.

\emph{Step 3: iterate the scalar variational equation.} For a nonzero initial mode and nonzero multiplier, the absolute growth factor after $T$ steps is $|1-\epsilon+\epsilon\nu_j|^T\prod_{t=0}^{T-1}|F'(s_t)|$. Taking logs, dividing by $T$ and passing to the assumed limit yields Eq.~\eqref{eq:sync}. If the multiplier is zero, the linear mode is annihilated after one step. The sign determines asymptotic exponential growth or decay. The longitudinal exponent is $\lambda_0$, independent of coupling. This establishes the result.
\end{proof}
\begin{figure}[htbp]\centering\includegraphics[width=\textwidth]{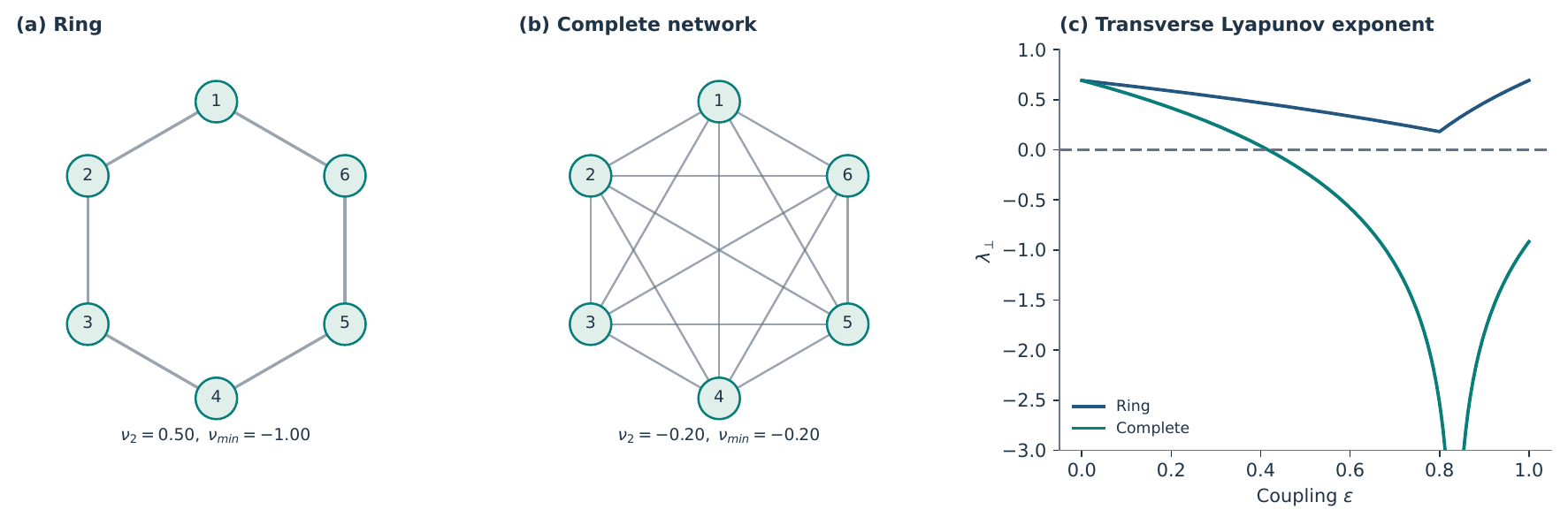}\caption{Geometry of network-induced synchronization (Theorem~\ref{thm:sync}). (a,b) Six-node symmetric row-stochastic ring and complete topologies. (c) Maximum transverse Lyapunov exponent for typical $r=4$ synchronized dynamics ($\lambda_0=\log2$); negative values indicate transverse linear attraction. The isolated map remains chaotic along the synchronized manifold.}\label{fig:sync}\end{figure}
For a six-node ring with nearest-neighbour weights $1/2$, $\nu_j=\cos(2\pi(j-1)/6)$, up to ordering; the second-largest eigenvalue is $1/2$. A complete graph with off-diagonal weights $1/5$ has all transverse eigenvalues $-1/5$. At $\epsilon=1/2$ and typical $r=4$ orbits, the ring's maximal transverse exponent is $\log2+\log(3/4)=\log(3/2)>0$, while the complete graph gives $\log2+\log(2/5)=\log(4/5)<0$. Thus the more connected network synchronizes chaotic activity locally while the ring fails to do so. This is not a claim that dense networks always synchronize or that synchronization is socially harmful. Synchronized activity can improve coordination or create common-mode volatility, depending on what the state measures. The benchmark is a direct application of master-stability reasoning \citep{pecora1998}; it provides a mechanism for hypotheses concerning common AI strategies rather than evidence of chaos in stock prices.
\begin{figure}[htbp]\centering\includegraphics[width=.94\textwidth]{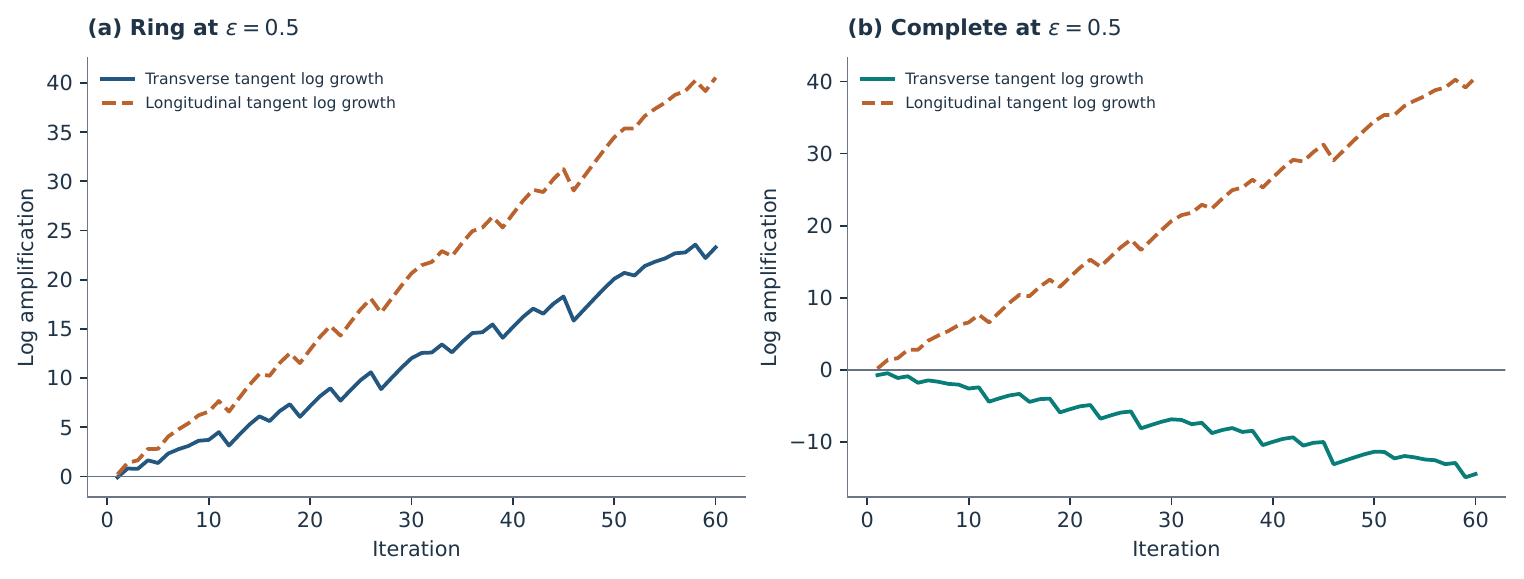}\caption{Finite-time variational check at $\epsilon=0.5$. Both networks use the same synchronous scalar trajectory and thus the same longitudinal derivative product. The transverse curves differ by their eigenmode multiplier, as Eq.~\eqref{eq:sync} predicts. These are tangent growth factors, not nonlinear trajectories or financial observations.}\label{fig:sync-tangent}\end{figure}

\section{Empirical evidence and its scope}
\subsection{Reproducing a randomized classroom study}
We analyze the public score data and code accompanying \citet{bastani2025}. The experiment compares control instruction, unrestricted GPT Base and a GPT Tutor designed to provide guided assistance. Assisted practice is followed by an immediate unaided exam. This is a secondary replication of the authors' experiment; it is not a new trial or a delayed-retention study.

Following the published specification, we exclude the honours group and use complete cases: 2,848 student-session observations from 825 students in 44 classrooms. OLS includes both treatment indicators, previous GPA, and teacher, session, grader and year indicators. Standard errors cluster by classroom with the CR1 correction. We use $t_{43}$ intervals and apply Holm adjustment to the three exam contrasts. A second numerical implementation directly constructs the cluster-score covariance. Regression coefficients and covariance entries agree to within $3\times10^{-15}$; all four primary treatment estimates and standard errors match the publication's displayed three decimals. The pinned data, original scripts and reproduction code accompany the paper.

\begin{figure*}[t]\centering
\includegraphics[width=.96\textwidth]{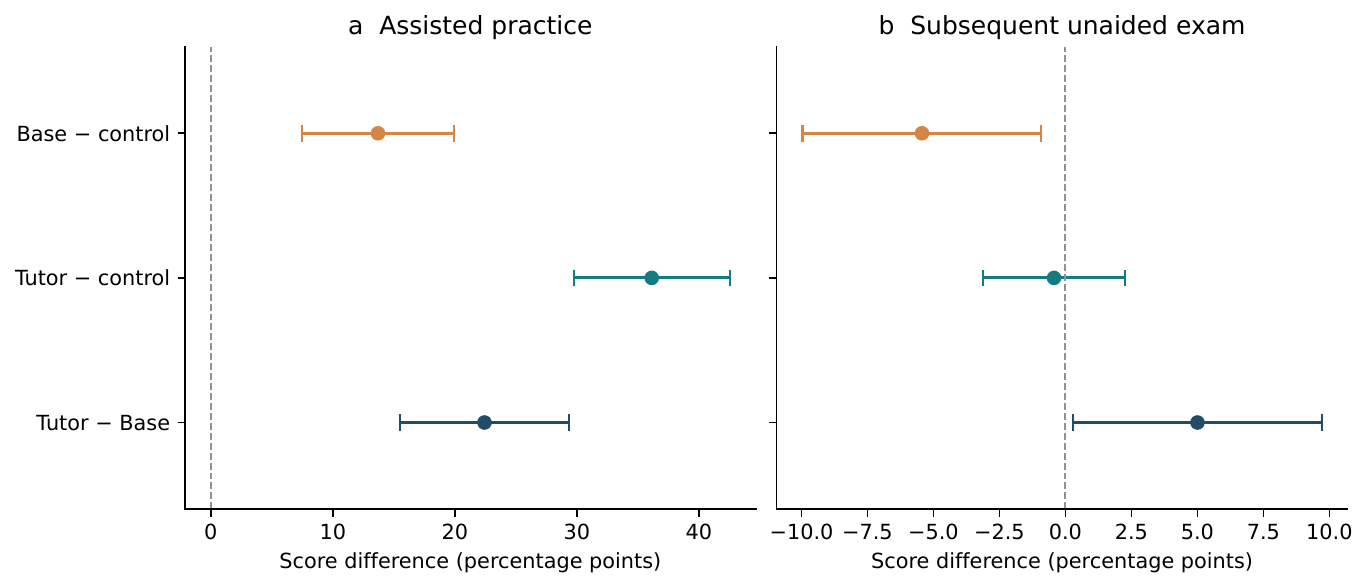}
\caption{Classroom-study replication and the direct Tutor--Base contrast. Outcomes are differences in percentage points of available marks. Bars show nominal 95\% classroom-clustered intervals. The three unaided-exam contrasts do not pass a 5\% threshold after Holm adjustment. Practice gains and unaided performance must therefore be reported separately. Data: \citet{bastani2025}; calculations in this paper.}\label{fig:learning}
\end{figure*}

Figure~\ref{fig:learning} separates assisted and unaided outcomes. GPT Base increases practice scores by 13.70 percentage points (nominal 95\% interval 7.45--19.95); GPT Tutor increases them by 36.13 points (29.73--42.53). The Tutor--Base practice difference is 22.43 points (15.53--29.32). On the unaided exam, Base--control is $-5.43$ points ($-9.96$ to $-0.91$), whereas Tutor--control is $-0.43$ points ($-3.13$ to 2.27). Absence of a detectable Tutor--control effect does not establish equivalence.

The additional Tutor--Base exam difference is 5.00 points (0.30--9.70), nominal $p=.038$. Holm-adjusted exam $p$ values are .059 for Base--control, .749 for Tutor--control and .075 for Tutor--Base. Thus the direction is consistent with a benefit of guided assistance relative to unrestricted access, but the three-comparison family does not support a 5\% rejection. This conservative extension is distinct from the original paper's primary inference.

Removing the source's five reported noncompliant class-session cells leaves 2,805 observations. The Tutor--Base exam difference becomes 4.97 points (0.30--9.64), adjusted $p=.075$. The close point estimates support numerical robustness to these specific exclusions; post-assignment exclusion does not strengthen randomization. One school, a complete-case analysis and an immediate outcome limit generalization. This study supports evaluating independent performance, not a universal claim about long-term human-capital decay.

\subsection{Observed task-use concentration}
We separately analyze official February and March 2025 Anthropic Economic Index aggregates \citep{handa2025,anthropicmarch2025}. These provider-specific historical samples describe interactions, not representative worker adoption. Removing the non-task label and renormalizing leaves 3,513 and 3,364 substantive task labels. The top 100 account for 50.53\% and 54.80\% of use; inverse-Herfindahl effective counts are 137.74 and 98.10. Broad task coverage therefore coexists with concentrated observed use.

Conditional on the five classified modes, augmentation represents 57.45\% and 56.94\%. These categories are not measured hybrid-production shares. A learning-labelled conversation does not establish learning, and an automation-labelled conversation does not establish displacement. Missing and filtered mass matter: the February six-mode file totals only 84.21\%, with an unexplained remainder, whereas March totals approximately 100\%. We report conditional shares rather than extrapolating them to all use.

\begin{figure*}[t]\centering
\includegraphics[width=.90\textwidth]{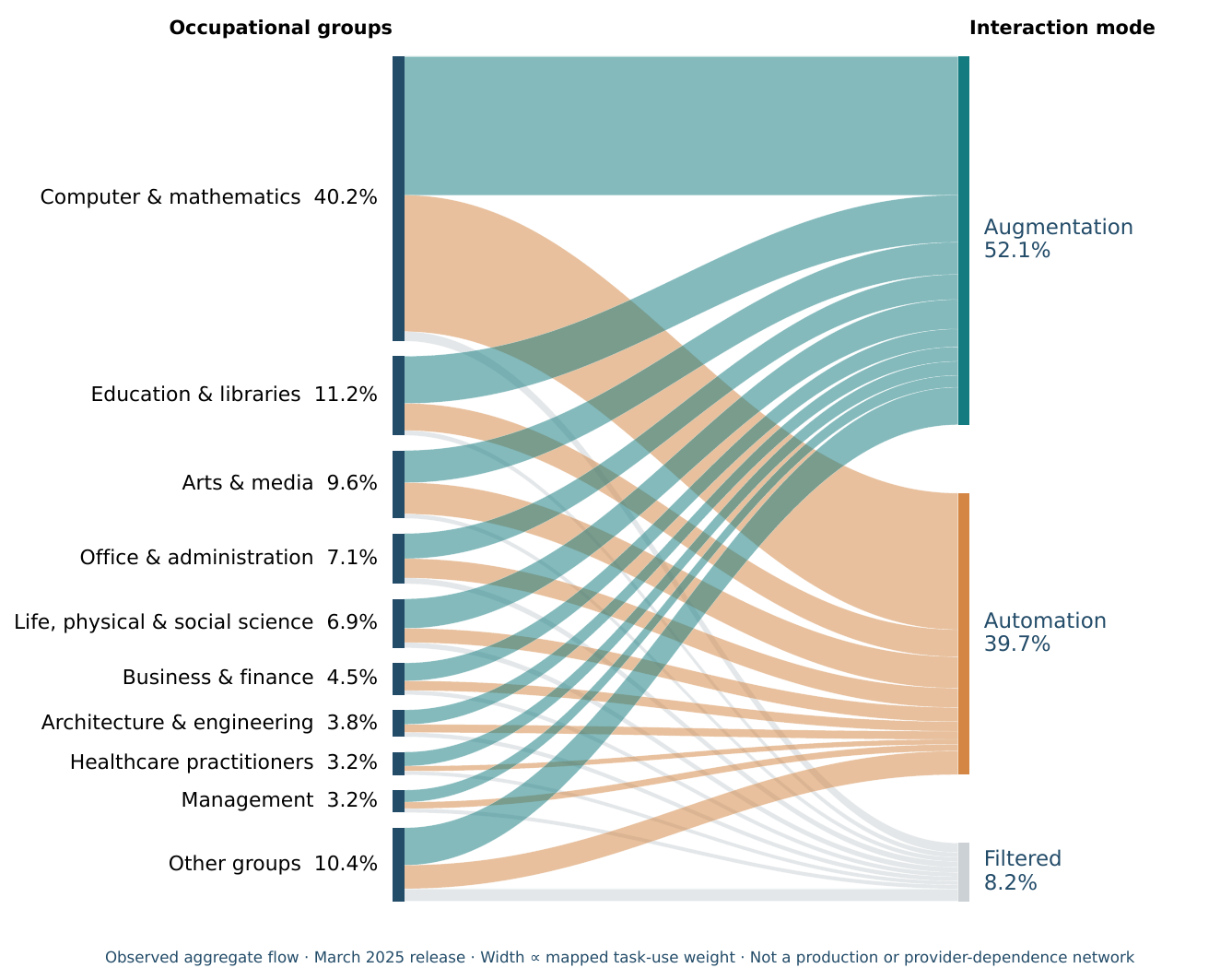}
\caption{Observed occupation-to-interaction flow in the March 2025 provider aggregates. Widths encode mapped task-use weight after equal allocation across distinct linked O*NET occupations. Small occupation groups are pooled. This measured bipartite flow is an interaction map, not a production-dependency network or an outage simulation. Filtered classifications remain visible.}\label{fig:flow}
\end{figure*}

Figure~\ref{fig:flow} displays the mapped interaction structure. In March, 98.22\% of substantive task-use weight maps to occupations. Computer and mathematical tasks account for 40.24\% of mapped weight. Among 17 occupation groups with at least 0.5\% of mapped use, classified augmentation ranges from 44.60\% to 73.14\%; ten retain a majority even when all filtered interactions are assigned to automation. Two occupation-level recomputations conflict with a universal claim in the source's prose. The appendices preserve this unresolved discrepancy. Independent arithmetic verifies 49 identities and conservation checks, but cannot resolve source classification uncertainty.

The operational implication is to prioritize evaluation by workload while separately covering rare high-consequence tasks. These data do not establish economic welfare or causal change between releases: user composition, models and classifiers differ. We do not construct sampling intervals from aggregate percentages without the underlying sampling information.

\subsection{Business-survey context}
The published BTOS analysis of \citet{bonney2026} provides complementary firm-level context. Its Table 4 reports that 95.7\% of AI-using firms attribute no net employment change to AI over the preceding six months; 2.3\% report an increase and 2.0\% a decrease (firm-weighted standard errors 0.14, 0.08 and 0.09 percentage points). Employment weighting gives 93.9\%, 3.7\% and 2.4\%, respectively. These are reported attribution categories, not causal effects or percentages of jobs gained or lost. We transcribe and check the published totals; we do not claim to reproduce the underlying confidential microdata analysis. Net categories can conceal simultaneous hiring and separations. Consequently, task automation cannot be converted directly into job-loss forecasts.

\section{Observed investment, equity prices and valuation discipline}\label{sec:market-evidence}
\subsection{A reproducible financial panel}
We assemble an exploratory panel from the SEC's entity-wide XBRL Company Facts and archived vendor-adjusted daily prices \citep{secdata,yahoodata}. The purposively selected firms are Microsoft, Amazon, Alphabet, Meta and NVIDIA, together with Intuitive Surgical, Rockwell Automation and Boston Scientific as heterogeneous domain-oriented comparators. These companies are neither pure portfolios of general versus specialized intelligence nor a representative sample of AI investment. Company selection and the descriptive estimands were recorded before computing the panel; the analysis was not preregistered.

The financial panel contains 56 annual observations with fiscal periods ending in 2019--2025. We retain annual durations of 330--400 days from 10-K filings and amendments available by 7 December 2026, selecting the latest reported eligible fact. Each observation records its tag, accession, filing date and fiscal dates. Three NVIDIA investment observations for 2019--2021 lack an eligible standard-tag annual value and remain missing; quarterly observations are not extrapolated. The 2022--2025 comparison is complete. Fiscal periods are not synchronized: NVIDIA's period ending in January 2025 largely reflects calendar 2024, unlike a December year end.

We measure cash investment using payments for property, plant and equipment, or the broader productive-assets tag where the narrower measure is unavailable. The latter can include software and other intangibles. These categories exclude some noncash lease additions and are not AI-specific capital expenditure. Operating cash flow (CFO) minus this cash-investment measure is a simple accounting residual, not a consistently adjusted free-cash-flow-to-equity measure. As a source check, Microsoft's 2025 CFO of \$136.162 billion and cash PP\&E additions of \$64.551 billion match its published cash-flow statement \citep{msft2025cash}.

\begin{figure}[htbp]\centering\includegraphics[width=\textwidth]{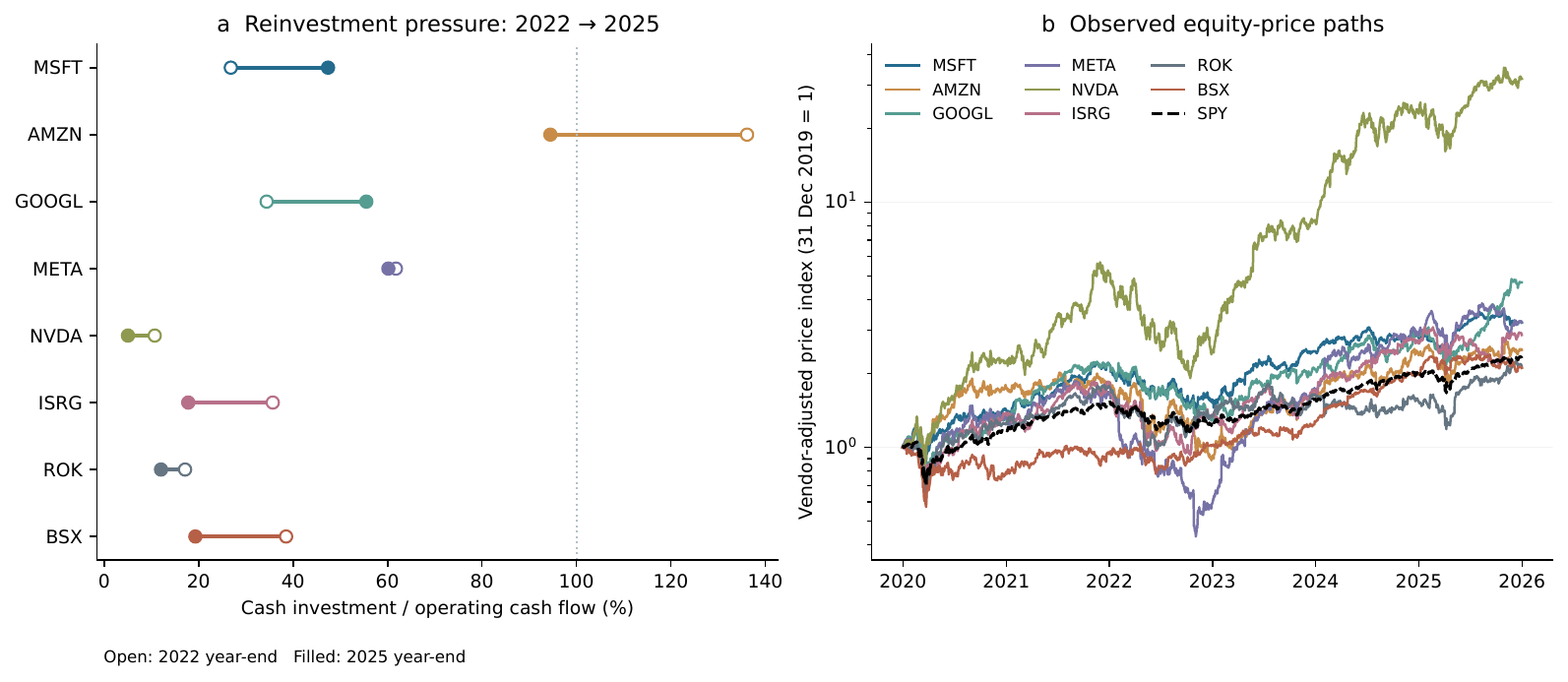}
\caption{Observed financial and market evidence. (a) Cash-investment/CFO ratios for fiscal years ending in 2022 and 2025; definitions and fiscal dates vary as documented. (b) Vendor-adjusted price paths from 31 December 2019 to 31 December 2025, normalized to one and shown on a logarithmic scale. SPY is a broad-market comparator. Neither panel isolates AI-attributable cash flows or establishes mispricing.}\label{fig:market-evidence}
\end{figure}

\subsection{Reinvestment pressure is heterogeneous}
Microsoft's cash-investment/CFO ratio rises from 26.83\% in 2022 to 47.41\% in 2025, and Alphabet's from 34.41\% to 55.52\%. Amazon declines from 136.13\% to 94.48\%, while Meta changes from 61.79\% to 60.18\%. NVIDIA declines from 10.72\% to 5.05\%. For the three domain-oriented comparators, the corresponding changes are 35.71\% to 17.81\% for Intuitive Surgical, 17.14\% to 12.05\% for Rockwell and 38.53\% to 19.32\% for Boston Scientific. Different business models, outsourcing and accounting boundaries prevent interpreting these ratios as a ranking of AI research efficiency.

The mixed directions are informative: a single aggregate narrative of uniformly accelerating investment pressure does not describe this cohort. An investment boom may coexist with strong operating cash generation, and a low manufacturer capex ratio can reflect fabrication performed elsewhere. The evidence supports examining the financing and realization of investment firm by firm. It does not identify whether specialized intelligence earns a higher marginal return than general capabilities.

The common price window contains daily observations for all eight firms and SPY. Over the six-year window, vendor-adjusted cumulative price changes range from 110.86\% for Boston Scientific to 3,084.58\% for NVIDIA, compared with 131.21\% for SPY. Maximum daily drawdowns range from 37.11\% for Microsoft to 76.74\% for Meta within this cohort. Monthly-return correlations with SPY range from 0.540 to 0.730. The compound-return identity is checked against the endpoint ratio. These are retrospective vendor series, subject to adjustment methodology and survivorship from purposive firm selection; they are not a point-in-time trading backtest or causal estimates of AI announcements. Return covariance is a financial co-movement measure, not a physical dependency graph.

\subsection{Addressing the bubble hypothesis without assuming it}
An AI bubble is an empirical hypothesis about prices relative to sustainable distributable cash flows and discount rates. Exceptional realized returns, concentrated ownership or a rising investment ratio alone do not identify it. Our panel does not isolate AI-specific cash flows or recover investors' historical expectations, so it cannot reject a rational-growth explanation for prices.

To make the hypothesis testable, consider a normalized equity-payout scenario with current distributable payout $F_0$, ten years of growth $g$, discount rate $r$ and terminal growth $h<r$:
\begin{equation}
\frac{V}{F_0}=\sum_{t=1}^{10}\frac{(1+g)^t}{(1+r)^t}
+\frac{(1+g)^{10}(1+h)}{(r-h)(1+r)^{10}}.
\end{equation}
At $r=10\%$ and $h=3\%$, multiples of 25, 50 and 100 require ten-year growth of 10.15\%, 19.52\% and 29.14\%, respectively. For a multiple of 50, changing $r$ from 8\% to 12\% changes required growth from 14.26\% to 24.02\%. The numbers are computed scenarios, not estimated market-implied growth for the eight firms. In particular, $F_0$ is not replaced by CFO minus cash capex without reconciling financing, dilution and other claims.

\begin{figure}[htbp]\centering\includegraphics[width=.78\textwidth]{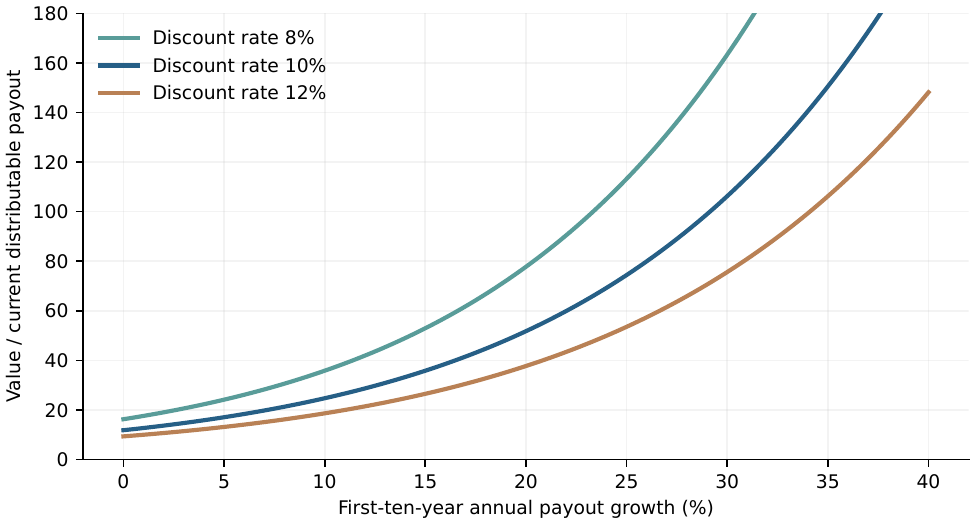}
\caption{Conditional payout-valuation requirements. Ten explicit growth years and 3\% terminal growth are assumed. Curves illustrate discount-rate sensitivity; they are not fitted valuations or evidence that any observed firm is overpriced.}
\end{figure}

The actionable implication is to require investment proposals to state the cash-flow realization path, domain-specific verification cost and downside financing capacity. A stronger bubble test needs contemporaneous market capitalizations, distributable cash-flow forecasts and alternative discount-rate assumptions on matching dates. The present findings motivate that test but do not label a bubble as an observed result.

\section{Observed commodity inputs and sectoral exposure}\label{sec:industry-evidence}
\subsection{Measured structure rather than a synthetic supply chain}
We analyze the official 2017 detailed BEA use table in its supply--use framework \citep{beause2017,beaguide}. The benchmark provides 402 commodity rows and 402 industry/accounting columns, with expenditures in millions of dollars. It predates the recent generative-AI expansion and supplies a measured historical structure, not current AI adoption. The customs-duties accounting column has zero output; two columns have no positive intermediate-input profile and are excluded from the similarity visualization.

A use-table entry $U_{cj}$ is industry $j$'s expenditure on commodity $c$ at purchasers' prices. A commodity category is not an identified supplier firm. Domestic supply and imported inputs cannot be separated by simply multiplying this table by a basic-price supply matrix. We therefore do not treat the square-shaped commodity-use block as industry adjacency or take its Leontief inverse. Its correct representation here is a commodity--industry bipartite network.

The archived signed table contains seven negative entries totaling \$660 million in absolute value. For nonnegative exposure shares only, define $U^+_{cj}=\max(U_{cj},0)$ and preserve the excluded entries in the audit. Positive entries total \$14,856,328 million, so the adjustment is 0.00444\% of positive mass. Column sums reproduce published intermediate-input totals to within \$13 million, consistent with detail rounding; intermediate inputs plus value added reproduce gross output within \$1 million. These checks concern accounting consistency, not measurement-error-free coefficients.

\subsection{Exposure, concentration and common input shocks}
Let $y_j$ be measured gross output, $E_{cj}=U^+_{cj}/y_j$ and $P_{cj}=U^+_{cj}/\sum_d U^+_{dj}$ for positive-output, positive-input columns. $E$ measures direct spending exposure per unit output; $P$ measures input composition. The concentration statistic $1/\sum_c P_{cj}^2$ is an effective number of commodity categories, not a count of independent suppliers.

For small relative commodity-price disturbances $\epsilon$, fixed input quantities and unchanged output prices, the direct cost increase per baseline output is
\begin{equation}
\Delta k=E^\top\epsilon,\qquad
\operatorname{Cov}(\Delta k)=E^\top\Omega E,
\end{equation}
where $\Omega$ is the shock covariance. This connects measured expenditures to the quadratic risk term in the allocation model. The covariance identity is algebraic; $\Omega$ and substitution responses are not estimated here. Under the illustrative unit-independent-shock choice $\Omega=I$, the matrix is positive semidefinite and its diagonal equals the sum of squared input intensities, both checked numerically. This calculation does not simulate a physical supply interruption or dynamic economic collapse.

A predeclared broad ICT bundle consists of commodity-code prefixes 3341, 3344, 5112, 5182 and 5415: computer hardware, electronic components, software, hosting and computer services. These are input purchases, not AI usage or automation shares. In 2017, their direct spending relative to gross output is 18.08\% for software publishers, 8.77\% for semiconductors, 7.13\% for hosting, 1.50\% for architecture/engineering, 1.31\% for surgical instruments and 0.88\% for hospitals. Electromedical equipment has 9.16\%, showing that medical-related activities are not homogeneous in their input structure.

\begin{figure}[htbp]\centering\includegraphics[width=\textwidth]{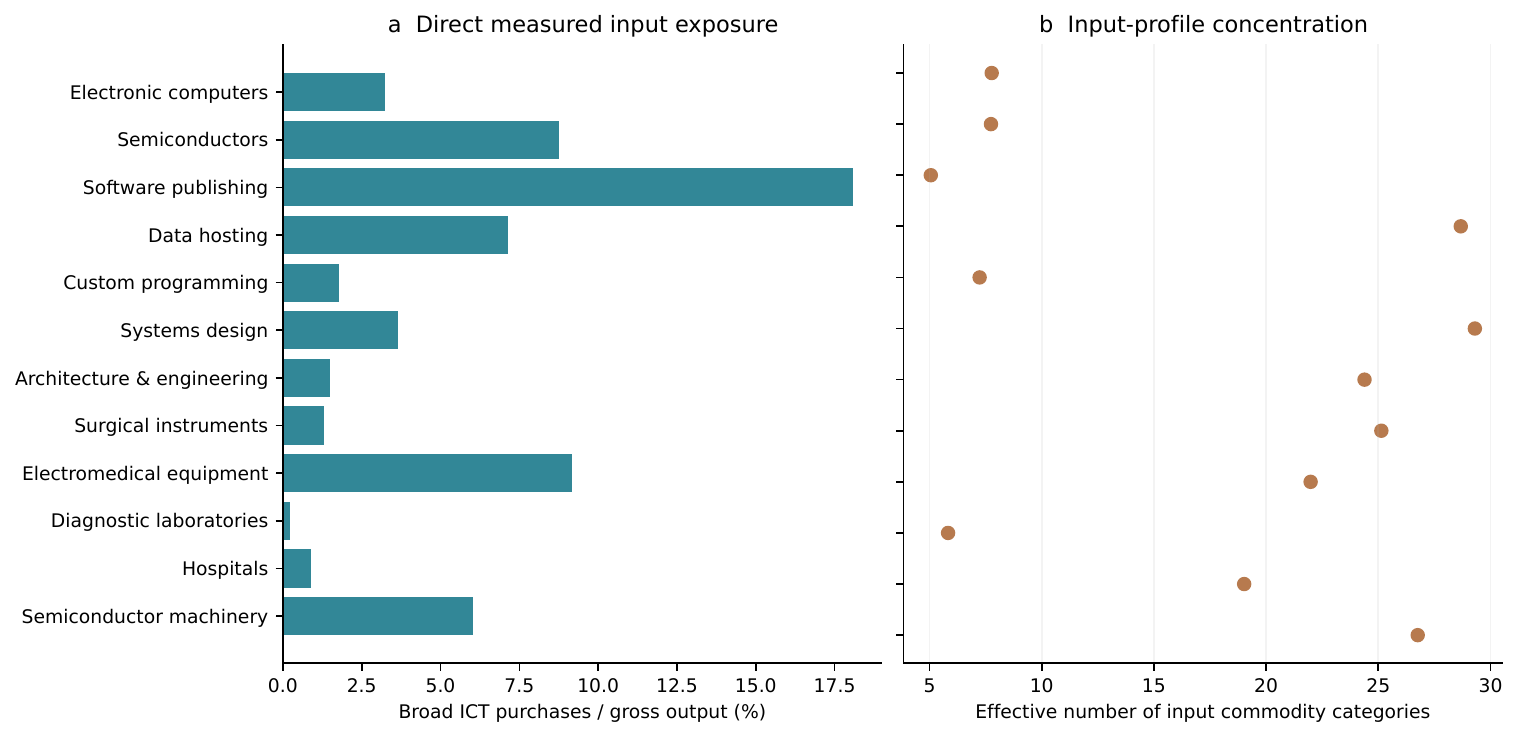}
\caption{Observed 2017 input profiles in selected sectors. ICT inputs use the stated commodity-code bundle and are not AI-attributable purchases. Effective category counts summarize concentration across all positive intermediate inputs. Values are accounting-based descriptions, not causal rankings of automation benefit.}\label{fig:industryexposure}
\end{figure}

Effective input-category counts range from 5.06 for software publishing to 29.30 for computer systems design among the displayed sectors. Hosting has 28.67, architecture/engineering 24.38, surgical instruments 25.13 and hospitals 19.02. Neither digital intensity nor input diversity establishes that autonomous execution is desirable. A sector with low purchased ICT expenditure can still contain highly automatable administrative tasks, while a digitally intensive activity may require strong verification for rare severe errors.

\begin{figure}[htbp]\centering\includegraphics[width=.94\textwidth]{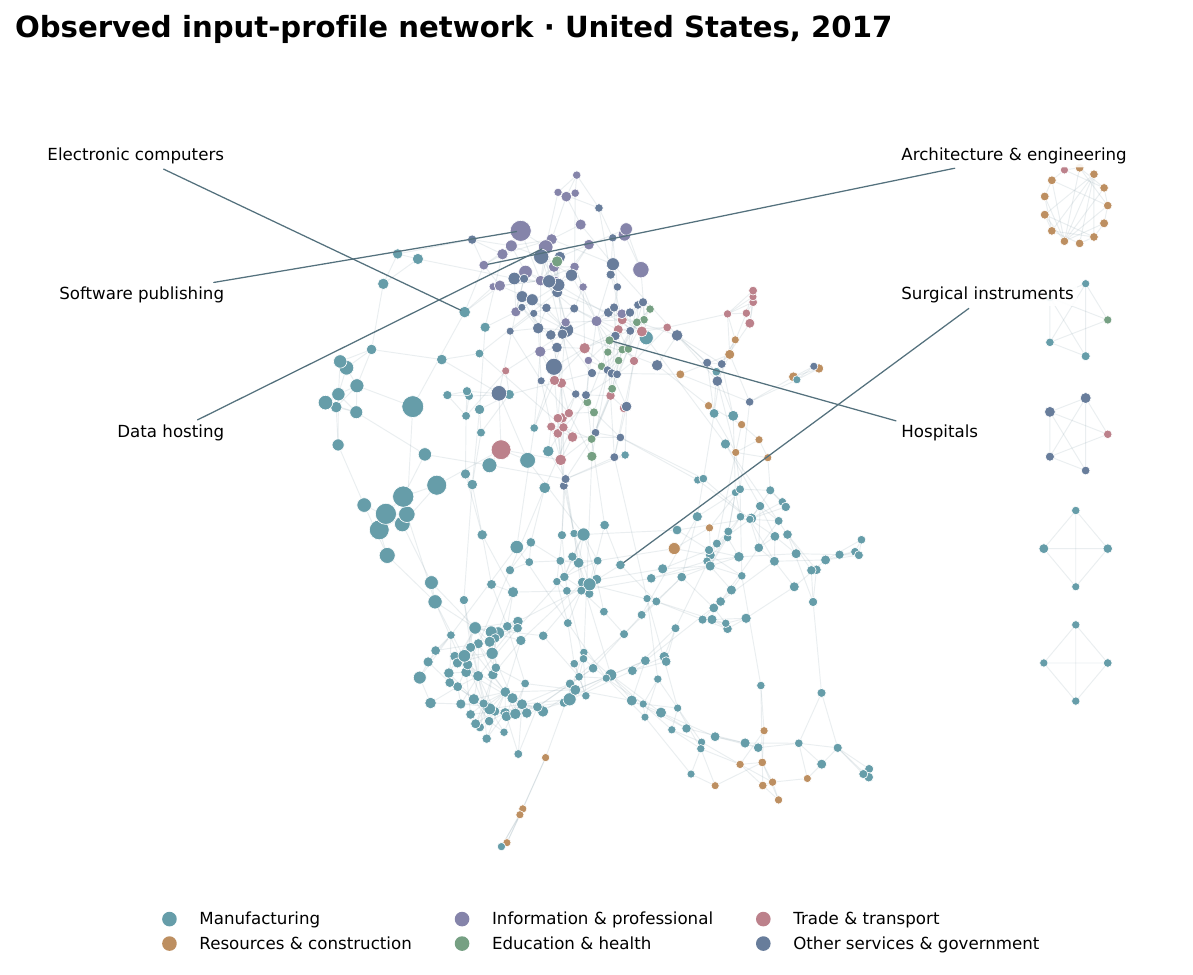}
\caption{Measured input-profile similarity across 400 nonzero BEA columns. Each node connects to its three most similar positive input profiles, symmetrized for visualization; similarity is cosine similarity of $P$ columns. Node area increases with broad ICT spending intensity and colour indicates a broad industry group. Positions are a seeded layout. Edges indicate shared input composition, not observed buyer--supplier links or causal shock transmission.}\label{fig:observednetwork}
\end{figure}

The empirical role of this network is to identify sectors that warrant common-input stress testing and to replace arbitrary input profiles in future calibration. It does not supply the psychological layer of a multiplex network. Estimated perceptions, trust, substitution and provider contracts would be needed to link the physical-input and social layers without treating resemblance as evidence of transmission.

\section{Creative performance, diversity and perceived legitimacy}\label{sec:creativity-evidence}
\subsection{Secondary replication and crossed observations}
We reimplement the processed-data analysis of \citet{doshi2024}, using the public author archive \citep{doshidata}. The downloaded Zenodo archive exactly matches the SHA-256 digest in Dryad's version metadata. It contains 293 analyzed writers assigned to human-only, one-idea and five-idea assistance (95, 100 and 98 writers), and 3,519 retained evaluations from 600 evaluators. We reproduce the source's story linkage and exclusions. This is a secondary analysis of an existing experiment, not a new study.

The original specification regresses evaluator ratings on assistance-condition indicators and clusters by evaluator. Our sensitivity specification also accounts for repeated evaluations of each story through a crossed evaluator/story covariance estimator. Its covariance is independently checked by the inclusion--exclusion cluster-score formula, and intervals use the smaller cluster count minus one (292 degrees of freedom). Four rating contrasts form one Holm-adjusted family. These are extensions of the source's inference, not replacements for its reported analysis.

The one-idea and five-idea novelty effects are 0.207 and 0.311 rating points; usefulness effects are 0.185 and 0.453. Under crossed clustering, five-idea usefulness has a nominal 95\% interval of 0.150--0.756 and Holm-adjusted $p=.014$. Five-idea novelty has an interval of 0.045--0.577 but adjusted $p=.067$. The two one-idea contrasts have adjusted $p=.339$. Thus assistance can improve an evaluated outcome in this experiment, while the strength of the novelty evidence depends on accounting for repeated stories and multiplicity.

\begin{figure}[htbp]\centering\includegraphics[width=\textwidth]{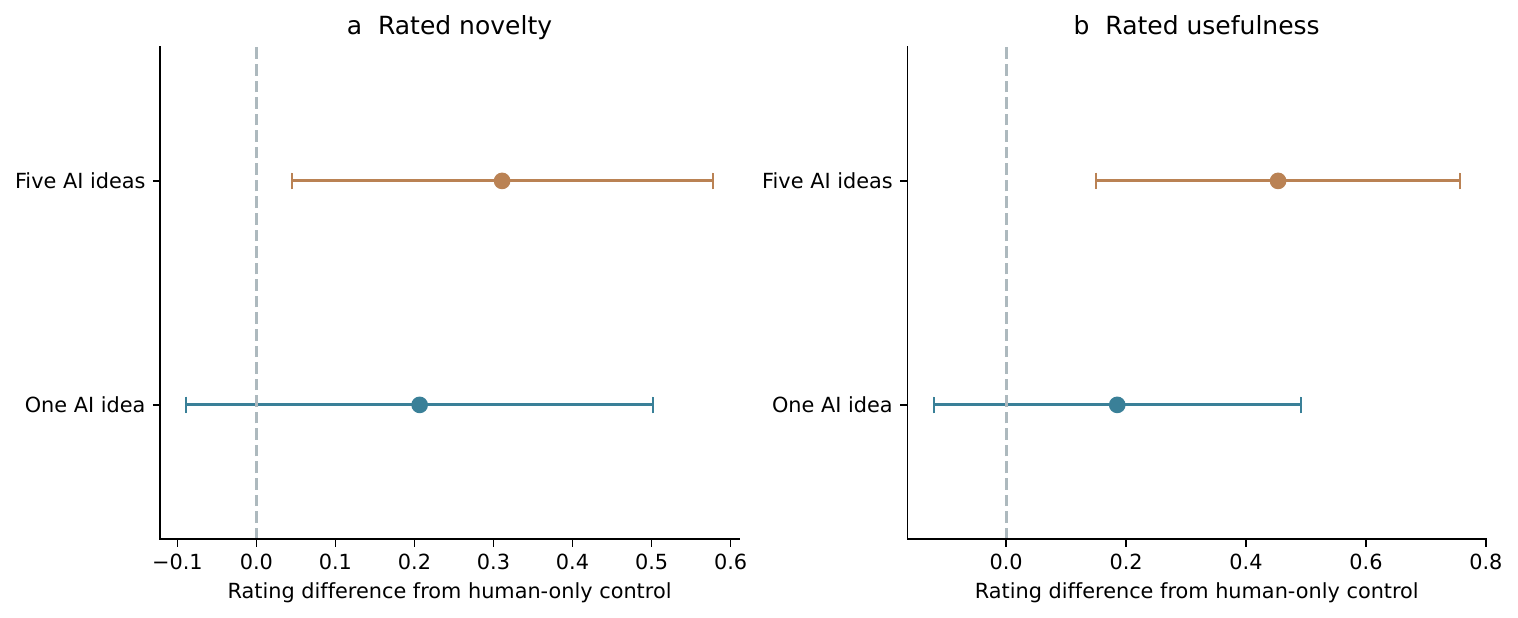}
\caption{Reanalysis of creative-writing evaluations. Points are treatment differences from human-only control; intervals are nominal 95\% intervals using crossed evaluator/story clustering. Of the four contrasts, five-idea usefulness remains significant at 5\% after Holm adjustment. Units are rating points, not percentages.}\label{fig:creativity}
\end{figure}

\subsection{What the diversity data do and do not establish}
Reimplementing the source's robust regression on its supplied semantic-similarity scores gives increases of 0.871 and 0.718 points on the 0--100 cosine scale for the one- and five-idea conditions relative to control. This reproduces the direction of the source's group-similarity result. However, the original code computes similarity to a condition centroid that includes the focal story; the embeddings themselves are not archived. We do not claim to regenerate those embeddings or infer newly independent pairwise observations from the stored centroid scores.

As a transparent representation sensitivity, we construct label-independent TF--IDF unigram/bigram vectors from the 293 archived stories, using English stop-word removal and minimum document frequency two. The resulting vocabulary has 2,989 features. We average cosine similarity over distinct writer pairs within each topic and condition, then weight topics by their pooled sample frequencies. This removes self-pairs and separates lexical resemblance from the source's semantic metric.

Control, one-idea and five-idea means are 0.04525, 0.05090 and 0.05068. Reassigning condition labels within topic for 4,999 seeded permutations gives two-sided $p=.215$ and $.238$ for the two assistance-control contrasts, both Holm-adjusted to .430. The writer, not an individual pair, is the assignment unit; each permutation recomputes the group statistic. The lexical check is therefore inconclusive. It neither confirms a representation-invariant loss of diversity nor refutes the source's semantic measurement. The appropriate claim is that evaluated individual quality and collective similarity are distinct outcomes whose relationship depends on the task and measurement.

\subsection{Perception and the terms of cooperation}
The archive also permits a bounded analysis of perceived legitimacy. After deduplicating the repeated evaluator records, 600 respondents have nine-point responses to ethics and compensation items. Mean scores are 5.825 for the item concerning AI assistance with an idea, 3.273 for the item concerning an entire AI-written story without acknowledgment, and 5.280 for compensating creators whose content underlies AI output. The paired first-minus-second item difference is 2.552 points (descriptive 95\% interval 2.323--2.780).

This item contrast changes both the extent of AI involvement and acknowledgment, so it cannot identify the causal effect of disclosure alone. The respondents are study evaluators, not a representative workforce, and the items do not measure fear of unemployment or clinical distress. They nevertheless connect the partnership model to an observed distinction between acceptable assistance, extensive unacknowledged substitution and compensation. Contract design should therefore measure perceived legitimacy and allocation of gains alongside output; it should not assume that technical performance guarantees acceptance.

\section{A linked numerical check}
The empirical sources motivate measurement choices but do not jointly calibrate the model. We therefore label the linked example explicitly synthetic. Four illustrative sectors share the objective in Eq.~\eqref{eq:mainw}. We impose $H^*_s\geq0.45$ and a loop-radius limit of 0.90. An assumed feedback multiplier $g=0.8+1.3\bar a$ links mean autonomous task share $\bar a$ to the network blocks. Under this law, the loop constraint implies $\bar a\leq0.276174$.

\begin{table}[htbp]\centering\small
\caption{Synthetic linked allocation. Surplus is in normalized units; shares and thresholds are illustrative.}\label{tab:allocation}
\setlength{\tabcolsep}{3pt}
\begin{tabular}{lrrrr}\toprule
Regime & Surplus & Mean $a$ & Min. $H^*$ & Radius\\\midrule
Private &1.03656&.55421&.31138&1.54886\\
Social &1.25057&.32428&.42275&.99975\\
Constrained &1.24175&.27617&.45000&.90000\\\bottomrule
\end{tabular}
\end{table}

The constrained allocation satisfies both targets and reduces surplus by 0.00882 relative to the unconstrained social optimum (Table~\ref{tab:allocation}). A separate projected-gradient calculation reproduces the unconstrained social solution within $9.6\times10^{-8}$ in Euclidean norm; a linear-programming oracle bounds the constrained first-order gap below $10^{-6}$. These are optimization checks, not estimates of a policy's real cost.

A 20,000-draw sensitivity exercise independently perturbs nonzero feedback entries by uniform factors in $[0.8,1.2]$. The fifth, median and ninety-fifth percentiles of critical gain are 1.15384, 1.22498 and 1.30478. At gain 1.2, 29.16\% of draws cross the instability boundary. This is sensitivity to a declared perturbation distribution, not a failure probability for an observed economy. If feedback is independent of automation, the network constraint in the linked example becomes slack; if automation reduces feedback, the direction of the restriction can change. The appendices include the full threshold distributions, provider geometries and phase-plane plots.

\section{Network topology, protection and shock propagation}
\subsection{Controlled design}
We extend the four-sector illustration with a reproducible topology experiment. Three ensembles contain 40 independent realizations each: uniform random graphs, rewired ring networks and preferential-attachment networks. The latter two mechanisms follow the structural ideas of \citet{watts1998} and \citet{barabasi1999}. Every realization has 120 nodes and exactly 351 undirected edges. Rewired rings start with six neighbours and rewiring probability 0.12; nine randomly selected edges are then removed to match density. Preferential attachment adds three edges per new node. Random graphs sample 351 edges uniformly. These are synthetic mechanism comparisons, not fitted representations of industries.

Let $G$ be the adjacency matrix and $W=G/5.85$, where 5.85 is the common mean degree. We simulate
\begin{equation}
\dot x=(-I+gW)x,\qquad x(0)=e_{i^*},
\end{equation}
with $i^*$ the highest-degree node in the baseline realization. Recovery rates are one in dimensionless time. Since $W$ is symmetric and nonnegative, the largest eigenvalue determines stability: $g_c=1/\lambda_{\max}(W)$. Unlike normalizing every graph by its spectral radius, mean-degree normalization preserves the topology-induced threshold differences being tested. The unit hub shock is a specified stress scenario, not a randomly sampled real outage.

Three paired policies are applied to each realization: baseline, protection of 12 randomly selected nodes, and protection of the 12 highest-degree nodes. Protection halves every incident coupling; an edge joining two protected nodes is quartered. Equal node budgets do not imply equal economic cost because hubs have more incident edges. Thus the experiment compares mechanisms under a node-count budget, not cost effectiveness under an edge-weight budget. The same shock is retained across policies. Protection changes transmission, not the initiating shock or recovery rate.

At $g=0.65$, we evaluate trajectories on 101 equally spaced times from zero to 20 and integrate total distress by the trapezoidal rule. Spectral propagation is checked against a separate matrix exponential at the terminal time for all 360 network-policy combinations. Nonnegativity is verified to numerical tolerance. Seed 20261208, individual results and plotting code are archived. Ensemble quantiles describe graph-generation variability, not population confidence intervals.

\begin{figure*}[t]\centering\includegraphics[width=\textwidth]{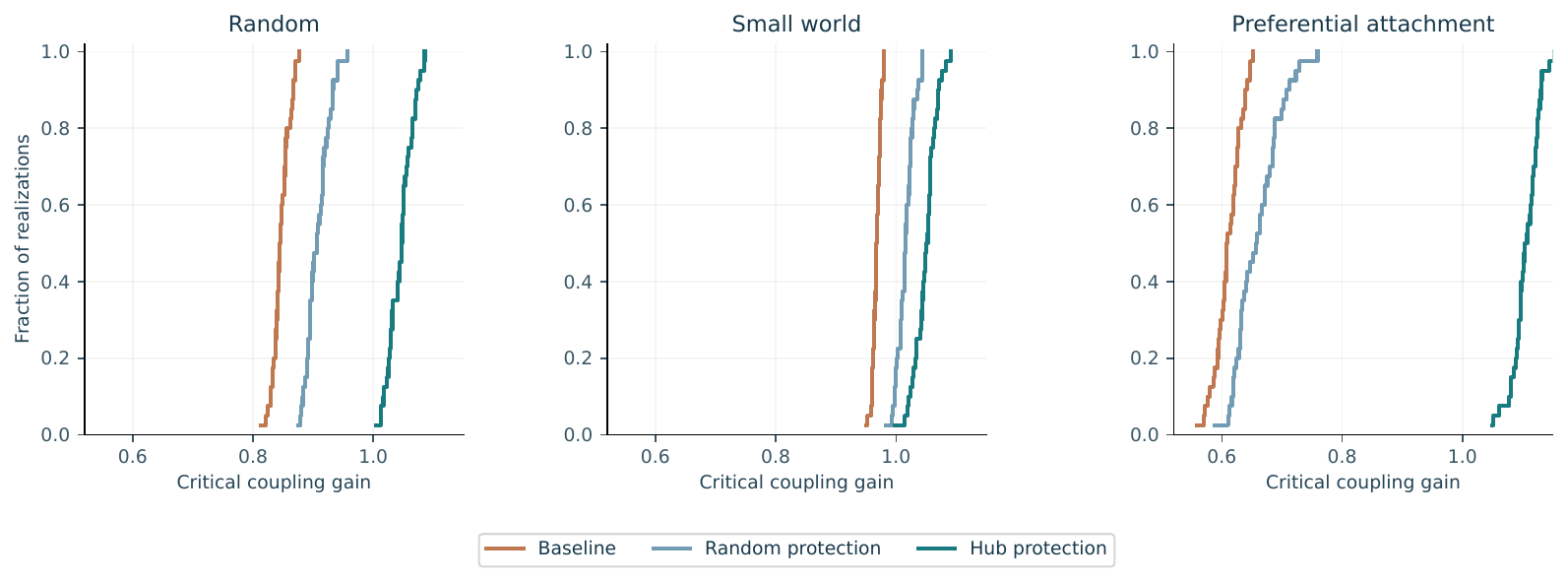}
\caption{Original three-ensemble comparison, redesigned on common horizontal scales. Steps show empirical cumulative distributions of critical gain across 40 graphs per topology and three paired policies; rightward shifts indicate larger linear stability margins. Network geometry and the additional structures are shown separately in Figure~\ref{fig:atlas}.}\label{fig:topologies}
\end{figure*}

\subsection{Topology changes the admissible coupling}
Median baseline critical gains are 0.84515 for random networks, 0.96727 for rewired rings and 0.60860 for preferential attachment. With identical node count, edge count and average interaction strength, concentrated connections can therefore permit instability at lower gain. The selected gain 0.65 lies above the median preferential-attachment threshold but below the other two medians; resulting trajectories must be read in that context rather than as a universal ranking at all gains.

Hub protection raises median critical gains to 1.04747, 1.05108 and 1.10526 for random, small-world and preferential-attachment networks, respectively. Corresponding random-protection medians are 0.90658, 1.01613 and 0.65772. Targeting structurally influential nodes has a particularly large effect in the preferential-attachment ensemble. This comparison is conditional on complete topology knowledge, symmetric positive coupling and the specified intervention rule. Degree is not necessarily the best target in directed, signed or weighted empirical systems.

\begin{figure*}[t]\centering\includegraphics[width=.87\textwidth]{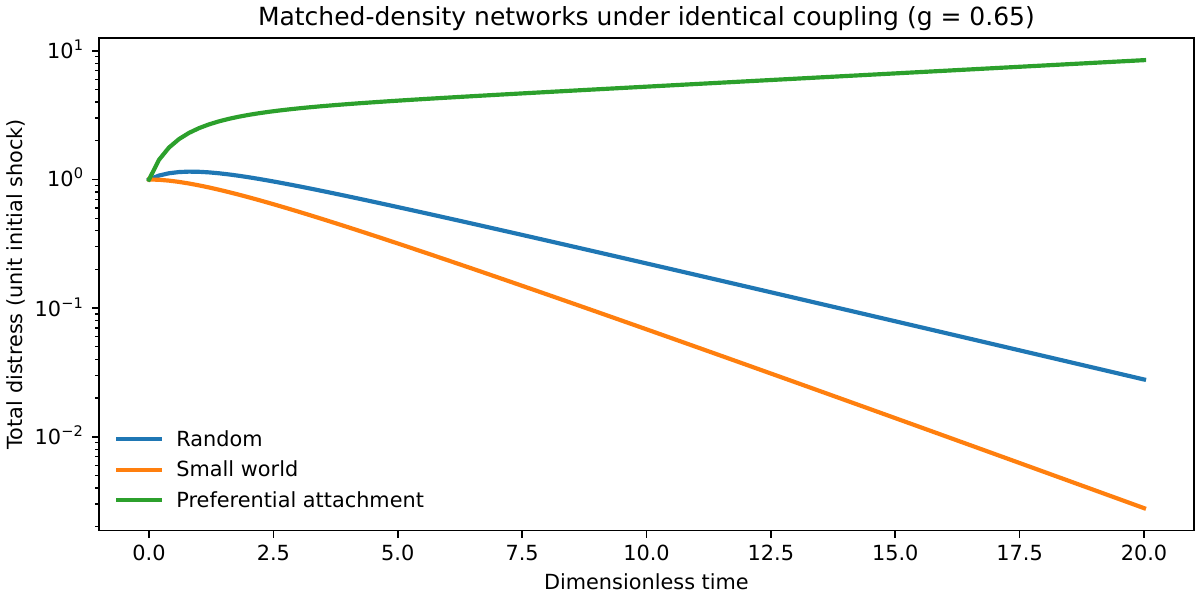}
\caption{Baseline shock trajectories for the same three displayed realizations. Total distress is shown on a logarithmic axis. These are illustrative seeded trajectories, not ensemble means. Identical recovery and coupling expose differences caused by network structure; linear growth beyond small deviations is not a forecast of physical losses.}\label{fig:transient}
\end{figure*}

Median finite-horizon distress integrals under baseline, random protection and hub protection are respectively 7.160, 5.584 and 2.543 for random networks; 3.729, 3.273 and 2.041 for small-world networks; and 132.561, 52.534 and 4.830 for preferential attachment. These are dimensionless stress integrals, not welfare losses. The large preferential-attachment response reflects the chosen gain's location relative to its stability boundary. An unstable linear trajectory cannot establish the size of a nonlinear cascade after saturation, adaptation or capacity limits intervene.

\subsection{Implications for measured networks}
The practical parallel is to audit transmission pathways before treating redundancy as resilience. Equal connection counts need not yield equal shock amplification. A real study would estimate direction, strength, recovery and upstream overlap, then compare targeted protection with cost-matched alternatives. Random-node and hub-triggered shocks should both be evaluated; our hub stress scenario is intentionally demanding. Here the absence of directed links, time-varying behaviour and empirically estimated protection costs limits policy interpretation. The study establishes a controlled structural mechanism and reproducible numerical evidence, not a calibrated prediction for an economy.

\subsection{Beyond growth and rewiring: mesoscale organization}
A second, independently seeded experiment extends the comparison to six ensembles, with 40 realizations each and the same 120 nodes, 351 edges and mean-degree normalization. Besides random, small-world and preferential-attachment graphs, we construct modular, core--periphery and spatial graphs. These represent distinct mechanisms: clustering into communities, concentration around a dense core, and distance-dependent connection. Core--periphery organization need not arise from preferential growth \citep{borgatti2000}.

The additional graphs sample exactly 351 distinct unordered node pairs without replacement using fixed positive sampling weights. Modular graphs have four prescribed groups of 30 nodes, with within-group weight 12 and between-group weight 1. Core--periphery graphs have 20 core nodes and pair weights 12 (core--core), 4 (core--periphery) and 0.35 (periphery--periphery). Spatial graphs place nodes uniformly in a unit square and weight pairs by $\exp(-d_{ij}/0.12)$. Weights guide sequential sampling; they are not marginal edge-inclusion probabilities. The first three ensembles retain the previous construction with a new random stream. This is a structural stress test, not a fitted block model or empirical geography.

\begin{figure*}[t]\centering\includegraphics[width=\textwidth]{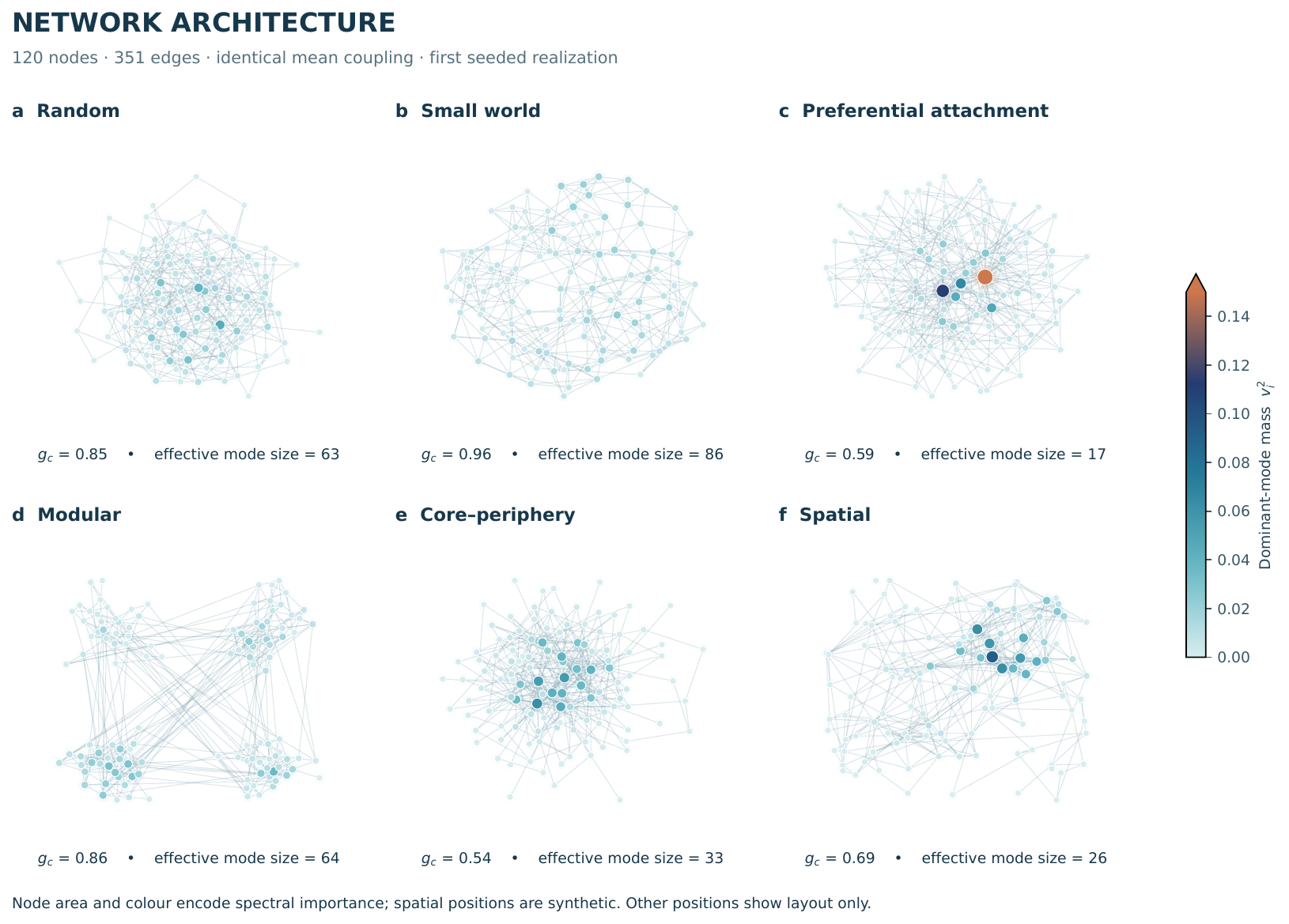}
\caption{Network architecture atlas: first seeded realization of six matched-density ensembles. Colour and node area increase with dominant-mode mass $v_i^2$; pale nodes contribute less to the leading instability mode. A shared colour scale permits comparison. Modular positions separate the prescribed groups; spatial positions are the simulated coordinates; other layouts are visualization coordinates. Displayed thresholds and effective mode sizes refer to these individual examples, not ensemble medians. All nodes and edges are retained.}\label{fig:atlas}
\end{figure*}

\subsection{Localization and the mathematics of protection}
For symmetric $W$, normalize the leading eigenvector by $v^\top v=1$. Its participation number
\begin{equation}
N_{\mathrm{eff}}=\frac{1}{\sum_i v_i^4},\qquad 1\leq N_{\mathrm{eff}}\leq n,
\end{equation}
measures the number of nodes effectively carrying the dominant mode. A low value indicates concentration, not necessarily a smaller stability threshold: the eigenvalue sets the threshold, whereas the eigenvector describes its distribution.

To formalize local intervention leverage, attenuate node $i$ through $W(\epsilon)=D(\epsilon)WD(\epsilon)$, where $D(\epsilon)=I-\epsilon e_i e_i^\top$. For a simple leading eigenvalue, differentiating its Rayleigh quotient gives
\begin{align}
\lambda'_i(0)&=v^\top W'(0)v=-2\lambda v_i^2,\\
\left.\frac{d\log g_c}{d\epsilon}\right|_0&=2v_i^2.
\end{align}
This is a specialization of eigenvalue-based dynamical importance \citep{restrepo2006}. It follows because $Wv=\lambda v$ and the eigenvector derivative cancels under unit normalization. The largest $v_i^2$ therefore offers the largest first-order threshold improvement per equal infinitesimal attenuation. With repeated largest eigenvalues the derivative requires analysis within the eigenspace; a single-vector ranking is insufficient.

For all 240 generated graphs, forward differences at $\epsilon=10^{-6}$ for the highest-degree node agree with the analytical derivative within $3.6\times10^{-7}$. This verifies the implementation for the sampled cases; the identity itself follows from the argument above. Spectral ranking is computed once on the baseline graph. It need not optimize a finite intervention on twelve nodes, because attenuating one region changes the remaining eigenvector and the marginal value of other interventions.

\begin{figure*}[t]\centering\includegraphics[width=\textwidth]{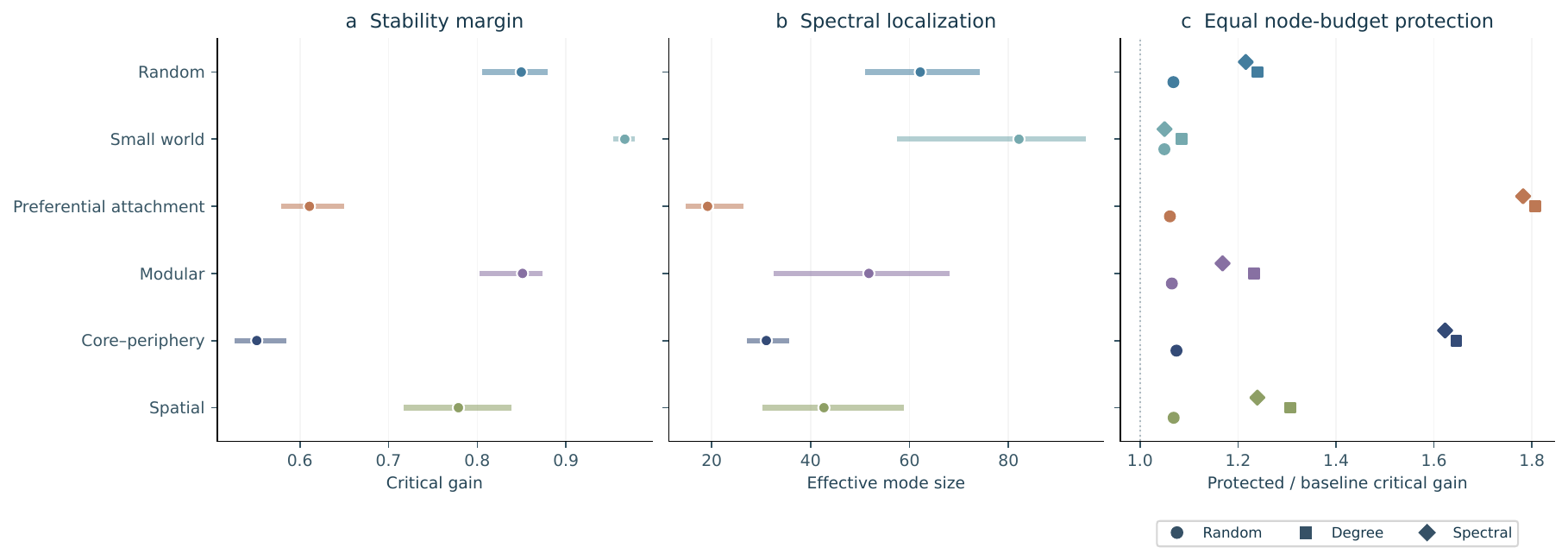}
\caption{Distinct dimensions of structural resilience. (a,b) Dots are medians and segments span the fifth to ninety-fifth percentiles across 40 generated graphs per ensemble; these are simulation quantiles, not sampling confidence intervals. (c) Median paired ratios of protected to baseline critical gain for random, degree-based and baseline spectral selection of twelve nodes. The larger intervention need not preserve the ordering implied by infinitesimal derivatives.}\label{fig:spectralcompare}
\end{figure*}

Median critical gains are 0.850, 0.966, 0.611, 0.851, 0.551 and 0.779 for random, small-world, preferential-attachment, modular, core--periphery and spatial ensembles. Their respective median participation numbers are 62.2, 82.1, 19.2, 51.8, 31.0 and 42.7. Thus core--periphery networks have a lower median threshold than preferential-attachment networks, while the latter have the more localized leading mode. Community structure also changes localization without a comparable change in median threshold relative to random graphs. These comparisons depend on the chosen generators and parameter values, not just the topology labels.

Finite degree-targeted protection raises the median paired critical-gain ratio to 1.806 in preferential-attachment graphs and 1.645 in core--periphery graphs, compared with 1.781 and 1.623 for baseline spectral targeting. Across all six ensembles, median degree-targeted ratios exceed the corresponding baseline spectral ratios. This does not contradict the derivative: the intervention is large, simultaneous and nonadaptive. Neither rule is asserted to be globally optimal, and equal protected-node counts are not equal costs.

\subsection{Shock burden at equal stability margin}
Comparing all networks at one absolute gain confounds topology with proximity to instability. We therefore also set $g=0.8/\lambda_{\max}(W)$ separately for each graph, giving every system the same dominant decay rate $-0.2$. For a unit shock at node $j$, the infinite-horizon cumulative state is exactly
\begin{equation}
\int_0^\infty x(t)\,dt=(I-gW)^{-1}e_j.
\end{equation}
This follows by integrating the stable matrix exponential. Multiplying by $\one^\top$ yields total cumulative distress. The linear-solve residual is below $10^{-10}$ for every realization.

With a highest-degree-node shock, median total integrals are 8.412, 6.522, 13.523, 8.396, 10.021 and 8.664 in the same ensemble order. Unequal burden therefore persists even after matching the dominant decay rate: shock alignment and the remaining spectral structure matter. These values use a different gain convention and an infinite horizon; they must not be compared numerically with the earlier finite-horizon fixed-gain integrals as if they were the same estimand.

The generators do not enforce connectivity. Median component counts are four for core--periphery graphs and two for spatial graphs, and one for the other ensembles; isolated nodes are retained in the comparison. Conditioning on connected graphs, matching intervention costs and varying block strength would answer additional questions. The present results isolate plausible structural mechanisms and do not establish that an observed economic network belongs to one ensemble or inherits its median response.

\section{Integrated numerical checks and robustness}\label{sec:results}
All experiments in this section are deterministic synthetic checks or exact probability calculations. They use no real financial, worker, firm or sector data. Sector names are illustrative labels rather than fitted industry characteristics. The scripts, raw arrays, parameter definitions and machine-readable summary are included in the project. The goal is to verify algebraic predictions and construct counterexamples, not to establish empirical causal effects. Numerical checks complement analytical proofs but cannot replace them. Figures are generated programmatically from the actual calculations.

\subsection{Actionable results under explicit assumptions}
The calculations support a decision procedure rather than a universal deployment target. First, measure task-level private returns and independent capability after assistance; a positive private automation return alone does not establish a positive social return. Second, select an admissible task allocation by maximizing measured welfare subject to a predeclared minimum independent-capability floor and a network loop-gain limit. In the illustrative linked case the feasible mean autonomous share is 0.27617, compared with 0.32428 at the unconstrained social optimum; the welfare cost of the extra constraints is 0.00882 normalized units. Third, report the full outage-loss distribution and fallback capacity because identical marginal provider failure rates can produce very different severe-loss tails. These numerical values are model checks, not policy targets. A real deployment decision requires estimated parameters, uncertainty intervals and validation on held-out tasks and dates.

\subsection{Network robustness under uncertain coupling}
\begin{figure}[htbp]\centering\includegraphics[width=\textwidth]{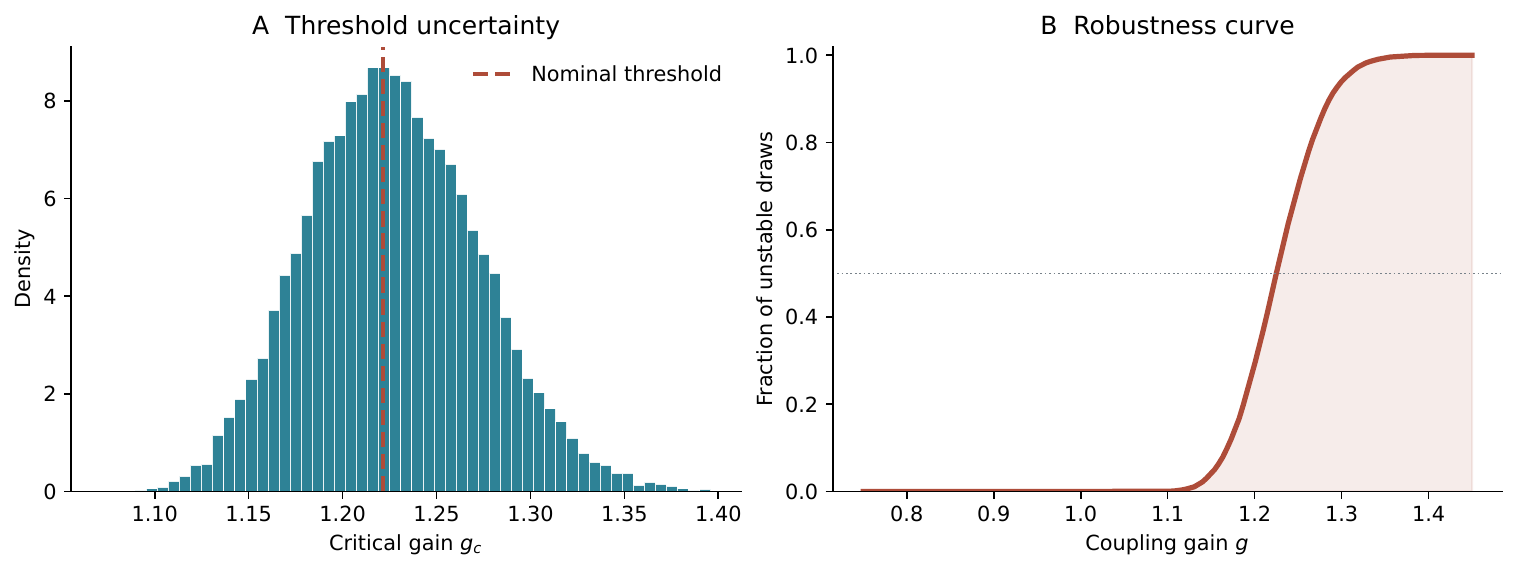}\caption{Synthetic network sensitivity analysis. (A) Distribution of the critical gain under independently perturbed feedback entries; dashed line is the nominal threshold. (B) Share of draws with linear loop radius at least one. The geometry, range and random seed are fixed in \texttt{code/network\_ensemble.py}.}\label{fig:networkensemble}\end{figure}

The nominal four-sector threshold assumes exact matrix entries. To test sensitivity, we independently multiply every nonzero entry of the two feedback blocks by a uniform factor in $[0.8,1.2]$, using 20,000 seeded draws. This is a declared perturbation range, not a fitted parameter distribution. Recomputing the Perron radius for each draw gives fifth, median and ninety-fifth percentiles of the critical gain of 1.15384, 1.22498 and 1.30478. At gain $g=1.2$, 29.16\% of draws cross the linear instability boundary; at $g=1.3$, 94.02\% do. The probability is conditional on the chosen perturbation law and must not be interpreted as a real-world failure probability. Figure~\ref{fig:networkensemble} makes the resulting threshold uncertainty visible. The practical implication is to estimate a confidence or identification region for feedback entries and require a safety margin, rather than govern to a single point estimate of the spectral radius.

\subsection{Experiment 9: linking allocation, human capability and network resilience}
The preceding examples use separate reductions. To test an explicit linkage, retain the four-sector objective and learning parameters of Experiments 2 and 3, and posit a conditional feedback multiplier $g(z)=g_0+\zeta\bar a$, where $\bar a=\sum_s a_s/4$, $g_0=0.8$, $\zeta=1.3$. This assumption encodes increasing net distress feedback with delegation. It is not an estimated relationship and can be reversed or weakened if autonomous production improves security. Impose a robustness requirement $\rho(L_f)\leq0.9$ and the sector-specific capability floor $H_s^*\geq0.45$. The spectral condition is equivalent to
\begin{equation}\bar a\leq\frac{\sqrt{0.9/0.66997057}-0.8}{1.3}=0.276174.\end{equation}
The learning constraints are the linear inequalities in Eq.~\eqref{eq:skillviability}. Thus the linked allocation remains a strictly concave program on a convex polytope and Theorem~\ref{thm:allocation} applies. The feasible human-only point verifies nonemptiness for this example. We solve the constrained welfare maximization and compare it with both previous allocations. As independent checks, the projected-gradient iteration of Theorem~\ref{thm:convergence} reproduces the unconstrained-by-policy social allocation to within $9.6\times10^{-8}$ in Euclidean norm, and a linear-programming oracle verifies the linked first-order gap below $10^{-6}$.
\begin{table}[htbp]\centering\small\caption{Linked synthetic experiment. The target minimum skill is 0.45 and maximum loop radius is 0.90.}\label{tab:linked}\begin{tabular}{lrrrr}\toprule Regime & Surplus & Mean $a$ & Min. $H^*$ & $\rho(L_f)$\\\midrule Private & 1.03656 & 0.55421 & 0.31138 & 1.54886\\ Social & 1.25057 & 0.32428 & 0.42275 & 0.99975\\ Constrained & 1.24175 & 0.27617 & 0.45000 & 0.90000\\\bottomrule\end{tabular}\end{table}
The constrained solution meets both targets, sacrificing $0.00882$ normalized surplus relative to the unconstrained social maximum, while exceeding private-allocation social surplus by $0.20519$. This quantifies a conditional efficiency--resilience trade-off rather than assuming that governance is costless. If $\zeta=0$, the loop radius is fixed at approximately $0.429$, and the spectral restriction is slack at every allocation. If the feedback decreases with automation, the restriction may instead favour autonomy. These counterfactuals emphasize the need to estimate the coupling. The linked experiment does not solve the full stock-flow economy or prove global stability of its dynamic feedbacks.
\begin{figure}[htbp]\centering\includegraphics[width=\textwidth]{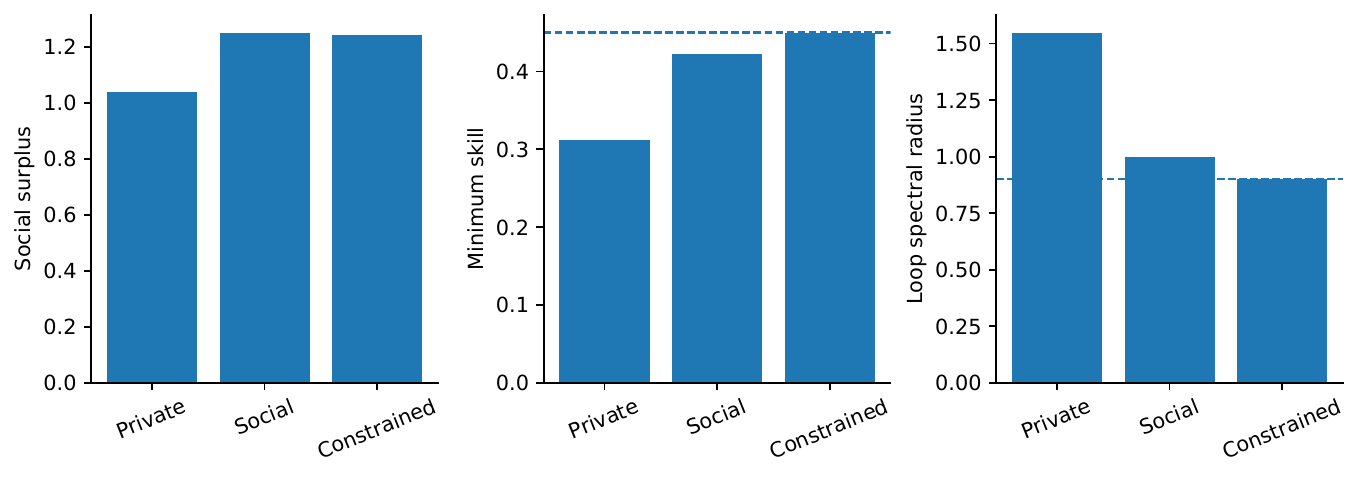}\caption{Joint synthetic allocation under capability and spectral constraints. Dashed lines are hypothetical policy targets. The small surplus reduction relative to the unconstrained social optimum is conditional on the chosen costs and feedback law.}\label{fig:linked}\end{figure}

\subsection{Interpretation of the numerical evidence}
The experiments establish internal consistency of distinct conditional mechanisms. They do not estimate an integrated economy or establish that a specific joint policy is optimal. The empirical central result would require estimating the state-dependence of $b,d,R$, the causal capability dynamics, and the cross-layer feedback blocks. Crucially, the examples include parameter regimes in which full automation or fully general investment is optimal, and thresholds at which common-provider structures are not uniformly worse. These counterexamples are necessary to keep the theory falsifiable. The next stage should test parameter uncertainty and out-of-sample predictions rather than using these synthetic coefficients as priors with unjustified precision.

\section{Empirical verification with observed task-use data}\label{sec:empirical}
\subsection{Scope and reproducible design}
We conduct an exploratory secondary analysis of the official Anthropic Economic Index aggregates released in February and March 2025 \citep{handa2025,anthropicmarch2025}. These historical releases provide task shares, O*NET occupation mappings and interaction classifications, permitting direct checks of task concentration and heterogeneous interaction modes. They are selected because their aggregate schemas and replication notebook are available together. They are not a representative sample of workers or firms, and are not presented as current adoption estimates. The public files contain no untreated comparison group or individual outcomes. Accordingly, the analysis tests the empirical relevance of heterogeneous task allocation; it does not identify the welfare, capability-retention or systemic-risk parameters of our model.

All inputs are archived at a pinned repository revision with SHA-256 checksums. The analysis plan was recorded before inspecting task-level results in this session, but was not preregistered. A separate implementation using standard-library arithmetic verifies 49 numerical and mass-conservation identities. Sampling confidence intervals are not inferred from published aggregate percentages: conversation-level records, inclusion probabilities and the covariance of classification estimates are unavailable. Appendix~\ref{sec:empirical-audit} gives the denominators, sensitivity analysis and complete occupation results.

\subsection{Concentrated use and persistent coexistence of interaction modes}
After removing the non-task label \texttt{none} and renormalizing, the February and March files contain 3,513 and 3,364 observed substantive task labels, respectively. The top 100 account for 50.53\% and 54.80\% of task-use weight. The inverse-Herfindahl effective task count is 137.74 and 98.10, substantially below the number of observed labels. Thus a broad taxonomy coexists with concentrated use in these samples. A practical implication is to report both breadth and workload concentration when selecting tasks for evaluation; rare high-consequence tasks still require separate safety coverage.

\begin{figure}[htbp]\centering\includegraphics[width=\textwidth]{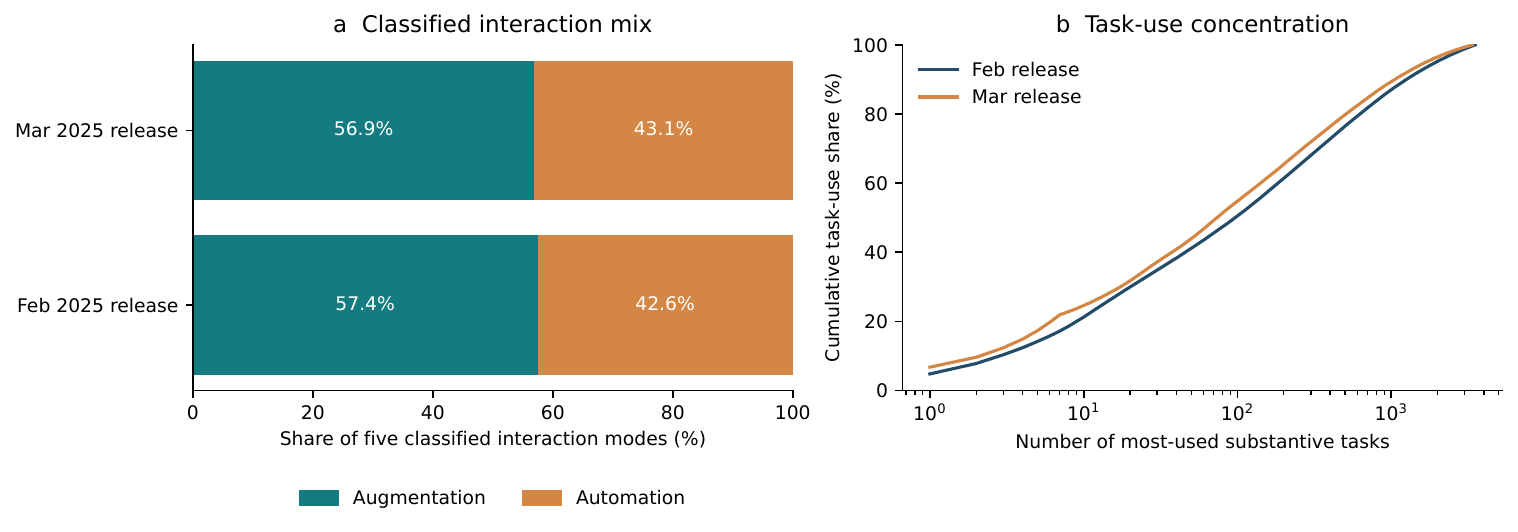}\caption{Observed aggregate task-use patterns in two historical Claude.ai releases. (a) Augmentation and automation shares conditional on five classified modes; excluded mass differs by release. (b) Cumulative use over substantive task labels, excluding \texttt{none}. Each curve is ranked separately. These are provider-specific descriptive statistics.}\label{fig:empirical-patterns}\end{figure}

Among the five classified interaction modes, augmentation accounts for 57.45\% and 56.94\%, with automation accounting for the remainder (Figure~\ref{fig:empirical-patterns}). These are interaction categories used by the source, not observed shares of human-only, hybrid and autonomous production in the allocation model. In particular, a learning-labelled conversation does not demonstrate retained skill, and an automation-labelled conversation does not demonstrate worker displacement. The similar aggregate mix also masks redistribution of task use: 74 of the top 100 tasks recur across releases, the Spearman rank correlation on 2,780 common substantive tasks is 0.747, and total variation on their renormalized common support is 0.269. Model, user-composition and classification changes prevent attributing these differences to a causal technological effect.

\subsection{Occupational heterogeneity and classification sensitivity}
\begin{figure}[htbp]\centering\includegraphics[width=\textwidth]{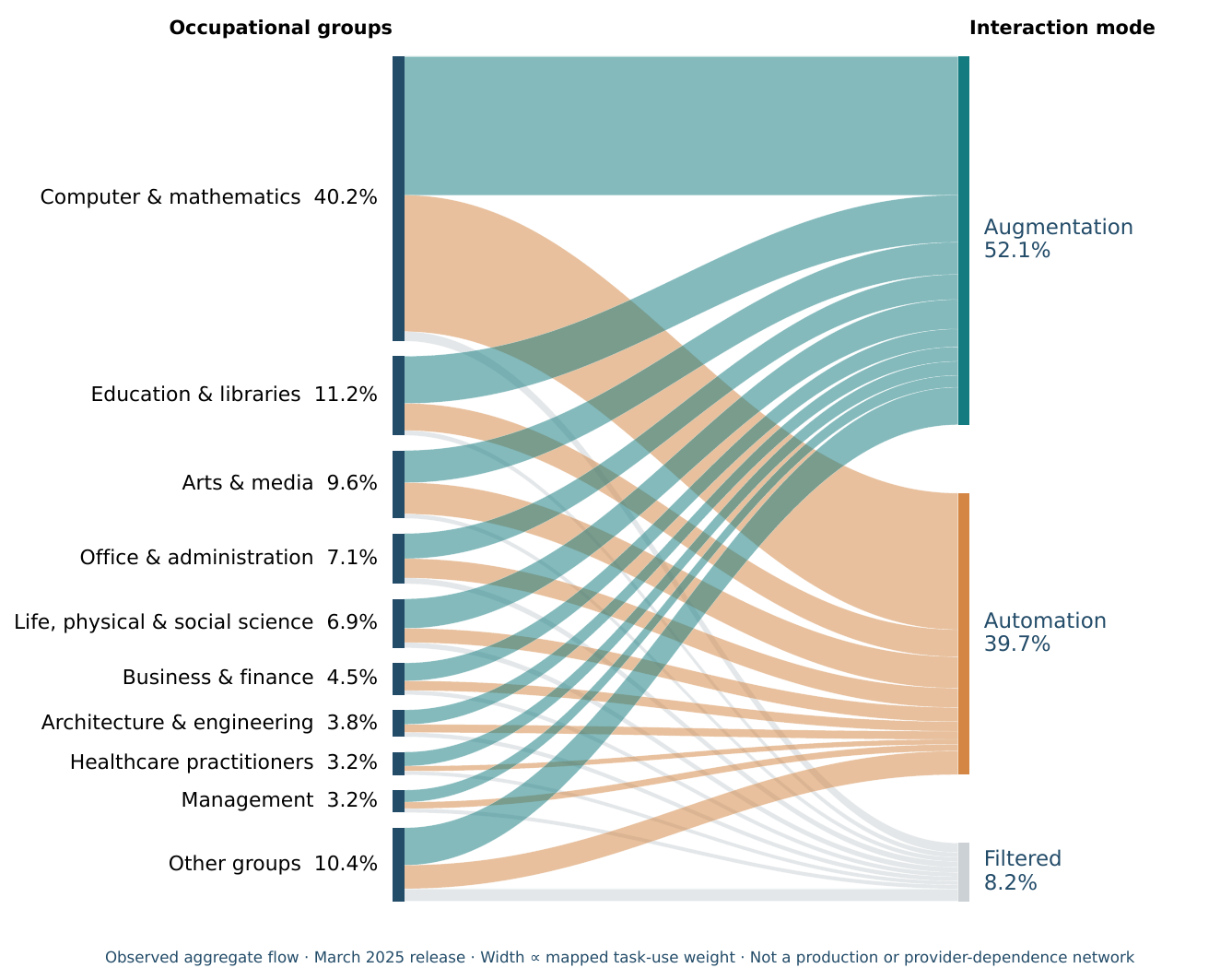}\caption{Observed occupation--interaction flow derived from the March 2025 aggregate files. Ribbon width is proportional to mapped task-use weight; categories below 3\% are pooled as ``Other.'' Filtered classifications remain visible. This task-conditioned aggregation has a different denominator from the release-wide shares in Figure~\ref{fig:empirical-patterns}. The flow reveals where evaluation coverage is concentrated, not causal economic transmission.}\label{fig:empirical-flow}\end{figure}

We distribute each task's use weight equally across its distinct O*NET occupations and then aggregate to major groups. In March, 98.22\% of task-use weight maps to an occupation. Computer and mathematical tasks account for 40.24\% of mapped weight, compared with 11.16\% for education and library tasks. Figure~\ref{fig:empirical-flow} shows the resulting measured bipartite flow; it is not a calibrated production or provider-dependence network.

For the 17 major groups contributing at least 0.5\% of mapped use, the augmentation share among classified interactions ranges from 44.60\% to 73.14\%. Assigning every filtered observation to either automation or augmentation gives identification ranges rather than sampling intervals. Ten groups retain an augmentation majority even under the first assignment, but computer and mathematical tasks span 48.80--52.11\%, and arts/media/design tasks span 47.46--53.79\%. These near-balanced cases should not be described as robustly augmentation-dominant. Equal splitting across major groups instead of occupations changes no category's conditional augmentation share by more than 0.031 percentage points, indicating little sensitivity to that specific mapping choice. The wider uncertainty from classifier errors and user selection remains unquantified.

\subsection{What these results establish}
The verified empirical claim is that both interaction modes occur at substantial scale in this provider sample, while task use and classification balance vary across occupational groups. That finding supports modelling task-specific deployment choices and reporting classification sensitivity. It does not prove that hybrid work improves welfare or preserves independent capability. The strongest warranted actions are measurement actions: evaluate common tasks intensively, retain occupation-specific mode breakdowns, expose filtered mass, and measure delayed unaided performance and service-loss outcomes before calibrating deployment constraints. Table~\ref{tab:empirical-identification} separates these completed checks from the remaining identification requirements. An additional national productivity summary is retained in the appendix as context only.

\section{Implementation and verification protocol}
\subsection{Notation and unit discipline}
\begin{longtable}{p{.19\textwidth}p{.45\textwidth}p{.27\textwidth}}
\toprule Symbol & Meaning & Units or admissible domain\\\midrule\endhead
$m,h,a$ & Human-only, hybrid and autonomous task shares & $[0,1]$, sum to 1\\
$z$ & Stacked hybrid and autonomous allocation & $\mathcal Z\subset\R^{2n}$\\
$b,d$ & Private marginal return and net social externality & Normalized surplus per share\\
$C,R,M$ & Private curvature, risk curvature, total curvature & Symmetric matrices\\
$E,\Sigma$ & Mode exposure and factor-loss covariance & Compatible normalized units\\
$H,\eta,\kappa,\delta_H,\mu$ & Independent capability and learning parameters & $H\in[0,1]$, rates per time except $\kappa$\\
$K^j,I,\theta$ & AI capital, investment and allocation & Real capital, flow per time, shares\\
$Y,L,C$ & Output, labour hours and consumption & Real output, hours, real expenditure per period\\
$B$ & Input--output technical coefficient matrix & Input currency/output currency\\
$e,f$ & Economic and insecurity deviations & Normalized signed states\\
$A,B_f,C_f,D_f$ & Recovery and feedback blocks & Inverse time with scaled states\\
$L_f,J$ & Loop operator and dynamical Jacobian & Dimensionless, inverse time\\
$x,r_G,r_D$ & Domain investment share and portfolio returns & Share, return per unit invested\\
$V^{obs},V^*,B_{i,t}$ & Observed value, model value, residual & Real monetary stock\\
$\beta$ & Discount factor (horizon-specific) & $[0,1)$\\\bottomrule
\end{longtable}
The symbol $C$ is used as curvature in the reduced allocation and as consumption only in the accounting illustration; the context distinguishes the two. Likewise $B$ denotes input--output coefficients, while $B_{i,t}$ denotes valuation residual. These quantities should be given separate variable names in any combined implementation.

\subsection{Algorithm for a state-conditioned allocator}
For each time period, begin with a feasible $z_t$, updated capital and capability stocks, measured dependency matrices, and ex ante return estimates. Construct the symmetric curvature and check its eigenvalues; if the positive-definiteness assumption fails, do not use Theorem~\ref{thm:convergence} without modifying the optimization method. Assemble the simplex and any skill-floor half-spaces and verify feasibility with a linear program. Compute the allocation with the following iteration:
\begin{enumerate}
\item Evaluate the gradient $g-Mz_t$. Choose $\alpha$ strictly between zero and $2/\lambda_{\max}(M)$.
\item Project onto the common feasible set. For a single two-share simplex, first project negative coordinates to zero; if their sum exceeds one, project onto the line $h+a=1$ with nonnegative endpoints. For additional constraints solve the Euclidean projection quadratic program.
\item Repeat until the norm of the projected-gradient mapping $\|z-\Proj_{\mathcal X}(z+\alpha\nabla W(z))\|/\alpha$ is below a pre-specified tolerance. Check primal feasibility and the variational inequality independently.
\item Check local stability of the estimated coupled system and provider-level stress outcomes. If constraints fail, adjust deployment, fallback or governance instruments and resolve; do not merely shrink all automation shares without examining the cause.
\item Update observed outcome, human skill, infrastructure and capital stocks. Re-estimate only according to the pre-specified learning protocol. Record every parameter revision and out-of-sample prediction.
\end{enumerate}
For changing states, convergence of the static solver is not a proof of convergence of the outer closed loop. If the optimizer moves by at most $\Delta$ per step and the conditional update has a uniform contraction factor $q<1$ on an unchanged feasible set, the tracking error obeys $\|z_{t+1}-z^w_{t+1}\|\leq q\|z_t-z_t^w\|+\Delta$. Iteration gives $q^t\|z_0-z_0^w\|+\Delta(1-q^t)/(1-q)$. This simple bound motivates separating deployment update speed from slowly moving human and capital states. Changing constraints or stochastic shocks require additional analysis.

\subsection{Reproducibility checklist}
Run the Python program from any working directory; paths resolve relative to the project. The outputs are deterministic, subject to small floating-point/solver differences. Numerical checks include exact scalar identities, simplex feasibility and directional optimality, positive curvature, the spectral crossing at $g_c$, exact equality of marginal expected failure counts, and coalition efficiency/core constraints. The proof and numerical figures are programmatically produced vector graphics; the two conceptual diagrams are AI-generated raster images reviewed for legibility. The additional script \texttt{code/proof\_figures.py} regenerates the proof-linked diagrams and numerical checks. The synthetic scripts use no external network requests; \texttt{code/empirical\_fred.py} retrieves the public FRED series and archives its CSV. The logistic experiment reports a finite-time exponent with explicitly stated burn-in; parameter windows and exceptional initial conditions mean it is not a universal numerical proof of chaos.

Future extensions should implement a parameter grid including $d<0$, $R=0$, high and low learning efficacy, correlated upstream provider risks and alternative objective weights; evaluate sensitivity rather than only favorable parameter combinations. For calibration, lock data vintages and use distinct training/validation periods. Publish the raw-to-analysis pipeline with permitted data or a synthetic fixture when microdata cannot be distributed. Document estimates that failed identification and do not replace them with assumed values without a label.

\section{Supplementary numerical experiments}\label{sec:supp-numerics}
The experiment numbers retain their original protocol identifiers. All results in this appendix are synthetic.
\subsection{Experiment 1: the private--social allocation wedge}
\begin{figure}[htbp]\centering\includegraphics[width=.75\textwidth]{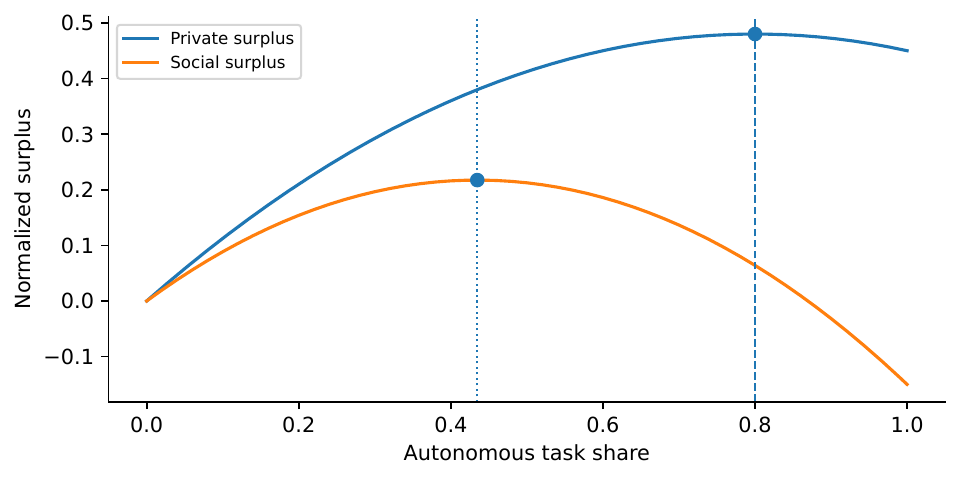}\caption{Synthetic scalar objective functions and their respective maxima. Both curves are evaluated at all feasible shares, using identical private surplus coefficients.}\label{fig:scalar}\end{figure}

Set $b=1.2,c=1.5,d=0.2,r=0.8$. The private stationary point is $1.2/1.5=0.8$ and the social stationary point is $(1.2-0.2)/(1.5+0.8)=0.434783$. Both lie in the feasible interval. Proposition~\ref{prop:wedge} predicts a difference of $0.365217$. Substitution yields $W(0.8)=0.064$ and $W(0.434783)=0.217391$, so the welfare improvement is $0.153391$ in reference-surplus units. The welfare gap is equivalently $2.3(0.365217)^2/2$. Figure~\ref{fig:scalar} illustrates that the unconstrained private maximum can be economically profitable yet suboptimal under an assumed external cost. These quantities are not estimated rates of optimal automation. Taking $d=r=0$ recovers equality of the two choices; increasing $b$ sufficiently yields complete automation at both optima.

\subsection{Experiment 2: constrained heterogeneous allocation}
\begin{figure}[htbp]\centering\includegraphics[width=\textwidth]{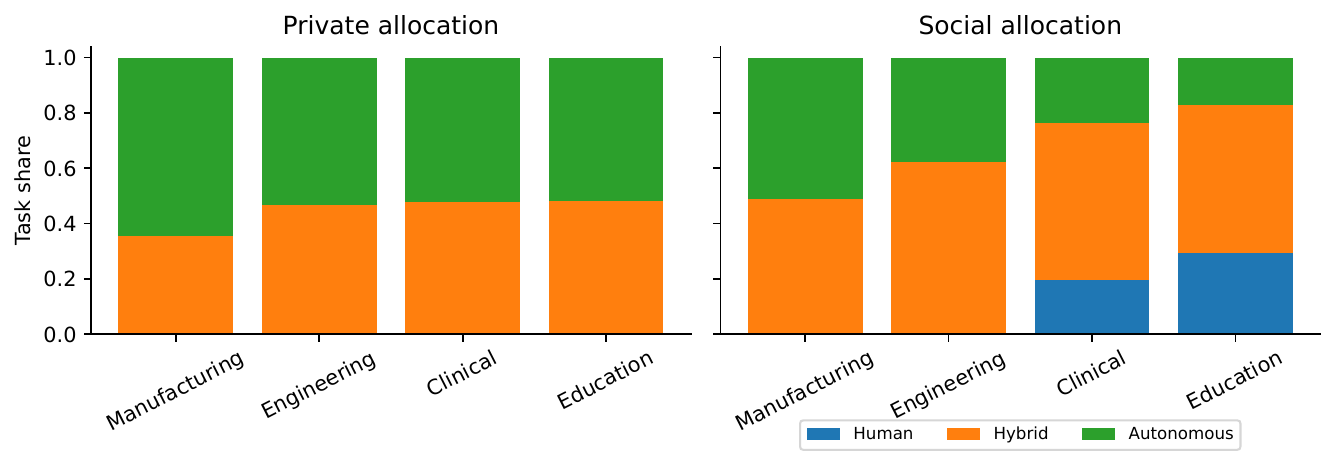}\caption{Synthetic four-sector simplex allocations under private and social objectives. Each stack sums to one. No empirical sector ranking is implied.}\label{fig:alloc}\end{figure}

For four illustrative sectors, set $b_h=(0.65,0.82,0.72,0.62)$ and $b_a=(1.05,0.92,0.85,0.68)$, with $C=\diag(1.05,1.15,1.10,1.00,1.20,1.20,1.25,1.05)$. Use $d_h=(0.02,0.03,0.04,0.03)$ and $d_a=(0.12,0.20,0.32,0.28)$. Let $E=[0.25 I_4; I_4]$ and $\Sigma=0.6 I_4+0.4\one\one^\top$, with risk price $\lambda=0.24$. Thus the hybrid mode has a smaller assumed direct AI exposure than the autonomous mode, but they share common factors. The diagonal of $\Sigma$ is one and its off-diagonal entries are 0.4. The latter are hypothetical correlations. The resulting minimum eigenvalue of $C+R$ is $1.00239>0$. We solve the two convex programs with SLSQP using an analytic gradient, nonnegativity and each simplex constraint. Independent first-order checks use the variational inequality: for minimization with gradient $g_z$, the feasible directional gap is
\begin{equation}g_z^\top z-\sum_{s=1}^4\min(0,g_{z,h_s},g_{z,a_s}).\end{equation}
This is nonnegative and equals zero at the optimum. The script asserts a gap below $10^{-6}$ and feasible shares. Under the common social evaluator, $W(z^p)=1.036563$ and $W(z^w)=1.250570$. The difference $0.214007$ is an absolute normalized-surplus improvement, not a percentage GDP prediction. Figure~\ref{fig:alloc} shows how the allocation shifts, including substitution towards hybrid and human-only modes. These shifts reflect the specified coefficients; they should not be interpreted as recommendations for named sectors.

\subsection{Experiment 3: human-capability constraint}
\begin{figure}[htbp]\centering\includegraphics[width=.75\textwidth]{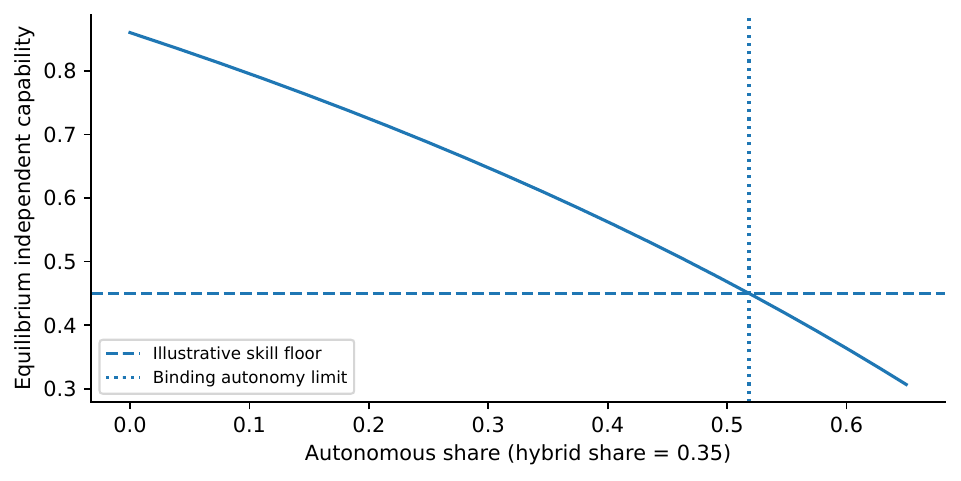}\caption{Conditional steady independent capability at fixed hybrid share. A hypothetical minimum-capability requirement imposes an upper bound on autonomous execution.}\label{fig:skill}\end{figure}

Set $\eta=0.7,\kappa=0.65,\delta_H=0.1,\mu=0.4$, fix $h=0.35$ and require $H_{\min}=0.45$. The numerator of Eq.~\eqref{eq:skilllimit} is $0.55(0.7)[1-0.35(0.35)]-0.45(0.1)=0.2928375$, and the denominator is $0.55(0.7)+0.45(0.4)=0.565$. Hence $a\leq0.518296$, also subject to $a\leq0.65$. At the bound the skill equilibrium is exactly the target; at $a=0.65$, $m=0$, $L=0.15925$ and $Q=0.36$, giving $H^*\approx0.30669$. The curve in Figure~\ref{fig:skill} is computed from the closed-form expression, not from a survey. The floor is a design constraint chosen for illustration. Changing assisted-learning efficacy or including additional practice can substantially change the limit. This is why learning experiments must estimate both the time constant and the long-run level rather than only cross-sectional assisted scores.

\subsection{Experiment 4: network stability and bifurcation}
For four economic and four insecurity nodes, take
\begin{align*} A&=\diag(1,1.1,0.9,1.2),\quad D_f=\diag(1.1,0.9,1.2,1),\\ B_0&=0.8I_4,\quad C_0=0.9\begin{bmatrix}0&.6&.4&0\\.4&0&.6&0\\0&.5&0&.5\\.4&0&.6&0\end{bmatrix}.\end{align*}
These are inverse-time recovery and coupling coefficients, not estimates. Calculate $L_0=A^{-1}B_0D_f^{-1}C_0$ by linear solves; its radius is $0.669971$. Scaling both coupling blocks by $g$ gives $g_c=1.221721$. We compute the spectral abscissa of the full $8\times8$ Jacobian at 200 gain values and assert that the abscissa at $g_c$ is zero within $10^{-9}$. The independent eigenvalue calculation agrees with Theorem~\ref{thm:gain}. Above the boundary, the linearization has an unstable mode. This indicates departure from the reference state, not an observed economic collapse.
\begin{figure}[htbp]\centering\includegraphics[width=\textwidth]{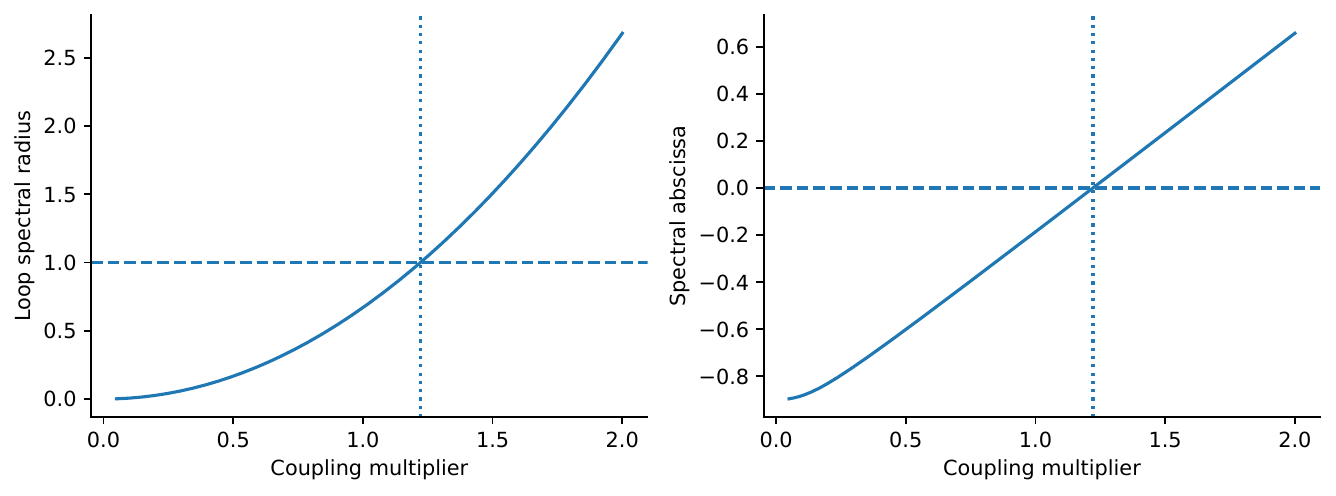}\caption{Synthetic network stability: (left) spectral radius of the cross-layer loop operator; (right) largest real part of the full Jacobian eigenvalues. The same threshold separates stable and unstable linearized regimes.}\label{fig:threshold}\end{figure}

\begin{figure}[htbp]\centering\includegraphics[width=\textwidth]{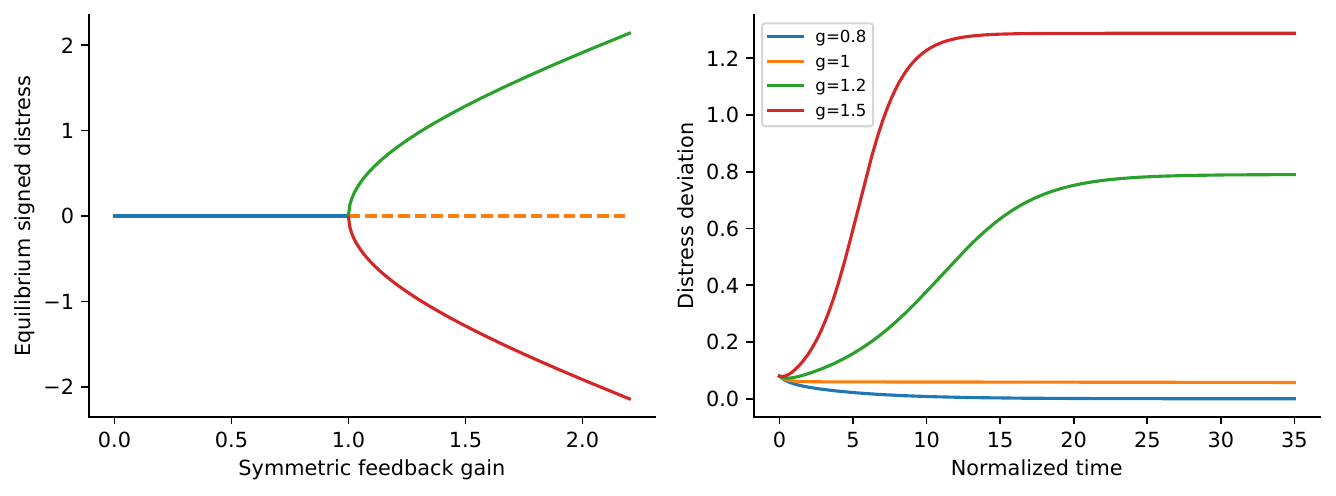}\caption{Nonlinear two-state reduction. Solid equilibrium branches are locally stable away from the critical point and dashed branches are unstable. Time trajectories illustrate recovery or movement towards a different bounded equilibrium.}\label{fig:bifurcation}\end{figure}

For the separate symmetric nonlinear system in Eq.~\eqref{eq:tanh}, we use a root finder to trace $x=g\tanh x$ for $g>1$ and integrate the ODE from $(e_0,f_0)=(0.08,0.04)$ with relative tolerance $10^{-10}$ and absolute tolerance $10^{-12}$. The critical value is exactly 1, not the $1.221721$ threshold of the preceding heterogeneous example. Figure~\ref{fig:bifurcation} shows stable nonzero branches after the origin loses stability. The positive initial condition approaches the positive branch above threshold. Critical slowing down at $g=1$ is visible in the slow decay. No chaotic trajectory is inferred from this pitchfork.

\begin{figure}[htbp]\centering\includegraphics[width=.9\textwidth]{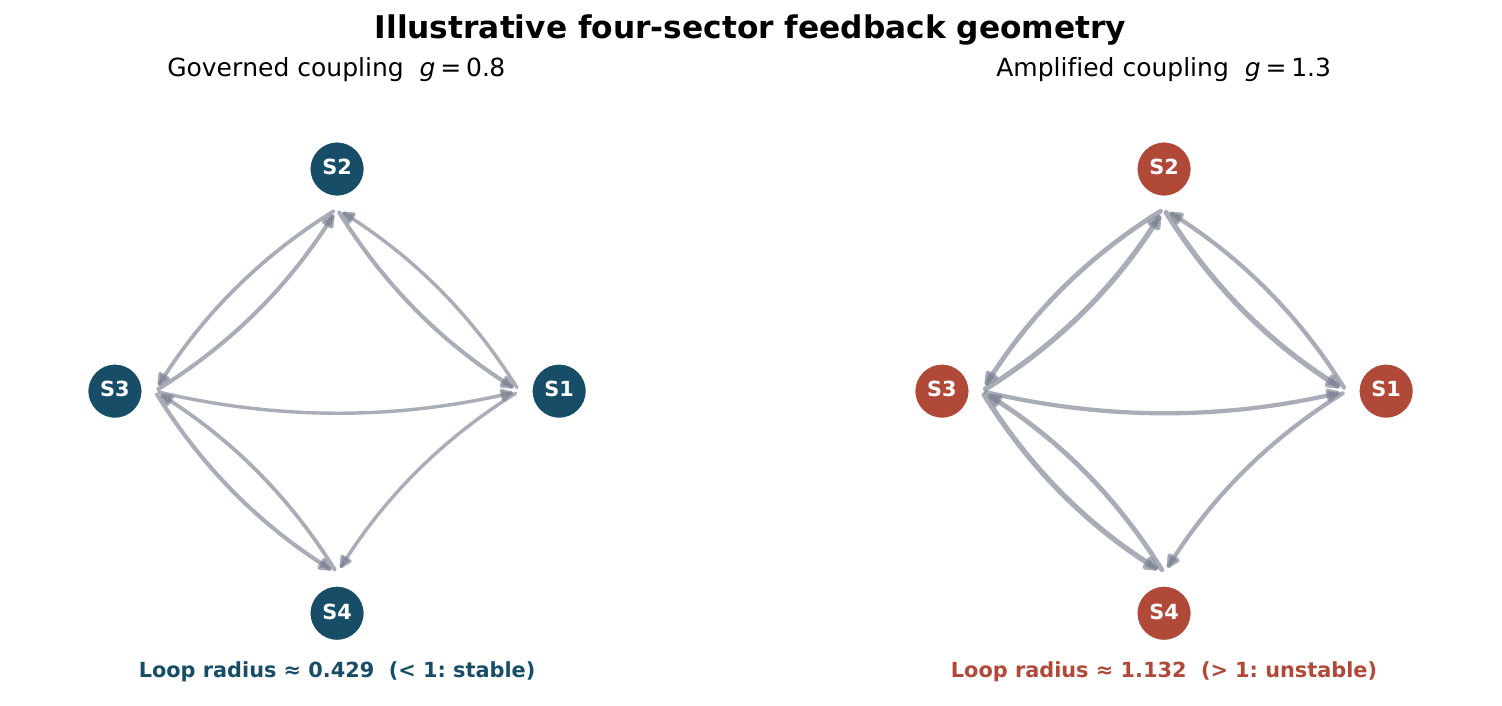}\caption{Illustrative sector feedback geometry for the network reduction. Node locations are schematic; arrow widths represent entries of the assumed nonnegative coupling matrix. The printed loop radii use $\rho(L_g)=g^2\rho(L_0)$ and cross one at $g_c\approx1.22172$. This is a structural visualization, not a fitted network.}\label{fig:networkgeom}\end{figure}

\subsection{Experiment 5: shared dependencies and tail exposure}
\begin{figure}[htbp]\centering\includegraphics[width=.75\textwidth]{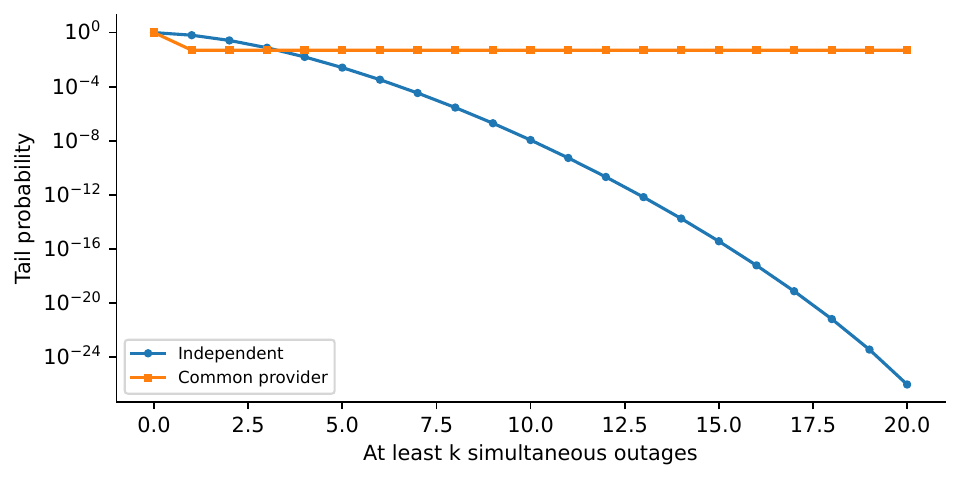}\caption{Exact binomial versus common-provider survival functions under matched individual marginal outage probability. The effect of dependence depends on the loss threshold.}\label{fig:outage}\end{figure}

Set $N=20,p=0.05$. Independent and fully common outages have the same expected count $Np=1$. Their variances are $0.95$ and $19$, respectively. The exact probability of at least ten simultaneous outages is $1.13407\times10^{-8}$ for independent failures and $0.05$ for common failures. The ratio is large because the stress threshold is far into the independent binomial tail. The calculation is exact under its assumptions and does not assert that real providers fail five percent of the time or that the extreme correlation structure exists. Figure~\ref{fig:outage} also shows the countervailing result at low thresholds: independent failures are more likely to cause at least one outage. Therefore empirical resilience comparisons should report the full loss distribution, expected loss, CVaR, recovery and concentration, not one aggregate risk score.

\subsection{Experiment 6: specialized, general and mixed investment}
\begin{figure}[htbp]\centering\includegraphics[width=.75\textwidth]{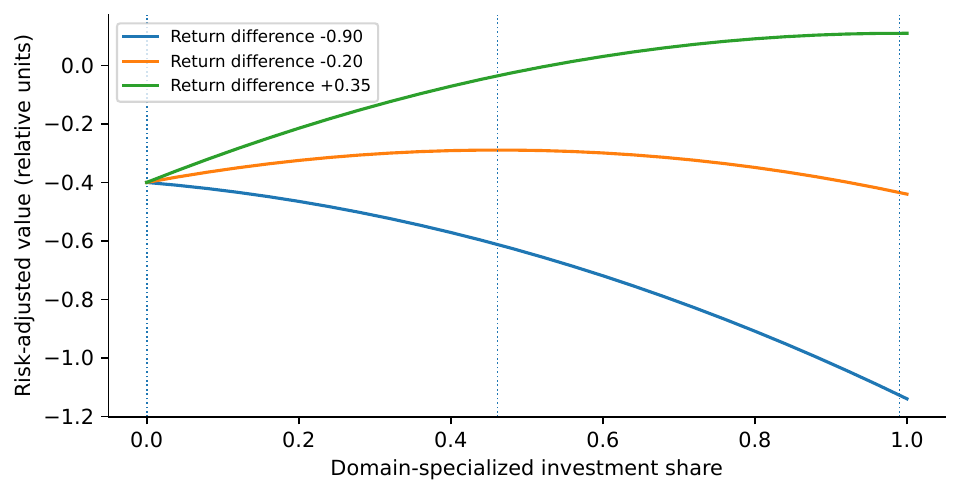}\caption{Synthetic risk-adjusted capital allocation under three alternative net-return differentials. Dashed vertical lines mark the conditional maximizing domain share.}\label{fig:portfolio}\end{figure}

Choose $v_G=1,v_D=0.6,c_{DG}=0.15,\gamma=0.8$ in normalized return units. The denominator in Eq.~\eqref{eq:portopt} is $0.8(1+0.6-0.3)=1.04$. For return differences $r_D-r_G=-0.9,-0.2,0.35$, the respective numerators are $-0.22,0.48,1.03$, yielding $x^*=0,0.461538,0.990385$. At a return difference of at least $0.36$ the optimal share is one. Figure~\ref{fig:portfolio} demonstrates that lower assumed risk of domain investment does not by itself ensure its optimality. A general foundation can dominate if its net return is sufficiently greater. The middle case supports a mixed architecture, not a universal preference for specialized systems. A matched-budget engineering or medical benchmark would be needed to estimate these parameters.

\subsection{Experiment 7: nonlinear benchmark and Lyapunov diagnostics}
For the logistic benchmark, iterate $x_0=0.34719$ over 700 parameter values in $[2.5,4]$, discard 2000 iterations, accumulate derivative logs over the next 1000 and retain the final 100 states for the bifurcation diagram. A separate calculation uses a 5000-step burn-in and 30000-step averaging at four parameter values. At $r=2.8$ the exponent is $-0.223144$, consistent with $\log|2-2.8|$. At $r=3.2$ it is $-0.916291$ on a stable period-two orbit. At $r=3.9$ it is approximately $0.494639$, and at $r=4$ approximately $0.693174$, close to the theoretical $\log2$. The diagram shows periodic windows interspersed with parameter ranges of positive exponent. This exercise establishes that the implementation distinguishes local stability, periodic cycles and sensitive dependence in a known model. It provides no evidence that speculative AI investment follows this map. Financial time-series claims require surrogate-data tests and structural alternatives.
\begin{figure}[htbp]\centering\includegraphics[width=\textwidth]{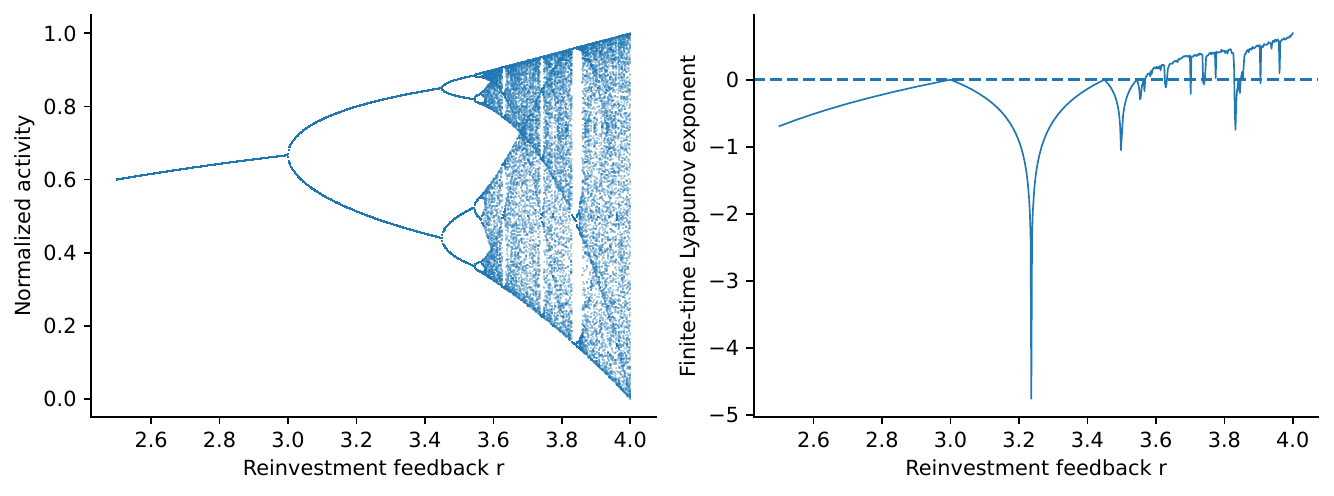}\caption{Canonical nonlinear map benchmark: bifurcation structure and finite-time Lyapunov estimates. This is an illustrative mathematical dynamical system, not a fitted economic trajectory.}\label{fig:chaos}\end{figure}

\subsection{Experiment 8: incentive-compatible mutual surplus}
The stage-game payoffs $(T,R,P,S)=(10,8,4,2)$ yield a cooperation threshold $(10-8)/(10-4)=1/3$. At $\beta=0.5$, compliance gives $8/(1-0.5)=16$ and unilateral defection followed by punishment gives $10+0.5(4)/(1-0.5)=14$. At $\beta=0.2$, compliance gives 10 and defection gives 11, so the same cooperative rule is not incentive compatible. For a three-party cooperative illustration let $v(W)=2,v(F)=2,v(A)=1$, $v(WF)=6,v(WA)=5,v(FA)=4,v(WFA)=10$. Enumerating all six joining orders gives the Shapley allocation $(4,3.5,2.5)$. The coalition sums are $7.5,6.5,6$ for $WF,WA,FA$; each exceeds the corresponding outside coalition value. Individual allocations exceed the singleton values and sum to ten. This verifies membership in the core for this example only. Real contracts must measure outside options, power asymmetries and nontransferable rights.

\subsection{Additional numerical checks of the analytical extensions}
The supplementary numerical script evaluates the conditional analytical results independently of the original experiment outputs. In the two-dimensional projection example, the bound is $q=0.454597$ and the residual distance after fourteen steps is $1.54\times10^{-6}$. The four-sector feedback operator has base Perron radius $0.669971$ and a critical scalar multiplier of $1.221721$. The finite-withdrawal example yields a feasible transfer of $0.2$ with a normalized gain of $0.06$. For the switched positive system, the common-vector rate is $0.401628$ and the observed maximum positive violation of the certified envelope is zero. These are numerical consistency checks rather than substitutes for the corresponding proofs.

For $N=20$ firms with equal marginal outage probability $0.05$, the independent-group model yields the following exact loss variances and exceedance probabilities. The nonmonotone threshold probability illustrates why a reduction in variance cannot establish a universal ordering of loss tails.
\begin{table}[htbp]\centering\caption{Exact provider-group comparison under matched marginal failure.}\begin{tabular}{rrr}\toprule Independent groups & Loss variance & $\Pr(L\geq10)$\\\midrule 1 & 19.00 & 0.050000\\2 & 9.50 & 0.097500\\4 & 4.75 & 0.014019\\20 & 0.95 & $1.1341\times10^{-8}$\\\bottomrule\end{tabular}\end{table}
The investment example gives private capacity $3$, social capacity $4/3$ and conditional realized welfare loss $25/12$. At coupling $\epsilon=0.5$, the transverse exponent of the six-node ring is $\log(1.5)=0.405465$, while the complete graph gives $\log(0.8)=-0.223144$. Both retain the positive longitudinal exponent $\log 2$ on the synchronous chaotic orbit. Thus negative transverse growth indicates attraction towards synchronization rather than stability of an economic equilibrium. Finally, the joint feasible-frontier experiment resolves the allocation problem at 45 spectral targets and checks the predicted monotonicity. The full machine-readable outputs are in \texttt{results/proof\_checks.json}.

\section{Empirical data audit and identification limits}\label{sec:empirical-audit}
\subsection{Provenance, units and estimands}
Inputs are the official \texttt{Anthropic/EconomicIndex} repository at revision \texttt{4e5f69fa} (full identifier in the manifest), retrieved on 7 December 2026. The complete manifest records paths, URLs, byte counts and SHA-256 hashes. Data are attributed to Anthropic under the repository's CC-BY data notice; accompanying code is MIT licensed. Our analysis uses the February and March 2025 releases, not the repository's later releases. \texttt{code/empirical\_index.py} runs offline on the archived files, and \texttt{code/verify\_empirical\_index.py} performs independent arithmetic checks. The supplementary CSVs preserve all 22 major occupational groups, without suppressing inconvenient results.

Let $p_t$ be a task's published use weight. Remove the non-task label \texttt{none} and normalize substantive weights to sum to one for concentration analysis. The top-$k$ share is $\sum_{t\in T_k}p_t$, and the effective task count is $1/\sum_t p_t^2$. For release comparison, align labels on their union for total variation, $\frac12\sum_t|p_t-q_t|$, and repeat after restricting and renormalizing to common support. Unreported labels receive zero mass only in the released distribution; this is not proof of zero underlying use. Common support retains 97.33\% and 98.07\% of substantive weight; total variation is 0.286 on the union and 0.269 on common support. Spearman correlation uses only the 2,780 common labels; its value is descriptive and no independence-based $p$-value is reported.

For occupation allocation, divide each task's original weight by its number of distinct mapped occupations. Sum these allocated weights within major groups. Occupation shares exclude the unmapped \texttt{none} weight (0.48\% and 1.78\% of the original task files). In the March task-classification file, directive and feedback-loop categories form automation; learning, task iteration and validation form augmentation. Filtered mass remains a distinct category. For group $g$, let $A_g$, $U_g$ and $F_g$ denote augmentation, automation and filtered weighted masses. The classified share is $A_g/(A_g+U_g)$. Treating filtered cases as unresolved classifications yields the descriptive range
\begin{equation}
\frac{A_g}{A_g+U_g+F_g}\ \leq\ \hbox{augmentation share}\ \leq\ \frac{A_g+F_g}{A_g+U_g+F_g}.
\end{equation}
These bounds hold only for the retained mapped task sample under the stated reassignment interpretation. They do not bound selection bias or classifier error among labelled observations, and are not confidence intervals. A 6.94-percentage-point adversarial reassignment from augmentation to automation would remove the March release-wide classified majority. This is a sensitivity threshold, not an estimated misclassification rate.

\subsection{Denominator and source-consistency findings}
The February release-wide interaction table sums to 84.2092 percentage units, of which 81.3079 belong to the five classified modes and 2.9013 to \texttt{none}. The 15.7908-unit remainder is not explained by those six released rows; it is not silently assigned to a category. The March table sums to 99.9965, with 96.7576 units classified and 3.2389 labelled \texttt{none}. The conditional normalization reproduces the source's approximate 57\% augmentation headline, but does not license a claim that 57\% of all workers or all model interactions are augmented.

The March task-weighted aggregation yields 8.21\% filtered mass among mapped tasks and is not forced to equal the release-wide interaction table, whose base differs. We also find a discrepancy with the report's broad prose statement that no major category is automation-dominant: the pinned task CSVs yield conditional augmentation shares of 45.12\% for Production and 44.60\% for Protective Service. Independent arithmetic reproduces these values. The reason for the discrepancy with the article is unresolved; we report our exact estimand and data revision, and make no universal majority or population-significance claim. Source documentation also notes changes in the model used for classification and in filtering, which limit temporal comparability.

\begin{figure}[htbp]\centering\includegraphics[width=\textwidth]{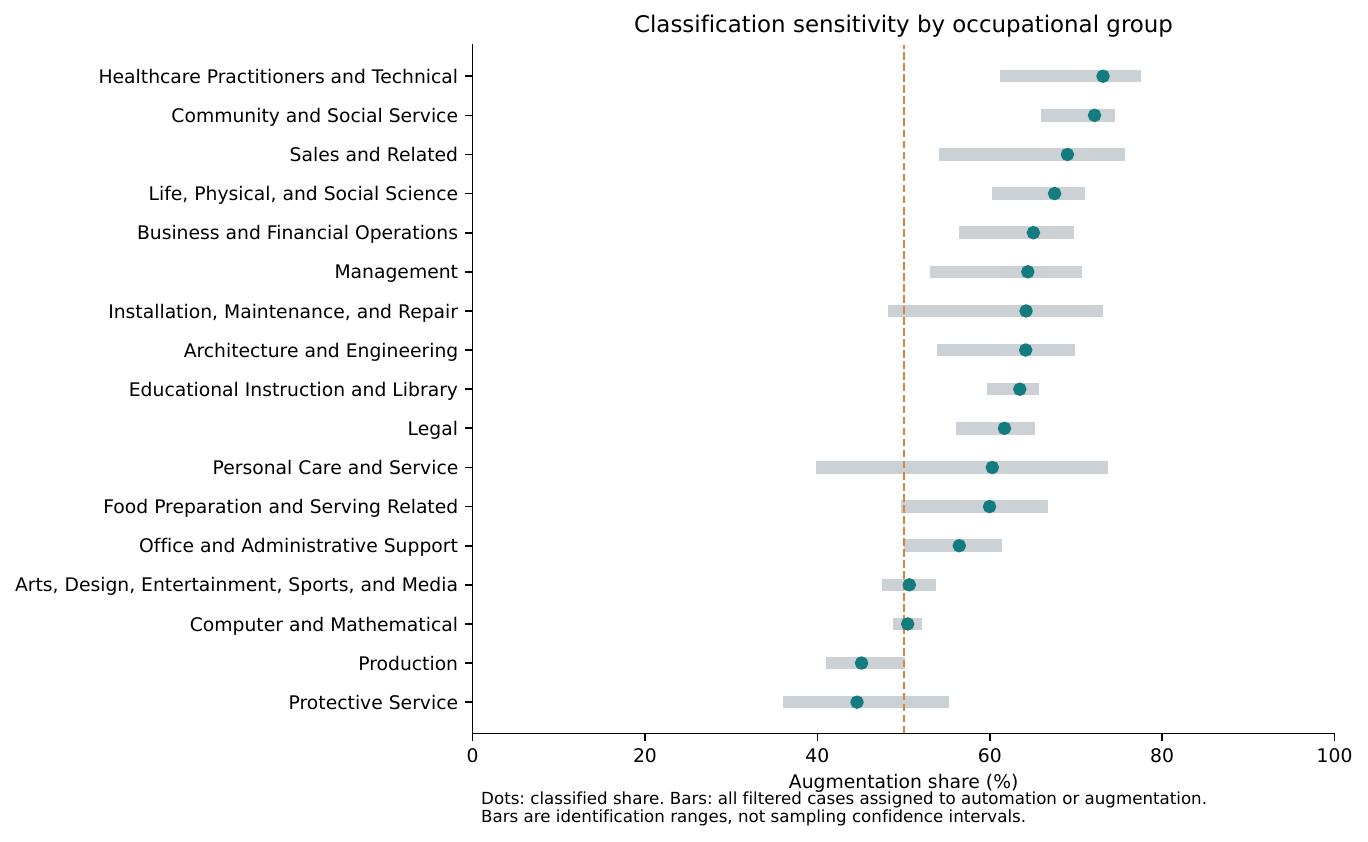}\caption{Sensitivity to filtered classifications for major groups with at least 0.5\% of mapped use. Dots show the conditional classified share; bars assign every filtered observation to automation or augmentation. Bars are identification ranges within the sample, not statistical confidence intervals.}\label{fig:empirical-bounds}\end{figure}

\begin{longtable}{p{.47\textwidth}rrr}
\caption{March task-weighted occupational results. Shares and bounds are percentages.}\label{tab:empirical-groups}\\\toprule Occupational group & Use share & Classified aug. & Filtered bounds\\\midrule\endfirsthead
\toprule Occupational group & Use share & Classified aug. & Filtered bounds\\\midrule\endhead
Computer and Mathematical & 40.24 & 50.47 & 48.80--52.11\\
Educational Instruction and Library & 11.16 & 63.48 & 59.67--65.68\\
Arts, Design, Entertainment, Sports, and Media & 9.58 & 50.67 & 47.46--53.79\\
Office and Administrative Support & 7.08 & 56.46 & 50.03--61.42\\
Life, Physical, and Social Science & 6.90 & 67.52 & 60.27--71.00\\
Business and Financial Operations & 4.48 & 65.06 & 56.38--69.72\\
Architecture and Engineering & 3.80 & 64.16 & 53.87--69.91\\
Healthcare Practitioners and Technical & 3.23 & 73.14 & 61.18--77.53\\
Management & 3.17 & 64.41 & 53.09--70.67\\
Community and Social Service & 2.25 & 72.15 & 65.93--74.55\\
Production & 2.10 & 45.12 & 40.96--50.18\\
Sales and Related & 2.01 & 69.01 & 54.10--75.70\\
Legal & 0.71 & 61.70 & 56.04--65.22\\
Personal Care and Service & 0.69 & 60.29 & 39.87--73.74\\
Protective Service & 0.61 & 44.60 & 35.97--55.32\\
Installation, Maintenance, and Repair & 0.52 & 64.21 & 48.16--73.16\\
Food Preparation and Serving Related & 0.51 & 59.97 & 49.73--66.80\\
Healthcare Support & 0.25 & 67.19 & 49.81--75.68\\
Construction and Extraction & 0.23 & 71.86 & 46.18--81.91\\
Transportation and Material Moving & 0.21 & 70.13 & 37.11--84.19\\
Building and Grounds Cleaning and Maintenance & 0.17 & 68.94 & 53.94--75.70\\
Farming, Fishing, and Forestry & 0.10 & 62.57 & 49.73--70.25\\
\bottomrule\end{longtable}

\subsection{Claims that can and cannot be verified with these data}
\begin{longtable}{p{.22\textwidth}p{.33\textwidth}p{.35\textwidth}}
\caption{Completed empirical checks and remaining identification requirements.}\label{tab:empirical-identification}\\\toprule Claim & Present evidence & Evidence still needed\\\midrule\endfirsthead
\toprule Claim & Present evidence & Evidence still needed\\\midrule\endhead
Heterogeneous task use & Verified aggregate concentration, modes, mapping sensitivity & Other providers and representative worker/firm samples for external validity\\
H1: private--social wedge & Conditional mathematical result; not estimated & Task costs, external costs, welfare weights and defensible counterfactuals\\
H2: retained capability & Learning label observed, no retention outcome & Randomized assistance modes and delayed unaided tests\\
H3: domain investment advantage & No matched-budget returns & Held-out domain tasks, cost accounting, failure losses and return covariance\\
H4: shared-provider tail risk & Synthetic exact probability comparison & Observed dependence edges, dated outages, exposure and recovery outcomes\\
H5: distress feedback & No psychological/economic panel & Repeated linked observations and directional identification\\
H6: financial overshoot & No AI-attributable cash-flow comparison & Dated forecasts, realized AI cash flows, discount-rate scenarios\\
H7: durable sharing/fallback & Conditional incentive results & Contract or intervention comparisons with participation and service outcomes\\
H8: reduced diversity & No output-level diversity records & Task-matched outputs, independent quality assessment and group-level inference\\\bottomrule
\end{longtable}

Census BTOS workbook and API requests returned HTTP 403 in this environment; the browser route also timed out. No BTOS numerical result is inferred from those failed requests. BEA, BLS/O*NET, SEC, OECD, FDA, OpenAlex and PatentsView remain candidate sources for the specified mechanisms; none alone supplies the missing causal outcomes. The supplied BLS employment benchmark is used only for an optional descriptive composition ratio in the exported CSV: US 2023 employment is not the same population as global provider usage, so the ratio is not a workforce-adoption or displacement estimate. CRSP-linked security panels and private provider/task records require suitable data access. A new controlled human-capability study requires real recruitment, assignment, follow-up and appropriate institutional review; it cannot be completed by simulation or retrospective aggregate fitting.

\section{Extended empirical protocol}\label{sec:empirical-protocol}
The remaining causal empirical stage should estimate and challenge the mechanisms rather than fit synthetic examples to selected observations. The core paper can begin with US industry and public-company data, then use cross-country or controlled-task evidence for external validation. Data availability does not imply that each structural parameter is separately identified. In particular, sector-level exposure is not task allocation, aggregate capex is not AI-specific capex, and the covariance of firm returns is not a direct measure of technological dependence.

\subsection{Data acquisition and linkage}
Analysis code and computed results are available at \url{https://github.com/Samsomyajit/human-ai-mutualism}.

This study uses only the datasets listed below. Source files, extraction metadata, transformations and numerical checks are archived with the analysis code. The datasets support separate analyses; no linked causal panel of firms, workers and AI adoption is claimed.
\begin{longtable}{p{.24\textwidth}p{.34\textwidth}p{.33\textwidth}}
\caption{Datasets used in the completed study.}\label{tab:data}\\\toprule Dataset & Analysis and linkage & Scope and limitations\\\midrule\endfirsthead
\toprule Dataset & Analysis and linkage & Scope and limitations\\\midrule\endhead
Bastani et al. classroom replication data & Student, session and classroom identifiers; assisted practice and unaided examination outcomes & Immediate learning outcomes; not long-term capability or economy-wide effects.\\
Anthropic Economic Index releases & Published task-use categories and occupational summaries; release-specific audit & Provider-specific interactions; not workforce adoption. Unresolved aggregate discrepancies are retained.\\
Anthropic labor-market impact files and O*NET 31.0 database & Task penetration and observed occupation exposure linked by normalized task text to official task statements, ratings and work-activity skill links & Provider-specific use, missing/suppressed ratings and derived skill links; no employment, productivity or skill-change outcome.\\
Census BTOS published Table 4 & Published business AI-use estimates and business-function categories & Aggregate descriptive evidence; no firm microdata or longitudinal causal linkage.\\
SEC EDGAR company facts & Eight issuers linked by CIK; annual revenue, operating cash flow and cash investment, 2019--2025 & Fiscal periods and investment tags differ; total investment is not AI-specific investment.\\
Yahoo Finance historical prices & Eight issuer tickers and SPY; aligned adjusted prices and monthly returns, 2019--2025 & Retrospective vendor-adjusted series; not a point-in-time investment backtest.\\
BEA 2017 detailed Use table & Commodity and industry codes; measured input profiles and shared-exposure network & Purchaser-price commodity use; similarity edges are not observed firm supply links.\\
FRED OPHNFB & Archived US nonfarm business labour-productivity series; descriptive four-quarter growth & National context only; revised series does not identify an AI effect.\\
Amazu et al. process-control simulator log & Participant and scenario records for digital procedures with and without AI decision support; recovery time and safe outcome & Plant-fault recovery while AI remains available; 47 participants in released Groups 3--4 log; nonrandom comparability, not an AI-outage test.\\
Doshi and Hauser creativity replication archive & Writer, story and evaluator identifiers; ratings, source similarity measures, story text and perception items & Archived embeddings unavailable; new lexical sensitivity and crossed-cluster inference are reported separately.\\\bottomrule
\end{longtable}
The financial, industry-input and creativity analyses are detailed in Sections~\ref{sec:market-evidence}, \ref{sec:industry-evidence} and \ref{sec:creativity-evidence}. Original source citations accompany those analyses and the classroom, provider and Census results. Archived BEA supply and import files were not used in the reported estimates. Synthetic network ensembles are generated numerical experiments, not additional empirical datasets. The remaining subsections describe possible identification strategies, not analyses presented as completed.

\subsection{Task exposure, adoption and productivity}
For occupation $o$, define a documented task exposure score $e_o=\sum_k\omega_{ok}e_{ok}$, where weights and scores are predetermined and normalized. Distinguish technically automatable, assistable and ineligible tasks using a reproducible coding protocol with uncertainty across raters. For industry $s$, compute pre-treatment exposure $E_s=\sum_o w_{so,0}e_o$ from baseline occupational employment or hours. This is an exposure index, not a claim that a particular share is already autonomous. A descriptive panel specification is
\begin{equation}y_{st}=\alpha_s+\lambda_t+\beta_1 A_{st}+\beta_2 E_s\times Post_t+\Gamma^\top X_{st}+\epsilon_{st},\end{equation}
where $y$ is real value added per hour, employment, real wage or labour share in separate regressions, $A_{st}$ observed adoption, and $X$ pre-specified controls. $\beta_1$ is associational unless adoption is conditionally exogenous. The exposure interaction estimates differential change under a credible parallel-trends assumption, not the causal effect of AI itself. Avoid including post-treatment controls when estimating total effects. Test pre-trends, sector-specific trends, pre-period placebo dates and alternative exposure measures. With staggered adoption use cohort-specific treatment effects and not-yet-treated comparators; account for spillovers violating no-interference assumptions. For industry-level samples with few clusters, use cluster-robust small-sample corrections or randomization-based sensitivity where defensible. Report confidence intervals, effect sizes and multiple-testing adjustments. Do not claim causal evidence solely from fixed effects.

To estimate the reduced task objective, direct unit-cost, output-quality and throughput measurements identify $b$ and possibly local curvature $C$ if allocation varies sufficiently within tasks. Estimate transition costs and externalities independently, rather than choosing $d$ to reproduce a desired optimum. A revealed-preference estimate of $b,C$ from firms' observed actions is not enough to identify $d,R$. Welfare weights must be declared. Fit structural parameters on a training sample and evaluate prediction of task allocation, costs and disruptions in held-out tasks, firms and dates. Compare human-only, hybrid and autonomous alternatives with matched resources, equivalent quality gates and randomized assignment where feasible.

\subsection{Stock market and investment tests}
Construct a point-in-time firm universe and pre-event exposure to AI based on occupation mix, business segment or documented dependencies. Define events such as model capability releases, material capex announcements or provider incidents. Record precise public timestamps and adjust for trading hours. Fit a factor model on a pre-event estimation window, for example trading days $[-250,-30]$ relative to an event:
\begin{equation}R_{it}-R_{ft}=\alpha_i+\beta_i^\top F_t+u_{it},\quad AR_{it}=R_{it}-R_{ft}-\widehat\alpha_i-\widehat\beta_i^\top F_t.\end{equation}
Compute cumulative abnormal returns $CAR_i=\sum_{t=-1}^{1}AR_{it}$ and robustness windows $[0,1]$ and $[-3,3]$. Regress $CAR_i$ on pre-event exposure, size, valuation, industry and other ex ante characteristics; account for shared market shocks and overlapping windows. Announcement effects can reflect discount-rate changes, competitive threats or anticipated demand rather than technology-specific productivity. An event study does not measure welfare. Use matched controls, placebo events, alternative factor models and corrections for multiple events. The empirical literature on AI and firm value \citep{eisfeldt2023} supplies a starting design, not an identified estimate for this paper.

For valuation, compute scenario-based discounted cash flows using nominal cash flows and nominal discount rates or real quantities and real rates consistently. Stress revenue growth, utilization, energy cost, depreciation, terminal growth, refinancing rates and competition. Reconcile enterprise value to equity value. In a perpetual steady growth approximation with $k>g$, $V=F_1/(k-g)$; a high $V$ can reflect either high expected $F_1$ or a small $k-g$. Inverting this formula gives required cash flow or growth under specified assumptions, not a directly observed market belief. Test dated realization gaps against subsequent cash flows and report scenarios when AI-specific flows are unavailable. Compare the investment race with historical technology sectors using inflation-adjusted capex and output shares, taking care with changing industrial classifications. A right-tailed recursive ADF diagnostic can supplement, not replace, fundamental valuation analysis \citep{phillips2015}; pre-register sample, critical-value simulations and treatment of structural breaks. Do not infer a bubble simply from an explosive price statistic or a temporary cash-flow shortfall.

\subsection{Network calibration and identification}
Construct production edges from BEA coefficients, with separate domestic/import treatment. Estimate service dependencies using documented provider contracts, technical architecture, supplier disclosures or validated surveys. Use interval weights when dependence is unknown. Construct financial links from disclosed exposure or ownership only when direction and magnitude are available; otherwise report partial coverage and synthetic sensitivity envelopes. Compare actual graph with degree-preserving, weight-preserving and sector-preserving nulls. Measure provider HHI, weighted centrality, concentration of loss and cross-layer exposure. In the outage model, a common-provider event supplies a natural timing test: compare service outcomes and returns for known exposed firms with similar unexposed firms, checking coincident sector shocks and pre-trends. Recovery time and lost critical service are more informative than stock-return correlations alone. Repeated observations on worker insecurity, demand and employment would support estimating the blocks in Eq.~\eqref{eq:networklin}; cross-sectional correlations cannot separate $B_f$ and $C_f$. Identify directional lags with time-varying shocks, interventions or structural restrictions and propagate uncertainty in the estimated spectral radius. A small estimated radius does not guarantee large-disturbance resilience.

Stress tests should simulate targeted and random provider outages at matched marginal failure probabilities, different repair rates, fallback capacities and upstream correlation. Report expected loss, 95\% and 99\% loss quantiles, CVaR, number of affected firms, recovery time and integral service loss. Use common random numbers for strategy comparisons, sufficient Monte Carlo draws and uncertainty intervals. Do not compare networks with different scale or total available capacity without adjusting. Test sensitivity to missing edges, latent dependencies, measurement error and alternative supply substitution models. For nonlinear diagnostics estimate equilibrium branches and Jacobians, test for bifurcations, then calculate finite-time Lyapunov exponents along deterministic simulations with timestep refinement and longer burn-in. Empirical chaos tests must compare stochastic and regime-switching surrogates. No chaos claim should be made from volatility or a single positive exponent.

\subsection{Human capability, agency and originality experiment}
Use a randomized factorial or four-arm controlled study with human-only execution, unrestricted AI delegation, structured human-first/verification-first assistance, and adaptive withdrawal. Select tasks with verifiable objectives and matched difficulty, such as mathematical reasoning, engineering design with a simulation-based check, and an open-ended creative task. Separate the primary outcomes: quality-adjusted output per hour during use, delayed unaided performance, originality and useful diversity, perceived agency, calibrated trust, and job insecurity where the setting warrants it. Measure baseline expertise and repeat unassisted tests immediately after training and at pre-specified follow-up intervals. Use common task budgets, standardized instructions, model versions and blinded assessment. Never infer cognitive deterioration solely from self-reported effort. Collect error severity, frequency of detection and ability to recover from a simulated outage in safe nonclinical tasks. Actual medical studies require appropriate clinical governance and prospective safety review.

An intent-to-treat model for delayed unaided performance is
\begin{equation}H_{i,t}=\alpha+\gamma H_{i,0}+\sum_{r\ne m}\beta_r\one\{Z_i=r\}+\lambda_t+\sum_{r\ne m}\delta_{rt}\one\{Z_i=r\}+u_i+\epsilon_{it},\end{equation}
with assigned group $Z_i$, participant random intercept $u_i$, and group-by-time effects relative to a reference period. The planned primary contrast is structured assistance versus unrestricted delegation at the delayed endpoint. Pre-register missingness handling, differential attrition checks, sample size from a realistic minimum detectable effect, multiplicity correction, and treatment adherence. For repeated measures, fitting Eq.~\eqref{eq:H} can recover $L+Q$ and $H^*$ if the trajectory spans enough time, with $L=(L+Q)H^*$ and $Q=(L+Q)(1-H^*)$. Multiple randomized share regimes are needed to identify $\eta,\kappa,\delta_H,\mu$ separately; a single endpoint cannot do so. For originality, compare quality-conditioned pairwise distances and blind expert ratings at the group level. Avoid pseudoreplication from treating each pair as an independent observation; use participant-level bootstrap or permutation at the assignment level.

\subsection{Matched-budget domain-intelligence evaluation}
Compare three architectures on each bounded application: a general-purpose baseline, a domain-specific model, and a modular general-plus-domain system with a verifier. Use matched deployment budget (training/inference, human expertise, energy, licensing and integration), held-out regimes, pre-specified failure criteria and equal tuning allowances. For physical intelligence, report task success, throughput, energy per successful action, safety interventions and out-of-distribution performance. For engineering intelligence, report prediction error, constraint residuals, decision error, simulation/experimental validation and downstream cost. For medical intelligence, report appropriate clinical endpoints, calibration, subgroup performance, refusal/abstention and prospective outcomes when available; benchmark accuracy is not clinical safety. For scientific intelligence, measure independently verified novelty, reproducibility, cost and successful experimental follow-up. Report general capability transfer separately from realized deployment returns. Incorporate negative results and recurring maintenance costs. The proposed portfolio model is falsified if the estimated return and covariance ranges consistently place the optimal domain share near zero, conditional on the comparison budget and risk preference.

\subsection{Hypotheses, estimands and refutation criteria}
\begin{table}[htbp]\centering\small\caption{Preliminary hypotheses and evidence that would weaken them.}\begin{tabularx}{\textwidth}{p{.15\textwidth}XX}\toprule ID & Hypothesis and estimand & Refutation or competing explanation\\\midrule H1 & Social optimum differs from private task shares; estimate net marginal external cost & Externalities negligible/beneficial or full automation optimal under plausible welfare weights\\ H2 & Structured hybrid use preserves delayed independent performance relative to unrestricted delegation & Null or reverse randomized contrast at comparable throughput and quality\\ H3 & Domain or mixed portfolio has higher risk-adjusted return on matched budgets & General portfolio dominates across held-out domains and realistic cost scenarios\\ H4 & Shared provider exposure increases severe joint service-loss risk & No incremental shock response once common sector and upstream risks are accounted for\\ H5 & Economic insecurity and economic distress mutually amplify & Identified feedback negligible, opposite sign or stable under all plausible estimates\\ H6 & Expectations overshoot realized AI-associated cash-flow paths in some cohorts & Realization gaps close after lagged complementary investment and valuation sensitivity\\ H7 & Enforceable sharing and fallback improve durable partnership outcomes & Contract/fallback costs exceed gains or participation fails\\ H8 & Shared model use reduces quality-conditioned idea diversity & No persistent reduction or improvement in diverse independently validated ideas\\\bottomrule\end{tabularx}\end{table}

\subsection{Staged empirical execution and reporting}
First construct the public US industry panel, financial panel and reproducible production graph, then estimate descriptive associations and event-study responses with transparent coverage. Second, obtain task-level cost and allocation data from selected engineering and service applications. Third, conduct the controlled human-capability study and matched-budget domain benchmarks. Fourth, integrate validated parameters into the dynamic model with uncertainty propagation, comparing alternative causal structures and fitting on pre-specified training windows. A separate financial-cycle paper may be necessary if the identification problem is large. The core contribution should be a demonstrable connection between task allocation, economic mutualism and resilience, not a claim to have explained every aspect of future AI civilization in one study.

\section{Public-data descriptive check}\label{sec:fred-check}
\begin{figure}[htbp]\centering\includegraphics[width=.9\textwidth]{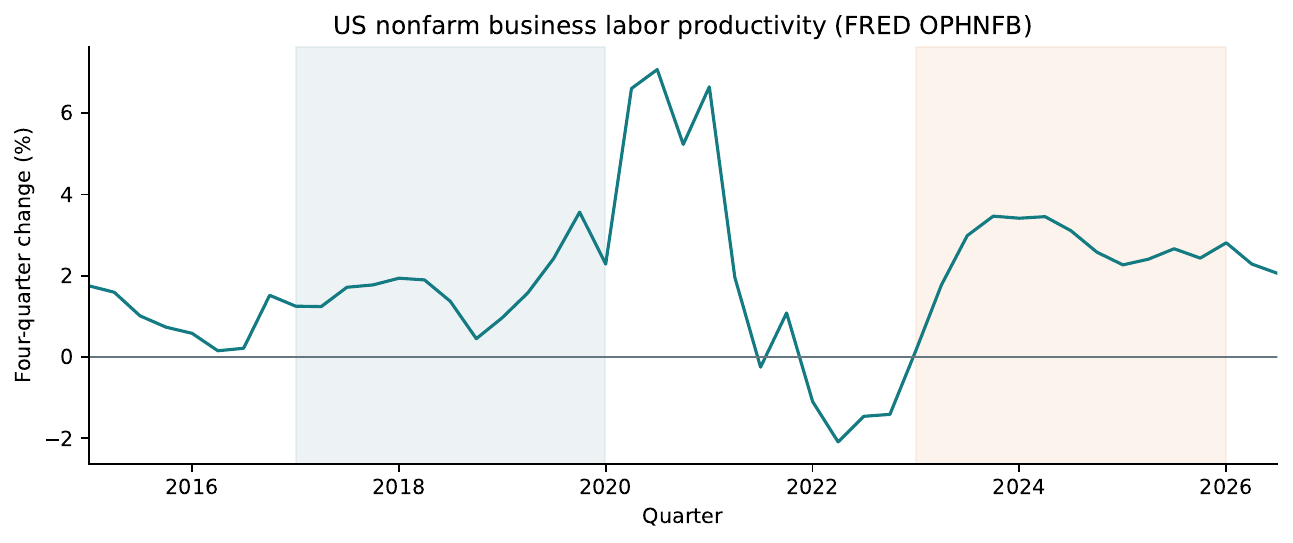}\caption{Descriptive US nonfarm-business labor-productivity growth from the official FRED OPHNFB series. Shaded windows show the two stated descriptive periods. Changes cannot be attributed to AI without a credible comparison design and measured AI exposure.}\label{fig:empirical-productivity}\end{figure}

The archived FRED series OPHNFB is a US nonfarm-business output-per-hour index, not an AI exposure measure. Figure~\ref{fig:empirical-productivity} plots its four-quarter growth rate from 2015 to the latest retrieved observation, 2026Q3. The comparison windows are 2017--2019 and 2023--2025, each with twelve quarterly observations. Their mean year-over-year growth rates are 1.6801\% and 2.5587\%, respectively; the corresponding medians are 1.6467\% and 2.6206\%. These summaries are affected by the overlapping four-quarter calculation and are not independent observations for hypothesis testing. The comparison is deliberately not assigned a causal AI coefficient. The data retrieval URL, raw CSV and exact code are bundled with the source.

\section{Classroom replication: sample, inference and sensitivity}
The source is the public replication repository accompanying \citet{bastani2025}, pinned to revision \texttt{2f63dae1a01d51453826}\allowbreak\texttt{fe07ef5cf6678e339588}. Archived score data, original R scripts and checksums are under \texttt{data/learning\_replication/}. No conversation transcripts are used. This is a secondary analysis of the authors' experiment, not a new trial.

The raw file contains 3,255 student-session rows. Excluding the honours group leaves 2,899; complete cases on outcomes and required covariates leave 2,848 rows from 825 students in 44 classrooms (17 control, 13 GPT Base, 14 GPT Tutor). Each student-session pair is unique. Treatment is constant within classroom. Outcomes are fractions of available marks. We reproduce the original OLS specifications separately for assisted practice and the subsequent unaided exam, including both treatment indicators, previous GPA, teacher, session, grader and year indicators. The design matrix has rank 35; rank-revealing QR removes redundant indicators without changing the estimable treatment contrasts.

Classroom-clustered covariance uses the CR1 correction $G/(G-1)\,(n-1)/(n-k)$ with $G=44$ and $k=35$. Reported intervals use $t_{43}$, and the three exam contrasts form one Holm family. Statsmodels results agree with an independent least-squares and explicit cluster-score covariance calculation to less than $3\times10^{-15}$ in coefficients and covariance entries. All four primary treatment coefficients and their standard errors reproduce the published Table 1 to its displayed three decimals. This check concerns regression estimates, not every descriptive statistic printed in the original article. The complete-case control mean for the exam is 0.323758; it is not substituted for the article's separately reported descriptive mean.

\begin{table}[htbp]\centering\small
\caption{Unaided-exam contrasts, percentage points. Intervals are nominal 95\% classroom-clustered intervals; adjusted $p$ values cover all three contrasts within each specification.}
\begin{tabular}{llrrr}\toprule Specification & Contrast & Estimate & 95\% interval & Holm $p$\\\midrule
Complete case & Base--control & $-5.43$ & [$-9.96$,$-0.91$] & .059\\
 & Tutor--control & $-0.43$ & [$-3.13$,2.27] & .749\\
 & Tutor--Base & 5.00 & [0.30,9.70] & .075\\
Drop noncompliance & Base--control & $-5.41$ & [$-9.90$,$-0.91$] & .059\\
 & Tutor--control & $-0.44$ & [$-3.12$,2.25] & .744\\
 & Tutor--Base & 4.97 & [0.30,9.64] & .075\\\bottomrule
\end{tabular}\end{table}
The sensitivity analysis follows the source's five reported noncompliant class-session exclusions (11S/2, 11S/4, 10A/2, 9J/1, 10B/3), removing 43 rows and retaining all 44 clusters. It is a post-assignment sensitivity check, not a replacement randomized comparison. No subgroup search is undertaken. The source is one school and the outcome is an immediate unaided assessment; persistent skill retention, worker productivity and population-wide effects remain unmeasured here. Missing outcomes/covariates and exclusion of the honours group limit the analyzed estimand to the source specification. A nonsignificant Tutor--control result is not an equivalence test.

\begin{figure}[htbp]\centering\includegraphics[width=\textwidth]{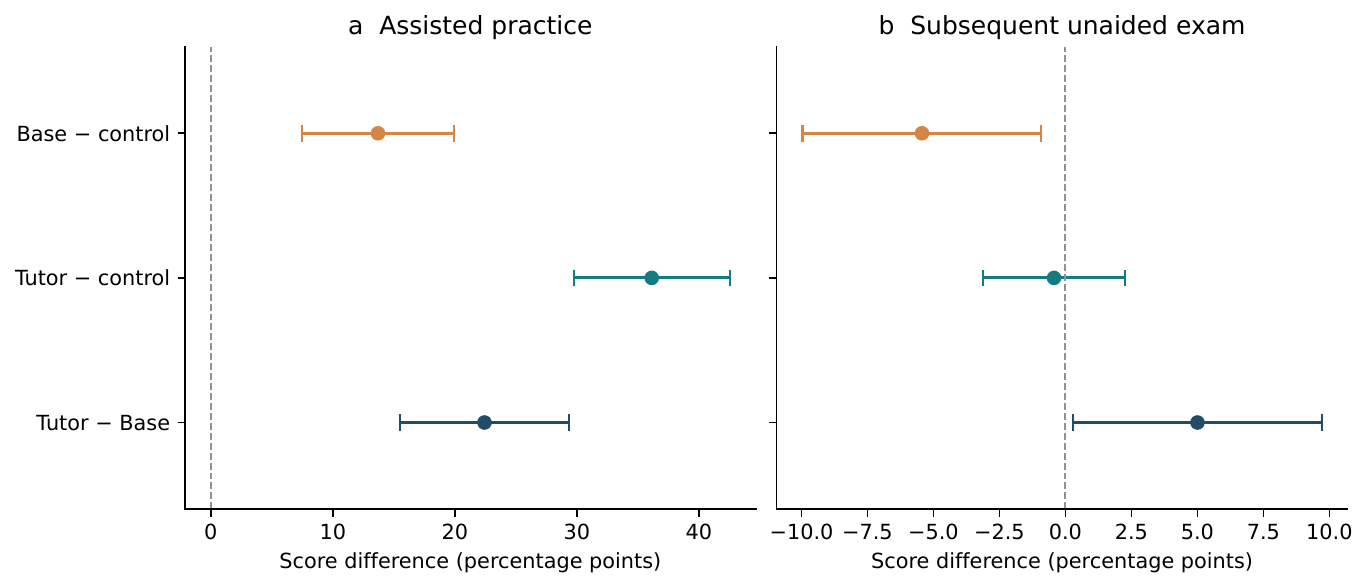}\caption{Reproduced treatment contrasts and the additional Tutor--Base contrast. Horizontal bars are nominal 95\% classroom-clustered intervals. Exam contrasts do not meet a 5\% threshold after Holm correction.}\end{figure}

\end{document}